\PassOptionsToPackage{unicode}{hyperref}
\PassOptionsToPackage{hyphens}{url}
\PassOptionsToPackage{dvipsnames,svgnames,x11names}{xcolor}
\documentclass[
  12pt]{article}

\usepackage{amsmath,amssymb}
\usepackage{amsthm}
\usepackage{iftex}
\usepackage{setspace}
\ifPDFTeX
  \usepackage[T1]{fontenc}
  \usepackage[utf8]{inputenc}
  \usepackage{textcomp} 
\else 
  \usepackage{unicode-math}
  \defaultfontfeatures{Scale=MatchLowercase}
  \defaultfontfeatures[\rmfamily]{Ligatures=TeX,Scale=1}
\fi
\usepackage{lmodern}
\ifPDFTeX\else  
\fi
\IfFileExists{upquote.sty}{\usepackage{upquote}}{}
\IfFileExists{microtype.sty}{
  \usepackage[]{microtype}
  \UseMicrotypeSet[protrusion]{basicmath} 
}{}
\makeatletter
\@ifundefined{KOMAClassName}{
  \IfFileExists{parskip.sty}{%
    \usepackage{parskip}
  }{
    \setlength{\parindent}{0pt}
    \setlength{\parskip}{6pt plus 2pt minus 1pt}}
}{
  \KOMAoptions{parskip=half}}
\makeatother
\usepackage{xcolor}
\makeatletter
\ifx\paragraph\undefined\else
  \let\oldparagraph\paragraph
  \renewcommand{\paragraph}{
    \@ifstar
      \xxxParagraphStar
      \xxxParagraphNoStar
  }
  \newcommand{\xxxParagraphStar}[1]{\oldparagraph*{#1}\mbox{}}
  \newcommand{\xxxParagraphNoStar}[1]{\oldparagraph{#1}\mbox{}}
\fi
\ifx\subparagraph\undefined\else
  \let\oldsubparagraph\subparagraph
  \renewcommand{\subparagraph}{
    \@ifstar
      \xxxSubParagraphStar
      \xxxSubParagraphNoStar
  }
  \newcommand{\xxxSubParagraphStar}[1]{\oldsubparagraph*{#1}\mbox{}}
  \newcommand{\xxxSubParagraphNoStar}[1]{\oldsubparagraph{#1}\mbox{}}
\fi
\makeatother

\usepackage{longtable,booktabs,array}
\usepackage{calc} 
\usepackage{etoolbox}
\makeatletter
\patchcmd\longtable{\par}{\if@noskipsec\mbox{}\fi\par}{}{}
\makeatother
\IfFileExists{footnotehyper.sty}{\usepackage{footnotehyper}}{\usepackage{footnote}}
\makesavenoteenv{longtable}
\usepackage{graphicx}
\makeatletter
\def\maxwidth{\ifdim\Gin@nat@width>\linewidth\linewidth\else\Gin@nat@width\fi}
\def\maxheight{\ifdim\Gin@nat@height>\textheight\textheight\else\Gin@nat@height\fi}
\makeatother
\setkeys{Gin}{width=\maxwidth,height=\maxheight,keepaspectratio}
\makeatletter
\def\fps@figure{htbp}
\makeatother

\makeatletter
\@ifpackageloaded{caption}{}{\usepackage{caption}}
\AtBeginDocument{%
\ifdefined\contentsname
  \renewcommand*\contentsname{Table of contents}
\else
  \newcommand\contentsname{Table of contents}
\fi
\ifdefined\listfigurename
  \renewcommand*\listfigurename{List of Figures}
\else
  \newcommand\listfigurename{List of Figures}
\fi
\ifdefined\listtablename
  \renewcommand*\listtablename{List of Tables}
\else
  \newcommand\listtablename{List of Tables}
\fi
\ifdefined\figurename
  \renewcommand*\figurename{Figure}
\else
  \newcommand\figurename{Figure}
\fi
\ifdefined\tablename
  \renewcommand*\tablename{Table}
\else
  \newcommand\tablename{Table}
\fi
}
\@ifpackageloaded{float}{}{\usepackage{float}}
\floatstyle{ruled}
\@ifundefined{c@chapter}{\newfloat{codelisting}{h}{lop}}{\newfloat{codelisting}{h}{lop}[chapter]}
\floatname{codelisting}{Listing}

\makeatother
\makeatletter
\@ifpackageloaded{caption}{}{\usepackage{caption}}
\@ifpackageloaded{subcaption}{}{\usepackage{subcaption}}
\makeatother

\ifLuaTeX
  \usepackage{selnolig}  
\fi
\usepackage[]{natbib}
\usepackage{bookmark}

\IfFileExists{xurl.sty}{\usepackage{xurl}}{} 
\hypersetup{
  pdftitle={Title},
  pdfauthor={Author 1; Author 2},
  pdfkeywords={3 to 6 keywords, that do not appear in the title},
  colorlinks=true,
  linkcolor={blue},
  filecolor={Maroon},
  citecolor={Blue},
  urlcolor={Blue},
  pdfcreator={LaTeX via pandoc}}

\usepackage{bbm}
\usepackage{siunitx}
\newtheorem{theorem}{Theorem}[section]

\newtheorem{proposition}[theorem]{Proposition}

\usepackage{tikz}
\usetikzlibrary{shapes.geometric, arrows.meta, positioning, calc, fit, backgrounds, shadows}

\newcommand{\anon}{1}

\begin{document}

\def\spacingset#1{\renewcommand{\baselinestretch}%
{#1}\small\normalsize} \spacingset{1}


\if1\anon
{
  \title{\bf Hierarchical Rank Aggregation: A Unified Framework for Conformal Prediction}
  \author{Lan Wei\\
    Institute of Statistics and Big Data, Renmin University of China\\
    and \\
    Yi Ding\\
    School of Mathematics and Statistics, Xi'an Jiaotong University\\
    and\\
    Wenlin Dai$^*$ \\
    Institute of Statistics and Big Data, Renmin University of China\\
    and \\
    Xuehu Zhu$^*$\\
    School of Mathematics and Statistics, Xi'an Jiaotong University}
  \maketitle
} \fi

\if0\anon
{
  \title{\bf Hierarchical Rank Aggregation: A Unified Framework for Conformal Prediction}
  \maketitle
} \fi

\bigskip
\begin{abstract}
We propose Hierarchical Rank Aggregation (HRA), a rank-based framework for multivariate conformal prediction. Classical score-based methods compress multidimensional structure into scalar summaries. This distorts geometry, reduces dimensional adaptivity, and risks covering zero-density regions. HRA instead builds valid prediction sets through layer-wise rank consensus. It applies localized discrepancy operators across sequential coordinate tiers, combining the distribution-free robustness of ordinal ranking with the geometric clarity of metric evaluations. Theoretically, HRA achieves envelope fidelity and local ordinal stability. This circumvents the rank volatility implied by Arrow's Impossibility Theorem under sample augmentation. The resulting prediction regions are decoupled, geometrically transparent hyper-rectangles. Moreover, the hierarchical design prevents over-expansion into empty domains, regardless of the discrepancy metric used. Experiments on synthetic vector distributions, functional trajectories, and satellite remote sensing benchmarks show that HRA produces compact, adaptive prediction sets with exact finite-sample coverage.
\end{abstract}

\noindent%
\vfill

\newpage
\spacingset{1.8} 

\section{Introduction}
\label{Section1}
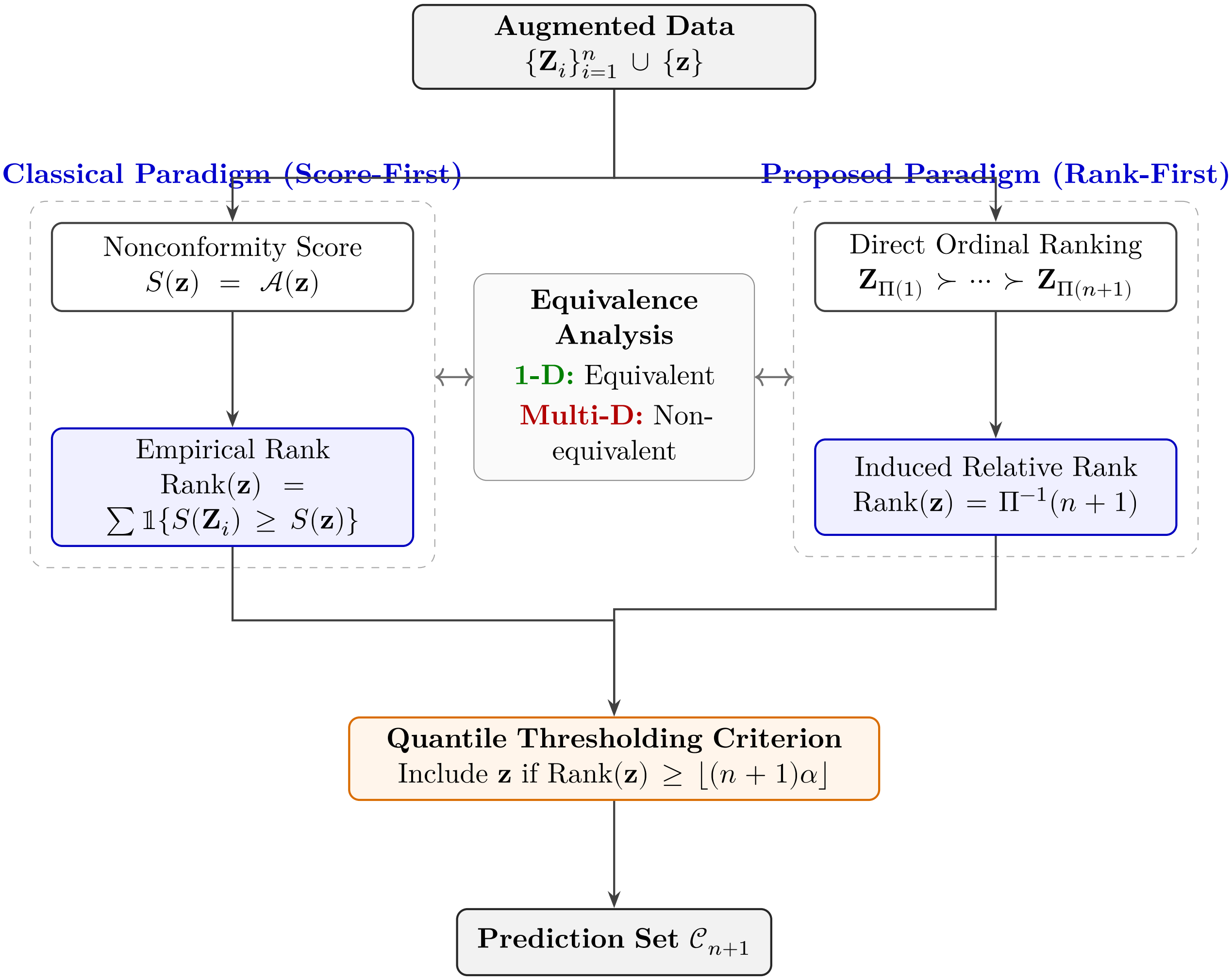
\begin{figure}[htbp]
\centering
\begin{tikzpicture}

    \tikzset{
        base_top/.style = {
            rectangle, 
            rounded corners=4pt, 
            draw=black!75, 
            thick, 
            align=center, 
            font=\small,
            inner xsep=6pt,
            inner ysep=4pt,
            fill=white,
            text width=4.5cm,      
            minimum height=1.2cm   
        },
        base_bottom/.style = {
            rectangle, 
            rounded corners=4pt, 
            draw=blue!75!black, 
            thick, 
            align=center, 
            font=\small,
            inner xsep=6pt,
            inner ysep=4pt,
            fill=blue!6,
            text width=4.5cm,      
            minimum height=1.3cm   
        },
        io/.style = {
            rectangle,
            rounded corners=4pt,
            draw=black!85,
            thick,
            align=center,
            font=\small\bfseries,
            fill=gray!10,
            text width=5.2cm,
            minimum height=0.9cm
        },
        box/.style = {
            draw=black!35, 
            dashed, 
            rounded corners=6pt, 
            inner sep=8pt          
        },
        arr/.style = {
            -Stealth, 
            thick, 
            draw=black!75
        },
        comp_box/.style = {
            rectangle,
            rounded corners=5pt,
            draw=black!45,
            fill=gray!4,
            align=center,
            font=\small,
            inner xsep=6pt,
            inner ysep=6pt,
            text width=3.4cm
        }
    }

    \node [io] (data) at (0, 4.2) {Augmented Data $\{\mathbf{Z}_i\}_{i=1}^n \cup \{\mathbf{z}\}$};

    \node [base_top] (score) at (-5.2, 1.2) {Nonconformity Score\\ $S(\mathbf{z}) = \mathcal{A}(\mathbf{z})$};
    \node [base_bottom] (rank1) at (-5.2, -1.8) {Empirical Rank\\ $\text{Rank}(\mathbf{z}) = \sum \mathbbm{1}\{S(\mathbf{Z}_i) \ge S(\mathbf{z})\}$};

    \node [base_top] (rank2) at (5.2, 1.2) {Direct Ordinal Ranking\\ $\mathbf{Z}_{\Pi(1)} \succ \dots \succ \mathbf{Z}_{\Pi(n+1)}$};
    \node [base_bottom] (score2) at (5.2, -1.8) {Induced Relative Rank\\ $\text{Rank}(\mathbf{z}) = \Pi^{-1}(n+1)$};

    \node [box, fit=(score) (rank1), label={[font=\small\bfseries\color{blue!80!black}]above:Classical Paradigm (Score-First)}] (p1) {};
    \node [box, fit=(rank2) (score2), label={[font=\small\bfseries\color{blue!80!black}]above:Proposed Paradigm (Rank-First)}] (p2) {};

    \node [comp_box] (comp) at (0, -0.3) {
        \textbf{Equivalence Analysis}\\[2pt]
        {\color{green!50!black}\textbf{1-D:}} Equivalent\\[2pt]
        {\color{red!70!black}\textbf{Multi-D:}} Non-equivalent
    };

    \node [base_top, text width=6.8cm, minimum height=0.9cm, fill=orange!8, draw=orange!85!black] (thresh) at (0, -5.5) {
        \textbf{Quantile Thresholding Criterion}\\ 
        Include $\mathbf{z}$ if $\text{Rank}(\mathbf{z}) \ge \lfloor (n+1)\alpha \rfloor$
    };

    \node [io, text width=4.0cm] (set) at (0, -8.0) {Prediction Set $\mathcal{C}_{n+1}$};

    \draw [arr] (data.south) -- ++(0,-1.2) -| (score.north);
    \draw [arr] (data.south) -- ++(0,-1.2) -| (rank2.north);

    \draw [arr] (score) -- (rank1);
    \draw [arr] (rank2) -- (score2);

    \draw [<->, thick, draw=black!55] (p1.east |- comp) -- (comp.west);
    \draw [<->, thick, draw=black!55] (comp.east) -- (p2.west |- comp);

    \draw [arr] (rank1.south) |- ++(0,-1.0) -| (thresh.north);
    \draw [arr] (score2.south) |- ++(0,-1.0) -| (thresh.north);

    \draw [arr] (thresh.south) -- (set.north);

\end{tikzpicture}
\caption{Comparison of the classical \textbf{Score-First} and proposed \textbf{Rank-First} Conformal Prediction paradigms, illustrating their structural divergence in multivariate domains.}
\label{fig:conformal_paradigm_unified}
\end{figure}

Conformal Prediction \citep{vovk1999machine,vovk2005algorithmic,shafer2008tutorial} has emerged as a rigorous framework for distribution-free uncertainty quantification. In an unconditional setting, consider a sequence of exchangeable random elements $\{\mathbf{Z}_{i}\}_{i=1}^n$ taking values in a measurable space $\mathcal{Z} \subseteq \mathbb{R}^d$. The primary goal is to construct a valid prediction set $\mathcal{C}_{n+1} \subseteq \mathcal{Z}$ that satisfies $P(\mathbf{Z}_{n+1} \in \mathcal{C}_{n+1}) \ge 1 - \alpha$ for a user-specified nominal error rate $\alpha \in (0,1)$. Classical constructions rely on a scalar nonconformity function $\mathcal{A}: \mathcal{Z} \to \mathbb{R}$ to quantify the degree of anomaly of an observation, subsequently evaluating the empirical rank of $\mathcal{A}(\mathbf{Z}_{n+1})$ within the augmented sequence $\{ \mathcal{A}(\mathbf{Z}_i) \}_{i=1}^{n+1}$ (Figure~\ref{fig:conformal_paradigm_unified}, left branch):
\begin{equation}
    \mathcal{C}_{n+1} = \left\{ \mathbf{z} \in \mathcal{Z} \Big| \frac{1 + \sum_{i=1}^{n} \mathbbm{1}\{ \mathcal{A}(\mathbf{Z}_{i}) \ge \mathcal{A}(\mathbf{z}) \}}{n+1} > \alpha \right\}.
\end{equation}

A vast literature on score-based conformal prediction has been established for univariate and multivariate settings \citep{fontana2023conformal}. Methodologically, existing approaches can be broadly categorized by how the nonconformity score is determined. Full conformal methods employ an a priori specified fixed score function—such as standard $L^p$ norms \citep{vovk1999machine,vovk2005algorithmic}. In contrast, split conformal frameworks \citep{papadopoulos2002inductive} partition the available data into a proper training set and a calibration set. The training subset is utilized to fit a statistical model or density estimator that yields an adaptive nonconformity score \citep{romano2020classification}, which is subsequently calibrated on the held-out calibration sequence to construct the prediction region. Common instantiations include calibrated distance and transportation metrics \citep{diquigiovanni2022conformal,ajroldi2023conformal,klein2025multivariate}, minimum volume set and optimal classifier estimators \citep{scott2005learning,stutz2021learning,braun2026minimum}, and kernel-based density level set approximations \citep{lei2013distribution}.

Despite their empirical versatility, scalar score-based formulations exhibit fundamental structural limitations when extended to multivariate domains \citep{aggarwal2001surprising,papaspiliopoulos2020high}. First, projecting multidimensional geometry onto a one-dimensional score space often fails to capture the intrinsic morphology of the underlying distribution. For canonical metrics or contour-based scores, varying the nominal miscoverage level $\alpha$ typically produces a sequence of prediction regions that are merely homothetic or rigid scalings of a fixed geometric shape. Second, collapsing multivariate data observations into a single scalar statistic inevitably induces information loss and susceptibility to concentration phenomena. When data lie in high dimensions or concentrate near lower-dimensional manifolds (such as thin shells around a $L^p$ sphere), empirical nonconformity scores become asymptotically indistinguishable. This degeneracy diminishes the discriminative power of empirical rank, which ultimately leads to conservative, inflated, or vacuous prediction regions.

These geometric and statistical shortcomings arise directly from forcing multivariate data through an intermediate scalar mapping. However, a deeper examination of conformal prediction reveals that exact finite-sample coverage does not inherently require a cardinal scoring function $\mathcal{A}: \mathcal{Z} \to \mathbb{R}$. The mathematical validity of conformal inference is strictly based on ordinal relations: under exchangeability and distributional symmetry, the rank of the candidate observation relative to the calibration sequence is uniformly distributed over $\{1, \dots, n+1\}$ \citep{vovk2005algorithmic}. Therefore, the intermediate scalar projection is methodologically redundant and constitutes the primary source of geometric distortion.

Motivated by this insight, we propose a paradigm shift from score-based compression towards a \textit{Rank-First} geometry (Figure~\ref{fig:conformal_paradigm_unified}, right branch). Instead of computing a scalar score for each observation and sorting the resulting values, we directly evaluate the mutual geometric relationships among points using a permutation-equivariant ranking operator $\mathcal{R}$. For any augmented sample $\mathcal{D}_{n+1}(\mathbf{z}) = \{\mathbf{Z}_1, \dots, \mathbf{Z}_n, \mathbf{z}\}$, the operator $\mathcal{R}$ induces a permutation $\Pi$ that yields a total ordering of the typicality:
\begin{equation}
    \mathbf{Z}_{\Pi(1)} \succ \mathbf{Z}_{\Pi(2)} \succ \dots \succ \mathbf{Z}_{\Pi(n+1)},\nonumber
\end{equation}
where $\mathbf{Z}_{\Pi(1)}$ designates the most representative point and $\mathbf{Z}_{\Pi(n+1)}$ represents the most extreme outlier.

Let $\tau(\mathbf{z}; \{\mathbf{Z}_i\}_{i=1}^n \cup \{\mathbf{z}\}) = \Pi^{-1}(n+1) \in \{1, \dots, n+1\}$ denote the induced rank of the candidate query point $\mathbf{z}$ within the augmented sequence. The corresponding rank-based prediction region is defined as:
\begin{equation}
    \mathcal{C}_{n+1} = \left\{ \mathbf{z} \in \mathcal{Z} \;\middle|\; \frac{\tau(\mathbf{z}; \{\mathbf{Z}_i\}_{i=1}^n \cup \{\mathbf{z}\})}{n+1} > \alpha \right\}.
\end{equation}

In fact, the relational rank statistic $\tau(\mathbf{Z}_{n+1}; \{\mathbf{Z}_i\}_{i=1}^{n+1})$ can be intrinsically viewed as an exchangeable nonconformity score within the classical conformal inference framework. Because the underlying ranking operator $\mathcal{R}$ is permutation-equivariant, evaluating $\tau$ throughout the augmented calibration set preserves the joint exchangeability of the augmented sample $\{\mathbf{Z}_i\}_{i=1}^{n+1}$. Consequently, the standard non-asymptotic validity of conformal prediction\citep{vovk2005algorithmic,shafer2008tutorial} applies directly: for any nominal significance level $\alpha \in (0, 1)$, the constructed prediction region $\mathcal{C}_{n+1}$ guarantees valid marginal coverage with $\mathbb{P}(\mathbf{Z}_{n+1} \in \mathcal{C}_{n+1}) \ge 1 - \alpha$. Under the mild condition that ties occur with probability zero, the finite-sample coverage is sharply bounded within $[1 - \alpha, \, 1 - \alpha + 1/(n+1))$, inheriting the distribution-free exact calibration guarantees of standard conformal prediction.

As summarized in Figure~\ref{fig:conformal_paradigm_unified}, while these two paradigms are topologically equivalent in univariate settings ($\mathcal{Z} \subseteq \mathbb{R}$), they diverge fundamentally in multivariate domains ($\mathcal{Z}\subseteq \mathbb{R}^{d}$, $d \ge 2$). Scalar scoring simplifies ordering by projecting multivariate data observations onto $\mathbb{R}$, yet frequently introduces arbitrary geometric distortions. Conversely, direct ordinal ranking respects the intrinsic manifold structure of multivariate distributions.

To the best of our knowledge, existing multivariate conformal prediction methodologies rely almost exclusively on scalar-valued scoring functions, whereas a fully rank-based conformal framework remains largely unexplored. A fundamental theoretical bottleneck explains why pure rank-based constructions have not been directly integrated into conformal inference: \textit{Arrow's Impossibility Theorem}\citep{arrow1950difficulty,arrow2012social} in social choice theory dictates that aggregating multidimensional preferences into a consensus global ordering without violating basic axioms of rationality is generally intractable. In the context of predictive inference, introducing an unobserved candidate point $\mathbf{z}$ typically perturbs the relative ranking of the calibration samples. Without a fixed ordering, one cannot determine a priori which subset of reference observations constitutes the ``typical'' core in the absence of $\mathbf{z}$, effectively paralyzing the mechanism required to construct the prediction set. Consequently, even when the foundational importance of ordinal ranking is recognized, landmark methodologies \citep{romano2019conformalized,barber2023conformal} have retained scalar-valued score formulations—relying on post-hoc calibrating or reweighting heuristics to rectify scoring deficits rather than eliminating scalar compression entirely.

To resolve this challenge, we introduce a rank-based multivariate conformal prediction framework driven by \textbf{Hierarchical Rank Aggregation} (HRA). By enforcing a hierarchical aggregation rule, HRA guarantees that the addition of an unobserved candidate point $\mathbf{z}$ does not disrupt the mutual relative typicality within the reference calibration subset, while simultaneously satisfying the non-dictatorship and Pareto efficiency conditions aligned with social choice axiomatics. This stability enables the construction of the exact conformal set when $\mathbf{z}$ is unknown. Critically, we demonstrate theoretically that our ranking mechanism preserves the intrinsic topological structure of multivariate data, preventing in-envelope observations from being mischaracterized as anomalies. Furthermore, our framework constructs valid conformal prediction regions that naturally resolve into decoupled multivariate hyper-rectangles. Empirical evaluations across diverse geometries confirm that HRA yields parsimonious prediction regions with geometric adaptability.

The remainder of this paper is organized as follows. Section~\ref{Section2} presents the Hierarchical Rank Aggregation framework. Theoretical properties are developed in Section~\ref{theorems}, with detailed proofs provided in Appendix~\ref{proofs} of the Supplementary Materials. Section~\ref{Numeric} reports empirical evaluations on synthetic and real-world datasets, and Section~\ref{conclusion} concludes the paper. Additionally, Section~\ref{app1} of the Supplementary Materials provides an illustrative Olympic Games case study (Table~\ref{olympic_games}) comparing score-based approaches (Modulated $L^\infty$ Norm \citep{rockafellar1997convex,diquigiovanni2022conformal}, Borda Count, and Plackett-Luce \citep{luce1959individual,plackett1975analysis}) and rank formulations (Spearman's Footrule \citep{spearman1906footrule} and the Schulze Method \citep{schulze2011new}) cataloged in Sections~\ref{app:scoring} and \ref{app:ranking}, alongside our framework in Section~\ref{app:HRA}.

\section{Hierarchical Rank Aggregation Framework}
\label{Section2}
To address the dual limitations of geometric arbitrariness in score-based methods and structural instability in classical rank-based paradigms, we introduce the \textbf{Hierarchical Rank Aggregation} framework. Rather than evaluating static rank summaries directly, our approach introduces a hybrid aggregation engine that preserves distribution-free robustness while dynamically deploying localized metric scores to guide sequential rank consensus. Analogous to the lexicographical sorting logic of an Olympic medal table—where priority is allocated sequentially across discrete competitive tiers—the proposed framework establishes a global ordering via structured, multi-tier filtering across multivariate coordinate rankings.

Consider a multivariate dataset $\mathcal{Z} = \{\mathbf{Z}_{1}, \cdots, \mathbf{Z}_{n}\}$ where each instance $\mathbf{Z}_{i} = (z_{i,1}, \cdots, z_{i,d}) \in \mathbb{R}^d$ comprises $d$ attributes ($1 \le i \le n$). For each coordinate $j \in \{1, \dots, d\}$, the marginal observations $\{z_{1,j}, \dots, z_{n,j}\}$ are ordered according to a pre-specified criterion—such as ascending magnitudes, descending magnitudes, or outward-center metrics based on standardized deviations from the marginal mean. Let $r_{i,j} \in \{1, \dots, n\}$ denote the resulting coordinate-wise rank of instance $\mathbf{Z}_{i}$ along dimension $j$, and let $\mathbf{N}_{i} = (r_{i,1}, \dots, r_{i,d})$ represent its associated multi-attribute rank vector.

The core principle of Hierarchical Rank Aggregation is to construct a consensus hierarchy through sequential, tier-by-tier comparisons across the coordinate rank levels $r \in \{1, \dots, n\}$:
\begin{enumerate}
    \item \textbf{Tier-1 Priority Allocation:} The framework first isolates the subset of instances that attain a primary rank along at least one coordinate, namely $\{\mathbf{Z}_{i} : \exists j \text{ such that } r_{i,j} = 1\}$. These instances are prioritized at the top of the consensus hierarchy, while instances lacking any primary coordinates ($\forall j, r_{i,j} > 1$) are provisionally relegated to lower echelons.
    \item \textbf{Sequential Tier Progression:} To resolve ties among instances occupying the same rank tier, or to recursively partition the remaining lower-echelon instances, the framework evaluates subsequent rank levels $r = 2, 3, \dots, n$ in a sequential lexicographical order.
\end{enumerate}

To evaluate instances at a given rank level $1 \le r \le n$ and facilitate granular tie-breaking, we introduce a family of localized tier scores $\{\Phi_{1}(\mathbf{Z}_{i}), \Phi_{2}(\mathbf{Z}_{i}), \dots, \Phi_{n}(\mathbf{Z}_{i})\}_{1\le i \le n}$. For each rank tier $r$, $\Phi_{r}(\mathbf{Z}_{i})$ is an abstract evaluation operator determined strictly by the active coordinate subset $\{j : r_{i,j} = r\}$, the corresponding feature entries $\{z_{i,j} : r_{i,j} = r\}$, and optionally baseline parameters estimated from the training data (e.g., coordinate-wise location $\mu_{j}$ and scale $\sigma_{j}$). By convention, instances with no active coordinates at tier $r$ receive a base score of $\Phi_{r}(\mathbf{Z}_{i}) = 0$, whereas those with at least one active entry produce $\Phi_{r}(\mathbf{Z}_{i}) > 0$.

By evaluating each entity $\mathbf{Z}_{i}$ via its sequential scores  $\{\Phi_{1}(\mathbf{Z}_{i}), \Phi_{2}(\mathbf{Z}_{i}), \cdots, \Phi_{n}(\mathbf{Z}_{i})\}_{1\le i \le n}$, we induce a strict consensus hierarchy $\mathcal{R}(\mathcal{Z})$. Formally, an instance $\mathbf{Z}_{i}$ strictly precedes $\mathbf{Z}_{j}$ in the global ordering (denoted $\mathbf{Z}_{i} \succ_{\mathcal{R}} \mathbf{Z}_{j}$) if and only if there exists a decisive tie-breaking tier $r_{0} \in \{1, \dots, n\}$ such that:
\begin{equation}
\label{eq:lexicographical_rule}
\Phi_{r}(\mathbf{Z}_{i}) = \Phi_{r}(\mathbf{Z}_{j}) \quad \forall r < r_{0}, \quad \text{and} \quad \Phi_{r_{0}}(\mathbf{Z}_{i}) > \Phi_{r_{0}}(\mathbf{Z}_{j}).
\end{equation}

Depending on analytical requirements and the desired boundary geometry, the localized operator $\Phi_{r}(\mathbf{Z}_{i})$ on non-empty active coordinate sets $\{j : r_{i,j} = r\} \neq \emptyset$ can be flexibly configured:
\begin{itemize}
    \item \textbf{HRA-$L^{\infty}$:} Evaluates the worst-case standardized extremity within tier $r$:
    \begin{equation}
        \Phi_{r}(\mathbf{Z}_{i}) = \max_{j : r_{i,j} = r} \left| \frac{z_{i,j} - \mu_{j}}{\sigma_{j}} \right|.
    \end{equation}
    \item \textbf{HRA-$L^1$:} Aggregates total standardized deviations across all active coordinates within tier $r$:
    \begin{equation}
        \Phi_{r}(\mathbf{Z}_{i}) = \sum_{j : r_{i,j} = r} \left| \frac{z_{i,j} - \mu_{j}}{\sigma_{j}} \right|.
    \end{equation}
    \item \textbf{HRA-$L^0$:} Measures the active coordinate multiplicity via:
    \begin{equation}
        \Phi_{r}(\mathbf{Z}_{i}) = \sum_{j : r_{i,j} = r} 1,
    \end{equation}
    which recovering the discrete combinatorial formulation of Extremal Depth \citep{narisetty2016extremal}.
\end{itemize}

In practice, since HRA-$L^{\infty}$ and HRA-$L^{1}$ can still equal zero when $\{j : r_{i,j} = r\} \neq \emptyset$, a small constant shift is added to $\Phi_{r}(\mathbf{Z}_{i})$ whenever the active set is non-empty to distinguish it from the empty case without changing the score comparisons.

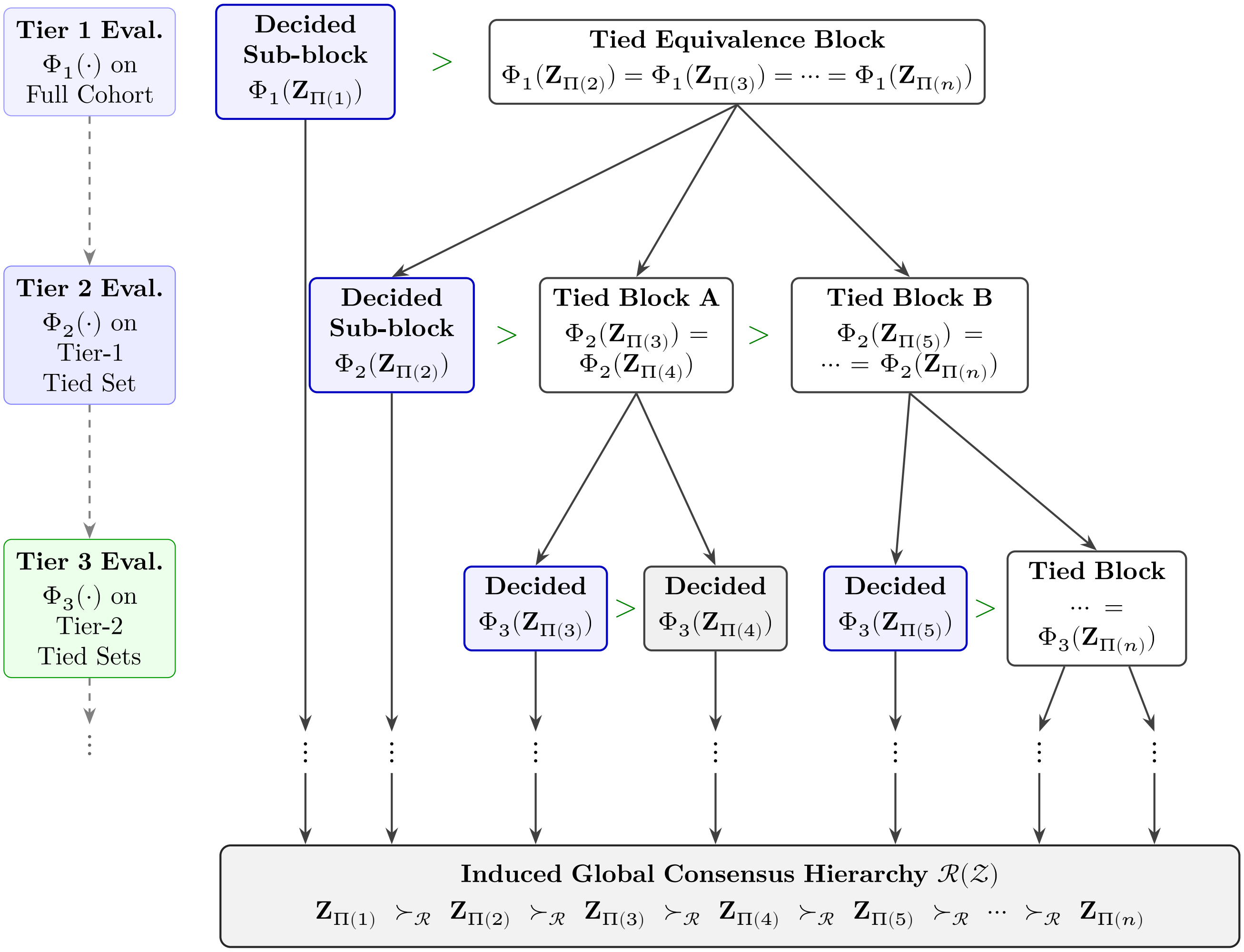
\begin{figure}[htbp]
\centering
\begin{tikzpicture}[
    every node/.append style={font=\footnotesize},
    base/.style = {
        rectangle, 
        rounded corners=3pt, 
        draw=black!75, 
        thick, 
        align=center, 
        fill=white,
        inner xsep=4pt,
        inner ysep=4pt
    },
    highlight/.style = {
        base, 
        fill=blue!6, 
        draw=blue!75!black
    },
    io/.style = {
        rectangle,
        rounded corners=4pt,
        draw=black!85,
        thick,
        align=center,
        font=\footnotesize\bfseries,
        fill=gray!10,
        inner xsep=8pt,
        inner ysep=7pt
    },
    arr/.style = {
        -Stealth, 
        thick, 
        draw=black!75
    },
    comp_box/.style = {
        rectangle,
        rounded corners=3pt,
        align=center,
        inner xsep=4pt,
        inner ysep=5pt
    },
    rel/.style = {
        font=\normalsize\bfseries,
        text=green!50!black
    }
]

    \node [comp_box, text width=2.1cm, fill=blue!5, draw=blue!40] (l_t1) at (-6.8, 0) {
        \textbf{Tier 1 Eval.}\\[1.5pt]
        $\Phi_1(\cdot)$ on\\
        Full Cohort
    };
    
    \node [comp_box, text width=2.1cm, fill=blue!8, draw=blue!50] (l_t2) at (-6.8, -3.8) {
        \textbf{Tier 2 Eval.}\\[1.5pt]
        $\Phi_2(\cdot)$ on\\
        Tier-1 Tied Set
    };
    
    \node [comp_box, text width=2.1cm, fill=green!8, draw=green!60!black] (l_t3) at (-6.8, -7.6) {
        \textbf{Tier 3 Eval.}\\[1.5pt]
        $\Phi_3(\cdot)$ on\\
        Tier-2 Tied Sets
    };
    
    \node [font=\boldmath\normalsize, text=black!60] (l_dots) at (-6.8, -9.5) {$\vdots$};

    \node [highlight, text width=2.2cm] (t1_top) at (-3.8, 0) {
        \textbf{Decided Sub-block}\\[2pt]
        $\Phi_1(\mathbf{Z}_{\Pi(1)})$
    };
    \node [rel] (gt1_1) at (-1.9, 0) {$>$};

    \node [base, text width=6.6cm] (t1_tied) at (2.2, 0) {
        \textbf{Tied Equivalence Block}\\[2pt]
        $\Phi_1(\mathbf{Z}_{\Pi(2)}) = \Phi_1(\mathbf{Z}_{\Pi(3)}) = \dots = \Phi_1(\mathbf{Z}_{\Pi(n)})$
    };

    \node [highlight, text width=2.0cm] (t2_dec) at (-2.6, -3.8) {
        \textbf{Decided Sub-block}\\[2pt]
        $\Phi_2(\mathbf{Z}_{\Pi(2)})$
    };
    \node [rel] (gt2_1) at (-1.0, -3.8) {$>$};

    \node [base, text width=2.4cm] (t2_tiedA) at (0.8, -3.8) {
        \textbf{Tied Block A}\\[2pt]
        $\Phi_2(\mathbf{Z}_{\Pi(3)}) = \Phi_2(\mathbf{Z}_{\Pi(4)})$
    };
    \node [rel] (gt2_2) at (2.5, -3.8) {$>$};

    \node [base, text width=3.0cm] (t2_tiedB) at (4.6, -3.8) {
        \textbf{Tied Block B}\\[2pt]
        $\Phi_2(\mathbf{Z}_{\Pi(5)}) = \dots = \Phi_2(\mathbf{Z}_{\Pi(n)})$
    };

    \node [highlight, text width=1.7cm] (t3_a1) at (-0.6, -7.6) {
        \textbf{Decided}\\[2pt]
        $\Phi_3(\mathbf{Z}_{\Pi(3)})$
    };
    \node [rel] (gt3_1) at (0.65, -7.6) {$>$};

    \node [base, fill=gray!12, text width=1.7cm] (t3_a2) at (1.9, -7.6) {
        \textbf{Decided}\\[2pt]
        $\Phi_3(\mathbf{Z}_{\Pi(4)})$
    };
    \node [rel] (gt3_2) at (3.15, -7.6) {$ $};

    \node [highlight, text width=1.7cm] (t3_b1) at (4.4, -7.6) {
        \textbf{Decided}\\[2pt]
        $\Phi_3(\mathbf{Z}_{\Pi(5)})$
    };
    \node [rel] (gt3_3) at (5.65, -7.6) {$>$};

    \node [base, text width=2.2cm] (t3_b2) at (7.2, -7.6) {
        \textbf{Tied Block}\\[2pt]
        $\dots = \Phi_3(\mathbf{Z}_{\Pi(n)})$
    };

    \node [font=\normalsize] (dots_1) at (-3.8, -9.6) {$\vdots$};
    \node [font=\normalsize] (dots_2) at (-2.6, -9.6) {$\vdots$};
    \node [font=\normalsize] (dots_3) at (-0.6, -9.6) {$\vdots$};
    \node [font=\normalsize] (dots_4) at (1.9, -9.6) {$\vdots$};
    \node [font=\normalsize] (dots_5) at (4.4, -9.6) {$\vdots$};
    \node [font=\normalsize] (dots_6) at (6.4, -9.6) {$\vdots$};
    \node [font=\normalsize] (dots_n) at (8.0, -9.6) {$\vdots$};

    \node [io, text width=13.6cm] (output) at (2.1, -11.6) {
        \textbf{Induced Global Consensus Hierarchy} $\mathcal{R}(\mathcal{Z})$\\[2.5pt]
        $\mathbf{Z}_{\Pi(1)} \succ_{\mathcal{R}} \mathbf{Z}_{\Pi(2)} \succ_{\mathcal{R}} \mathbf{Z}_{\Pi(3)} \succ_{\mathcal{R}} \mathbf{Z}_{\Pi(4)} \succ_{\mathcal{R}} \mathbf{Z}_{\Pi(5)} \succ_{\mathcal{R}} \dots \succ_{\mathcal{R}} \mathbf{Z}_{\Pi(n)}$
    };

    \draw [arr] (t1_tied.south) -- (t2_dec.north);
    \draw [arr] (t1_tied.south) -- (t2_tiedA.north);
    \draw [arr] (t1_tied.south) -- (t2_tiedB.north);

    \draw [arr] (t2_tiedA.south) -- (t3_a1.north);
    \draw [arr] (t2_tiedA.south) -- (t3_a2.north);

    \draw [arr] (t2_tiedB.south) -- (t3_b1.north);
    \draw [arr] (t2_tiedB.south) -- (t3_b2.north);

    \draw [arr] ([xshift=-0.45cm]t3_b2.south) -- (dots_6.north);
    \draw [arr] ([xshift=0.45cm]t3_b2.south) -- (dots_n.north);

    \draw [arr] (t1_top.south) -- (dots_1.north);
    \draw [arr] (dots_1.south) -- (dots_1.south |- output.north);

    \draw [arr] (t2_dec.south) -- (dots_2.north);
    \draw [arr] (dots_2.south) -- (dots_2.south |- output.north);

    \draw [arr] (t3_a1.south) -- (dots_3.north);
    \draw [arr] (dots_3.south) -- (dots_3.south |- output.north);

    \draw [arr] (t3_a2.south) -- (dots_4.north);
    \draw [arr] (dots_4.south) -- (dots_4.south |- output.north);

    \draw [arr] (t3_b1.south) -- (dots_5.north);
    \draw [arr] (dots_5.south) -- (dots_5.south |- output.north);

    \draw [arr] (dots_6.south) -- (dots_6.south |- output.north);
    \draw [arr] (dots_n.south) -- (dots_n.south |- output.north);

    \draw [arr, dashed, draw=black!50] (l_t1.south) -- (l_t2.north);
    \draw [arr, dashed, draw=black!50] (l_t2.south) -- (l_t3.north);
    \draw [arr, dashed, draw=black!50] (l_t3.south) -- (l_dots.north);

\end{tikzpicture}
\caption{Tree-structured cascading mechanism of Hierarchical Rank Aggregation.}
\label{fig:lexicographical_phi_pyramid}
\end{figure}

Figure~\ref{fig:lexicographical_phi_pyramid} illustrates the recursive tree-structured partitioning mechanism of Hierarchical Rank Aggregation. At each successive tier $r$, the localized operator $\Phi_r(\cdot)$ immediately fixes the relative standings of strictly separated entities while branching unresolved equivalence classes into lower-tier sub-problems. This top-down cascading filter progressively eliminates ambiguities across descending priority levels $r \in \{1, \cdots, n\}$, deterministically inducing the strict global consensus hierarchy:
\begin{equation}
\mathbf{Z}_{\Pi(1)} \succ_{\mathcal{R}} \mathbf{Z}_{\Pi(2)} \succ_{\mathcal{R}} \cdots \succ_{\mathcal{R}} \mathbf{Z}_{\Pi(n)}.
\end{equation}

In Section~\ref{app1} of Supplementary Materials details an illustrative case study using the Olympic performance matrix in Table~\ref{olympic_games}. Specifically, Subsection~\ref{app:scoring} catalogs four representative score-based approaches (Modulated $L^\infty$ Norm \citep{rockafellar1997convex,diquigiovanni2022conformal}, Borda Count, Plackett-Luce \citep{luce1959individual,plackett1975analysis}), while Subsection~\ref{app:ranking} presents two classical rank-based formulations (Spearman's Footrule \citep{spearman1906footrule} and the Schulze Method \citep{schulze2011new}). Furthermore, Subsection~\ref{app:HRA} demonstrates the operational execution of our proposed Hierarchical Rank Aggregation framework on this dataset and provides an initial comparative analysis across all candidate methodologies.

\section{Theoretical Properties of Hierarchical Rank Aggregation}
\label{theorems}

Although rank-based paradigms are designed to preserve multivariate topologies, their utility in conformal prediction relies heavily on mathematical tractability. A frequent criticism of ordinal aggregation is its perceived inability to produce conformal prediction sets that are both computationally tractable and geometrically simple.

We argue that our proposed Hierarchical Rank Aggregation bridges this divide. This framework inherits the operational strengths of classical scoring approaches, while remaining invariant to the numerical volatility that causes scalar metrics to collapse in specialized data regimes. This property ensures that the resulting conformal prediction regions are topologically faithful, geometrically tractable, and computationally efficient.

First, we show that Hierarchical Rank Aggregation successfully captures the multivariate structure of the dataset. Specifically, we establish that the lexicographical ordering over the sequential score functions satisfies a critical multi-criteria optimization property, which we formalize as envelope fidelity. This property guarantees that the aggregation mechanism respects Pareto-style dominance within the multidimensional rank space. Crucially, this theoretical guarantee holds universally and is entirely independent of the specific functional form chosen for $\Phi_{r}(\cdot)$.

\begin{theorem}[Envelope Fidelity]
\label{envelope_fidelity}
If our Hierarchical Rank Aggregator $\mathcal{R}(\mathbf{Z})$ induces a strict total ordering over the ensemble, indexed by a permutation operator $\Pi$ such that:
$$\mathbf{Z}_{\Pi(1)} \succ_{\mathcal{R}} \mathbf{Z}_{\Pi(2)} \succ_{\mathcal{R}} \dots \succ_{\mathcal{R}} \mathbf{Z}_{\Pi(n)},$$
then for any rank position $i \in \{1, \dots, n-1\}$, there exists at least one coordinate axis $j \in \{1, \dots, d\}$ such that the entity evaluated at position $\Pi(i)$ strictly dominates the lower envelope of all subordinate entities along that specific dimension. Formally:
$$\exists j \in \{1, \dots, d\}, \quad r_{\Pi(i),j} < \min_{i+1 \le t \le n} \{ r_{\Pi(t),j} \}.$$
\end{theorem}

\begin{figure}[htbp]
    \centering
    \begin{subfigure}[b]{0.32\textwidth}
        \includegraphics[width=\textwidth]{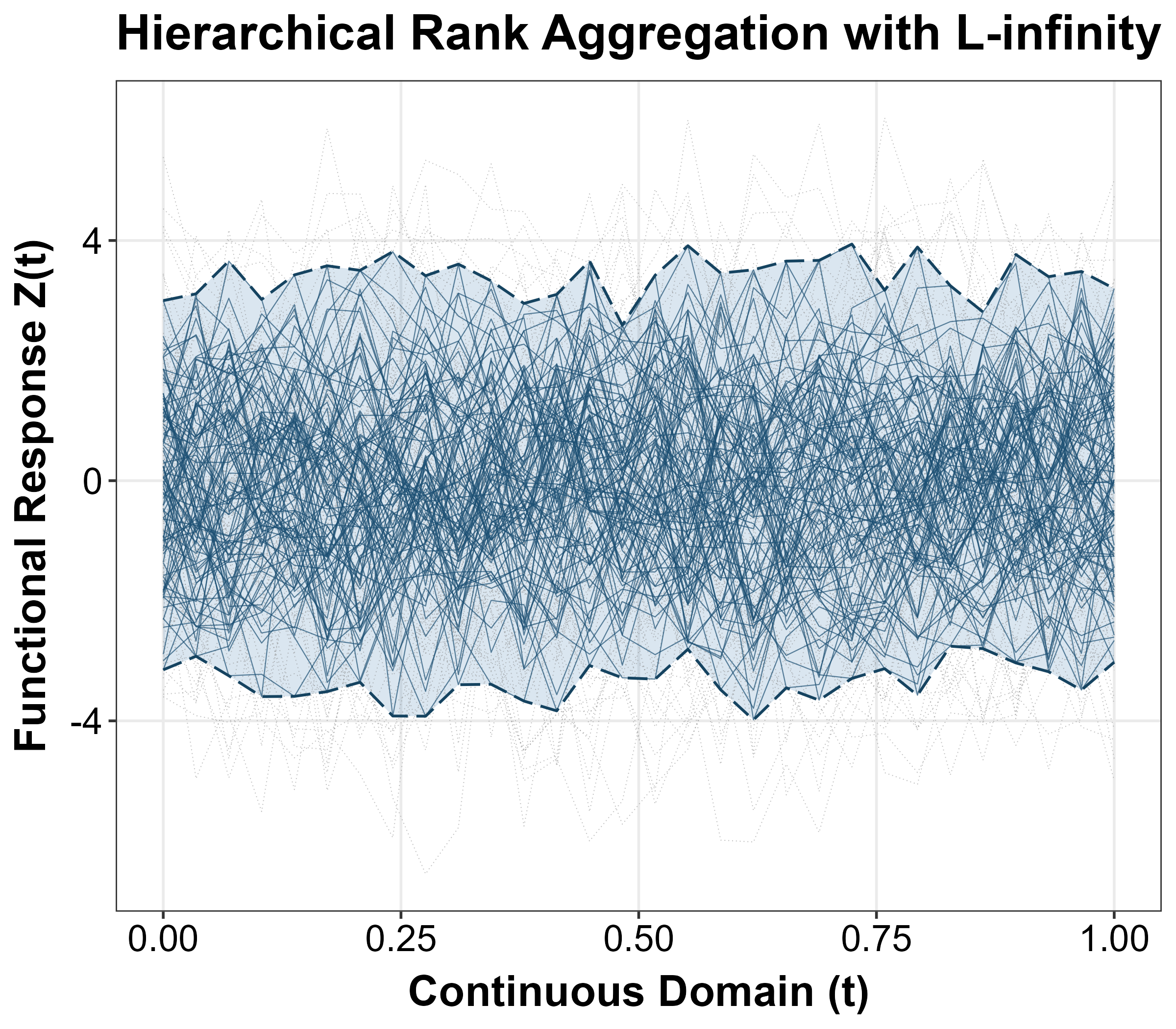}
        \caption{HRA $L^{\infty}$}
        \label{fig:envelope_fidelity_1}
    \end{subfigure}
    \hfill
    \begin{subfigure}[b]{0.32\textwidth}
        \includegraphics[width=\textwidth]{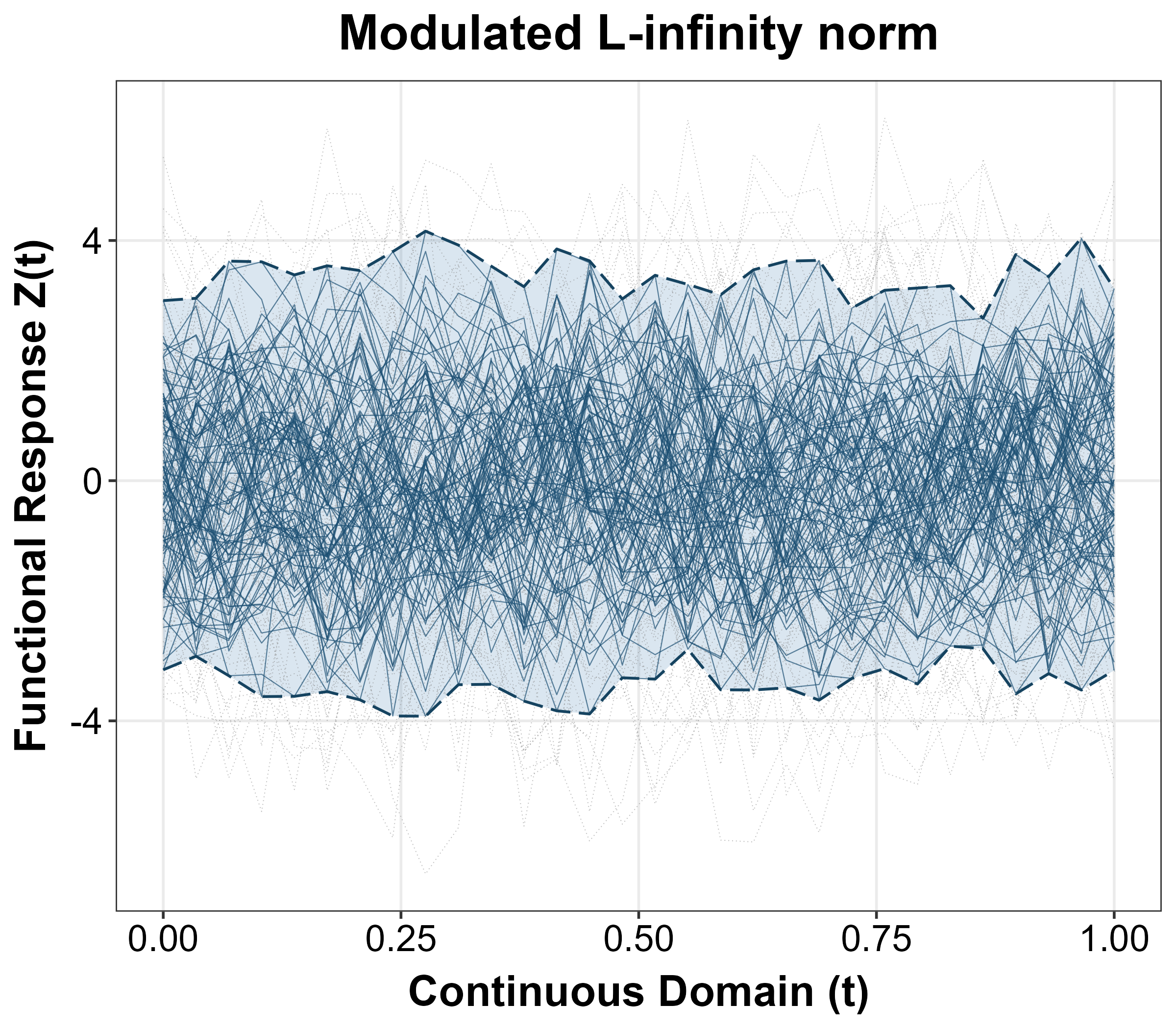}
        \caption{Modulated $L^\infty$ norm}
        \label{fig:envelope_fidelity_2}
    \end{subfigure}
    \hfill
    \begin{subfigure}[b]{0.32\textwidth}
        \includegraphics[width=\textwidth]{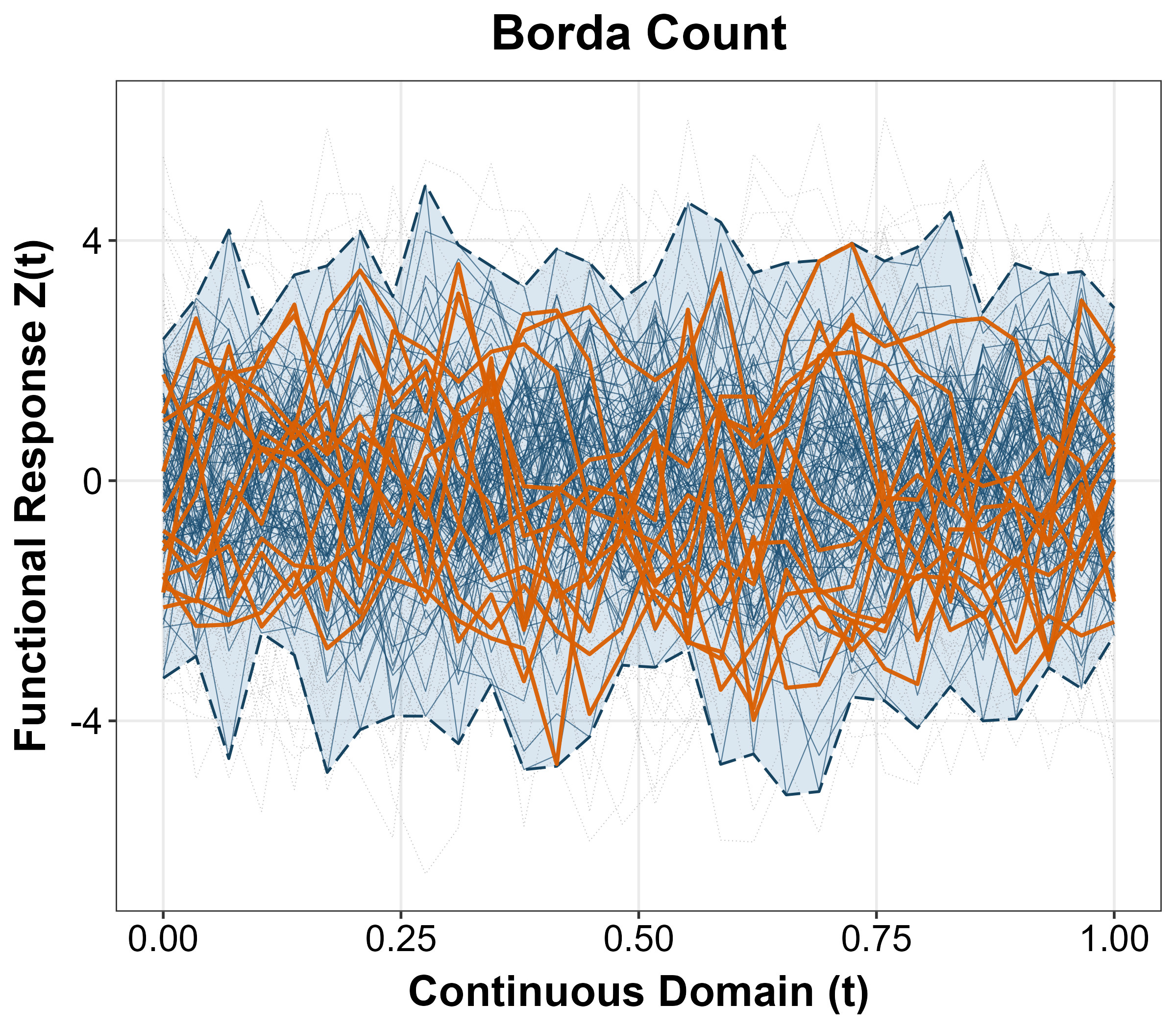}
        \caption{Borda count}
        \label{fig:envelope_fidelity_3}
    \end{subfigure}
    \hfill
    \begin{subfigure}[b]{0.32\textwidth}
        \includegraphics[width=\textwidth]{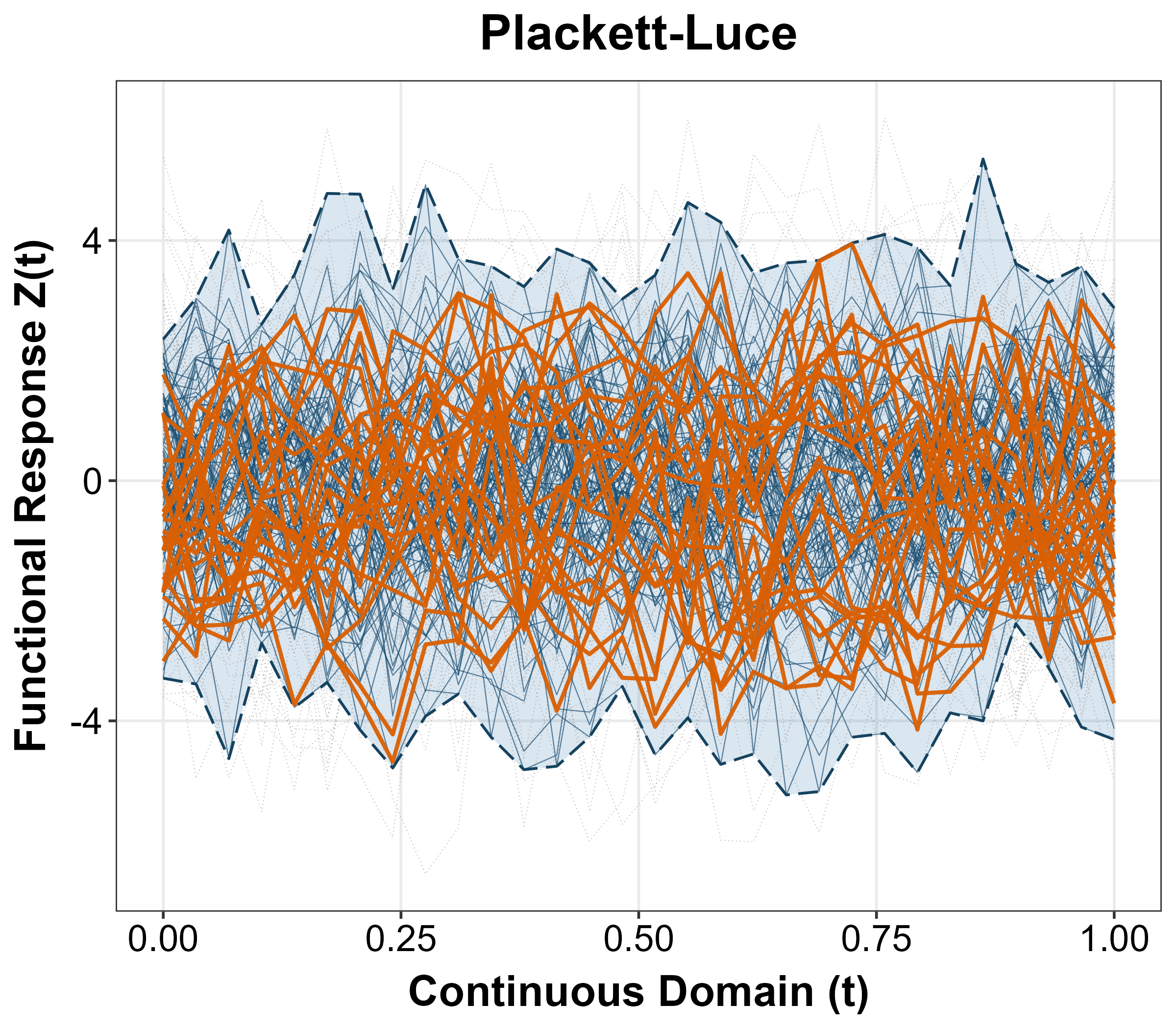}
        \caption{Plackett-Luce model}
        \label{fig:envelope_fidelity_4}
    \end{subfigure}
    \hfill
    \begin{subfigure}[b]{0.32\textwidth}
        \includegraphics[width=\textwidth]{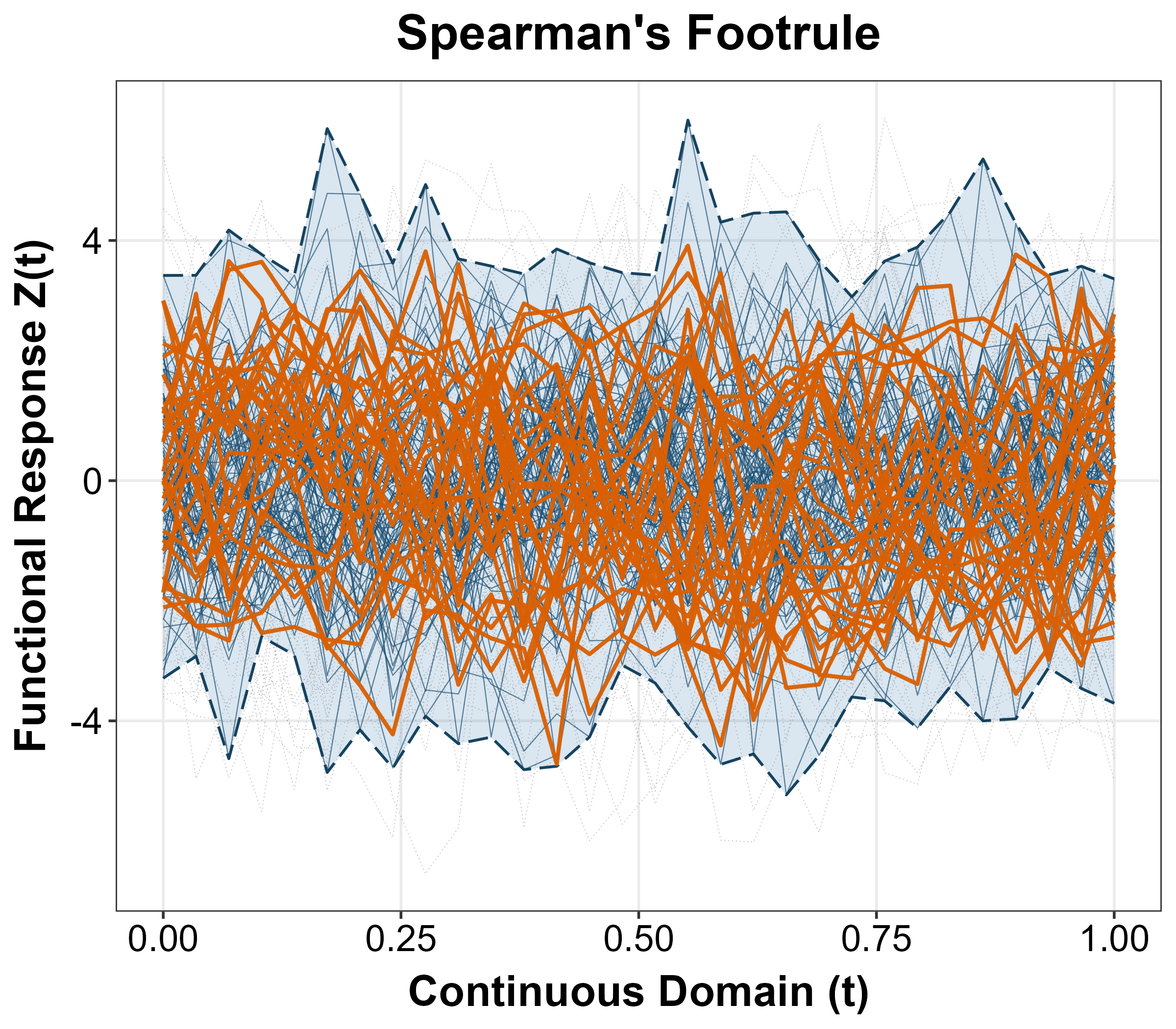}
        \caption{Spearman's footrule}
        \label{fig:envelope_fidelity_5}
    \end{subfigure}
    \hfill
    \begin{subfigure}[b]{0.32\textwidth}
        \includegraphics[width=\textwidth]{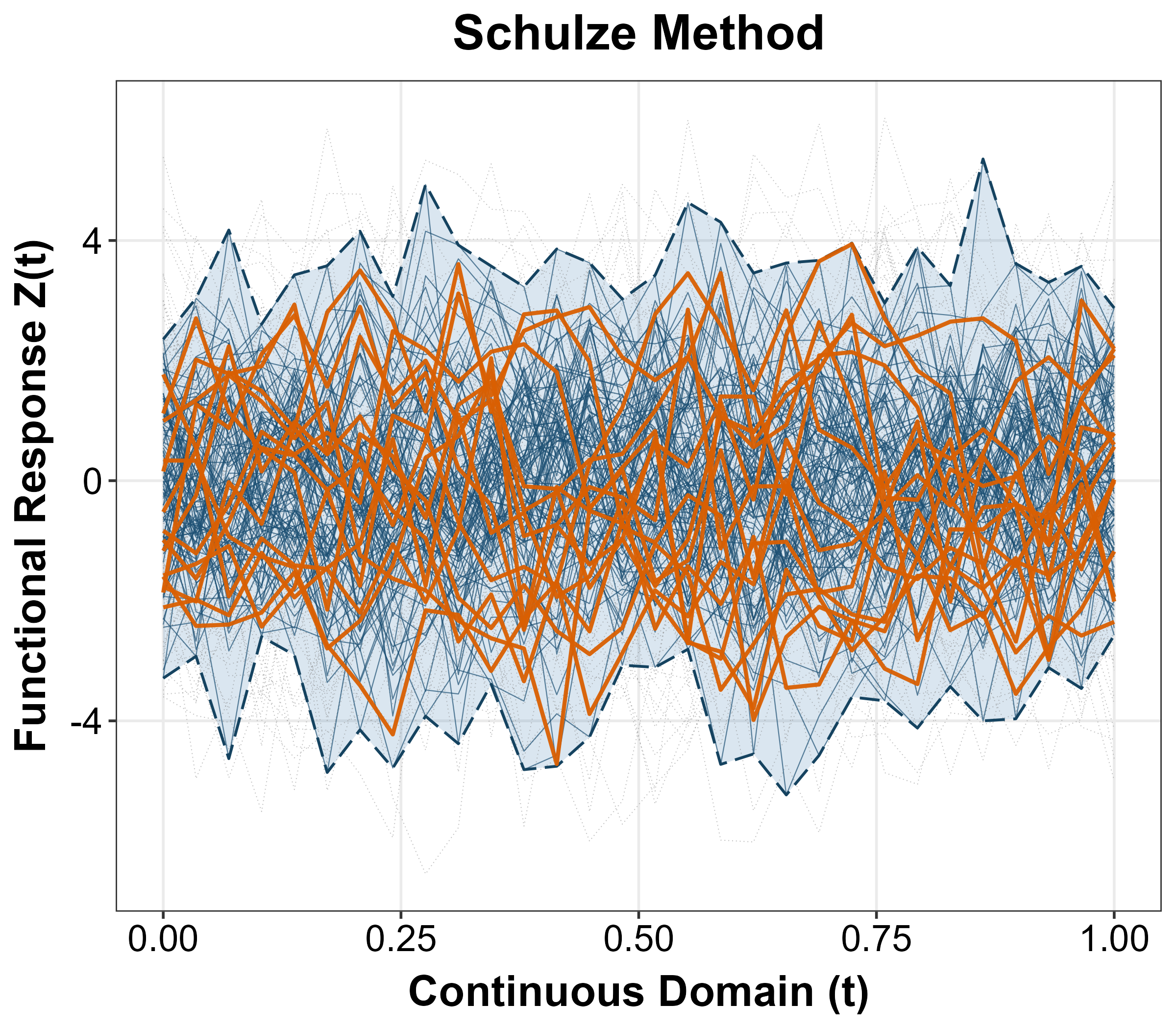}
        \caption{Schulze method}
        \label{fig:envelope_fidelity_6}
    \end{subfigure}
    \caption{Empirical evaluation of envelope fidelity across candidate paradigms.}
    \label{fig:envelope_fidelity}
\end{figure}
Substantively, the envelope fidelity theorem ensures that no entity can be elevated to a superior position in the global hierarchy through mere mediocre consensus; a higher ranking must be justified by an explicit, localized pinnacle of excellence. In standard implementations, coordinate-wise ranks $r_{i,j}$ are evaluated along each dimension according to an outer-to-inner or descending deviation ordering. Consequently, Theorem~\ref{envelope_fidelity} establishes a crucial dual property: in the space of localized rank vectors $\mathbf{N}_{i}$, a shallower element must achieve a strictly superior coordinate rank over all deeper elements in at least one dimension; corresponding to the raw data space of $\mathbf{Z}_{i}$, the continuous trajectory of a shallower entity can never be strictly enclosed within the coordinate-wise envelope constructed by deeper entities.

As demonstrated in Figures~\ref{fig:envelope_fidelity_1} and \ref{fig:envelope_fidelity_2}, both our proposed HRA-$L^{\infty}$ framework and continuous score-based metrics (such as the Modulated $L^\infty$ norm) satisfy envelope fidelity by construction, containing zero enclosed shallow trajectories. Crucially, while standard continuous norms secure this boundary property at the cost of geometric rigidity—imposing a fixed, axis-aligned hyper-rectangular footprint that expands uniformly outward and discards cross-variable dependencies—our HRA-$L^{\infty}$  framework achieves envelope fidelity while remaining fully adaptive to the intrinsic data geometry and localized coordinate priorities.

In contrast, traditional ranking paradigms based on static rank vectors $\mathbf{N}_{i}$ fail to guarantee envelope fidelity. When visualized directly in the raw data domain of functional trajectories $\mathbf{Z}_{i}(t)$ (Figures~\ref{fig:envelope_fidelity_3}--\ref{fig:envelope_fidelity_6}), the Borda count, Plackett-Luce model, Spearman's footrule, and Schulze method all exhibit severe envelope inefficiency. In these baseline mechanisms, shallower functions with lower aggregated ranks (highlighted prominently as bold foreground curves) are strictly contained within the empirical envelopes formed by deeper functions with higher aggregated ranks, fundamentally violating physical and geometric ordinal alignment.

Furthermore, Theorem~\ref{envelope_fidelity} exhibits an important closure property with respect to hierarchical subspace aggregation. Suppose that the full coordinate set $\{1, \dots, d\}$ is divided into $d_{\mathrm{sub}}$ multidimensional feature subspaces $\{\mathcal{S}_j\}_{j=1}^{d_{\mathrm{sub}}}$. For each subspace $\mathcal{S}_j$, let $\mathbf{r}_{\cdot, j}^{(S)} = (r_{1,j}^{(S)}, \dots, r_{n,j}^{(S)})^\top \in \{1, \dots, n\}^n$ denote the intra-subspace rank vector induced over the constituent coordinates $k \in \mathcal{S}_j$, which satisfies envelope fidelity within $\mathcal{S}_j$. When these block-level ranks serve as input attributes for higher-level aggregation, the global hierarchy preserves envelope fidelity with respect to the primitive one-dimensional axes. This inheritance mechanism is formalized below.

\begin{proposition}[Hierarchical Subspace Inheritance]
\label{prop:subspace_inheritance}
Let $\{\mathcal{S}_j\}_{j=1}^{d_{\mathrm{sub}}}$ be a collection of coordinate subspaces of $\{1, \dots, d\}$. Suppose that for each subspace $\mathcal{S}_j$, the localized rank vector $\mathbf{r}_{\cdot, j}^{(S)}$ satisfies envelope fidelity over its constituent coordinate axes $\{k \in \mathcal{S}_j\}$. Let $\mathcal{R}$ be the global consensus hierarchy induced by applying Hierarchical Rank Aggregation to the multi-attribute subspace rank profiles $\{\mathbf{r}_{i}^{(S)}\}_{i=1}^n$, where $\mathbf{r}_{i}^{(S)} = (r_{i,1}^{(S)}, \dots, r_{i,d_{\mathrm{sub}}}^{(S)})$, resulting in:
\[
Z_{\Pi(1)} \succ_{\mathcal{R}} Z_{\Pi(2)} \succ_{\mathcal{R}} \cdots \succ_{\mathcal{R}} Z_{\Pi(n)}.
\]
Then $\mathcal{R}$ guarantees that for any position index $i \in \{1, \dots, n-1\}$, there exists a primitive one-dimensional coordinate $k \in \{1, \dots, d\}$ (which belongs to some active subspace $\mathcal{S}_j$) such that:
\[
r_{\Pi(i), k} < \min_{i+1 \le t \le n} \{r_{\Pi(t), k}\}.
\]
\end{proposition}

This result demonstrates that Hierarchical Rank Aggregation acts as an exact inheritance operator. The framework consolidates multiple envelope-efficient sub-ranks into a single, globally envelope-efficient consensus hierarchy when unfolded back onto the constituent individual elements across all subspaces.

Beyond geometric efficiency, a fundamental theoretical challenge in deploying rank-based paradigms within conformal prediction stems from the rank volatility induced by sample augmentation. By Arrow's Impossibility Theorem \citep{arrow1950difficulty,arrow2012social}, any multi-attribute consensus ranking rule inherently violates the global Independence of Irrelevant Alternatives (IIA). In conformal inference, determining whether an unseen candidate instance $\mathbf{z} \in \mathbb{R}^d$ belongs to the prediction region $\mathcal{C}_{n+1}$ requires evaluating its consensus ranking in the augmented ensemble $\mathcal{Z} \cup \{\mathbf{z}\}$. If the introduction of $\mathbf{z}$ triggers erratic global rank reversals in historical reference instances, the inversion of the conformal test in the continuous domain becomes analytically intractable, rendering explicit conformal prediction impossible for unseen test points.

To circumvent Arrow's impossibility barrier without forfeiting rank-based robustness, our design principle relaxes global IIA to a mathematically tailored \emph{local ordinal stability}. Specifically, the consensus hierarchy among instances superior to the query point must be algebraically insulated from lower-priority rank displacements. Furthermore, within any given hierarchical tier $r$, the inclusion of a new instance must not alter the internal relative ranking among existing reference instances. 

Among the three canonical formulations of $\Phi_{r}(\cdot)$ introduced in Section~\ref{Section2}, both HRA-$L^{1}$ and HRA-$L^{0}$ fail to maintain this required local stability under sample augmentation, rendering them ill-suited for conformal prediction. To achieve this intra-layer stability while preventing the propagation of volatility between tiers, we specifically adopt the maximum norm discrepancy score function HRA-$L^{\infty}$:
\begin{equation}
\label{condition_1}
\Phi_{r}(\mathbf{Z}_{i}) = \max_{j : r_{i,j} = r} \left| \frac{z_{i,j} - \mu_{j}}{\sigma_{j}} \right|,
\end{equation}

where the marginal standardization parameters $\mu_{j}$ and $\sigma_{j}$ are estimated independently of the calibration set. For continuous data, the probability of an empirical non-trivial tie with $\Phi_{r}(\mathbf{Z}_{i_1}) = \Phi_{r}(\mathbf{Z}_{i_2}) > 0$ is zero; in finite samples with discrete precision, ties are resolved deterministically by favoring the entity attaining its maximum discrepancy at a smaller coordinate index $j$. Under this structural formulation and deterministic tie-breaking rule, we establish the following stability guarantee:

\begin{theorem}[Local Ordinal Stability]
\label{local_stability}
Let $\mathcal{R}(\mathcal{Z}): \mathbf{Z}_{\Pi(1)} \succ_{\mathcal{R}} \mathbf{Z}_{\Pi(2)} \succ_{\mathcal{R}} \dots \succ_{\mathcal{R}} \mathbf{Z}_{\Pi(n)}$ denote the strict global ordering induced by Hierarchical Rank Aggregation equipped with the level-$r$ score function \eqref{condition_1} and the aforementioned tie-breaking rule in the reference ensemble $\mathcal{Z} = \{\mathbf{Z}_{1}, \dots, \mathbf{Z}_{n}\}$. Upon introducing a new observation $\mathbf{Z}_{n+1}$, if the augmented consensus hierarchy establishes that $\mathbf{Z}_{\Pi(t)} \succ_{\mathcal{R}} \mathbf{Z}_{n+1}$ for some index $t \in \{1, \dots, n\}$, then the historical sub-hierarchy superior to $\mathbf{Z}_{n+1}$ remains strictly invariant. Formally:
$$
\mathbf{Z}_{\Pi(1)} \succ_{\mathcal{R}} \mathbf{Z}_{\Pi(2)} \succ_{\mathcal{R}} \dots \succ_{\mathcal{R}} \mathbf{Z}_{\Pi(t)}
$$
within the augmented ordering $\mathcal{R}(\mathcal{Z} \cup \{\mathbf{Z}_{n+1}\})$.
\end{theorem}

Theorem~\ref{local_stability} directly resolves the operational deadlock of rank-based conformal inference under Arrow's theorem. While global IIA violations would normally preclude testing unseen instances without combinatorial re-ranking, local ordinal stability guarantees that the introduction of an arbitrary query instance $\mathbf{Z}_{n+1}$ preserves the precise partition between instances that are ranked shallower (more central) and those ranked deeper (more extreme) relative to $\mathbf{Z}_{n+1}$. Because the relative ordering and quantile positions of the superior reference instances remain invariant, the conformal inclusion condition $\{p(\mathbf{z}) > \alpha\}$ can be explicitly inverted without structural deformation or unbridled envelope inflation, making exact and computationally tractable conformal prediction sets attainable for unseen test instances.

By virtue of the structural invariance established in Theorem~\ref{local_stability}, the exact conformal prediction set $\mathcal{C}_{n+1}$ for a new test instance $\mathbf{Z}_{n+1}$ becomes analytically tractable. For a significance level $1-\alpha \in (0, 1)$, let $t = \lfloor (n+1)\alpha \rfloor$ index the target calibration cutoff within historical orderings. Under the maximum norm discrepancy configuration~\eqref{condition_1}, the prediction region can be defined via the functional hierarchy as $\mathcal{C}_{n+1} = \{ \mathbf{z} \in \mathbb{R}^d \mid \mathbf{Z}_{\Pi(t)} \succ_{\mathcal{R}} \mathbf{z} \}$. Crucially, hierarchical alignment allows this dominance relation to decouple into an explicit coordinate-wise rank constraint network:

\begin{theorem}[Geometry of Conformal Prediction Sets]
\label{conformal_set}
Assume that condition \eqref{condition_1} holds and the underlying distribution is continuous.  For the reference entity $\mathbf{Z}_{\Pi(t)}$ with the localized rank vector $\mathbf{N}_{\Pi(t)} = (r_{\Pi(t),1}, \dots, r_{\Pi(t),d})$, define the minimum coordinate rank $r^*_{\min}(t) := \min_{1 \le k \le d} r_{\Pi(t), k}$ and the corresponding set of active indexes $\mathcal{K}_{\min}(t) := \arg\min_{1 \le k \le d} r_{\Pi(t), k}$. 

Then, the conformal prediction region $\mathcal{C}_{n+1}$ at coverage level $1-\alpha$ for the query vector $\mathbf{z} = (z_{1}, \dots, z_{d})^\top$ is explicitly given by the intersection across all coordinates:
\begin{equation}
\label{eq:conformal_region_explicit}
\footnotesize \mathcal{C}_{n+1} = \bigcap_{j=1}^{d} \left\{ \mathbf{z} \in \mathbb{R}^d \ \middle|\ r'_{n+1, j} > r^*_{\min}(t) \quad \text{or} \quad \left( r'_{n+1, j} = r^*_{\min}(t) \ \ \text{and} \ \ \left| \frac{z_{j} - \mu_{j}}{\sigma_{j}} \right| < \max_{k \in \mathcal{K}_{\min}(t)} \left| \frac{z_{\Pi(t), k} - \mu_{k}}{\sigma_{k}} \right| \right) \right\},
\end{equation}
where $r'_{n+1, j}$ denotes the rank of the candidate observation $\mathbf{z}$ along the $j$-th coordinate within the augmented ensemble $\mathcal{Z} \cup \{\mathbf{z}\}$.
\end{theorem}

Consequently, Theorem~\ref{conformal_set} simplifies the boundary of the conformal prediction set into a decoupled thresholding rule. A candidate vector $\mathbf{z}$ is admitted into the prediction set $\mathcal{C}_{n+1}$ if and only if its rank along prioritized coordinates satisfies $r'_{n+1, j} \ge \min_{1\le k\le d} r_{\Pi(t), k}$, while its standardized deviation remains bounded by $\max_{k \in \mathcal{K}_{\min}(t)} |(z_{\Pi(t),k}-\mu_{k})/\sigma_{k}|$. By converting abstract functional constraints into straightforward coordinate-wise rank and score checks, this result drastically reduces computational overhead. Geometrically, $\mathcal{C}_{n+1}$ simplifies into a generalized hyper-rectangle formed by intersecting bounded intervals across dimensions.

\begin{figure}[htbp]
    \centering
    \begin{subfigure}[b]{0.32\textwidth}
        \includegraphics[width=\textwidth]{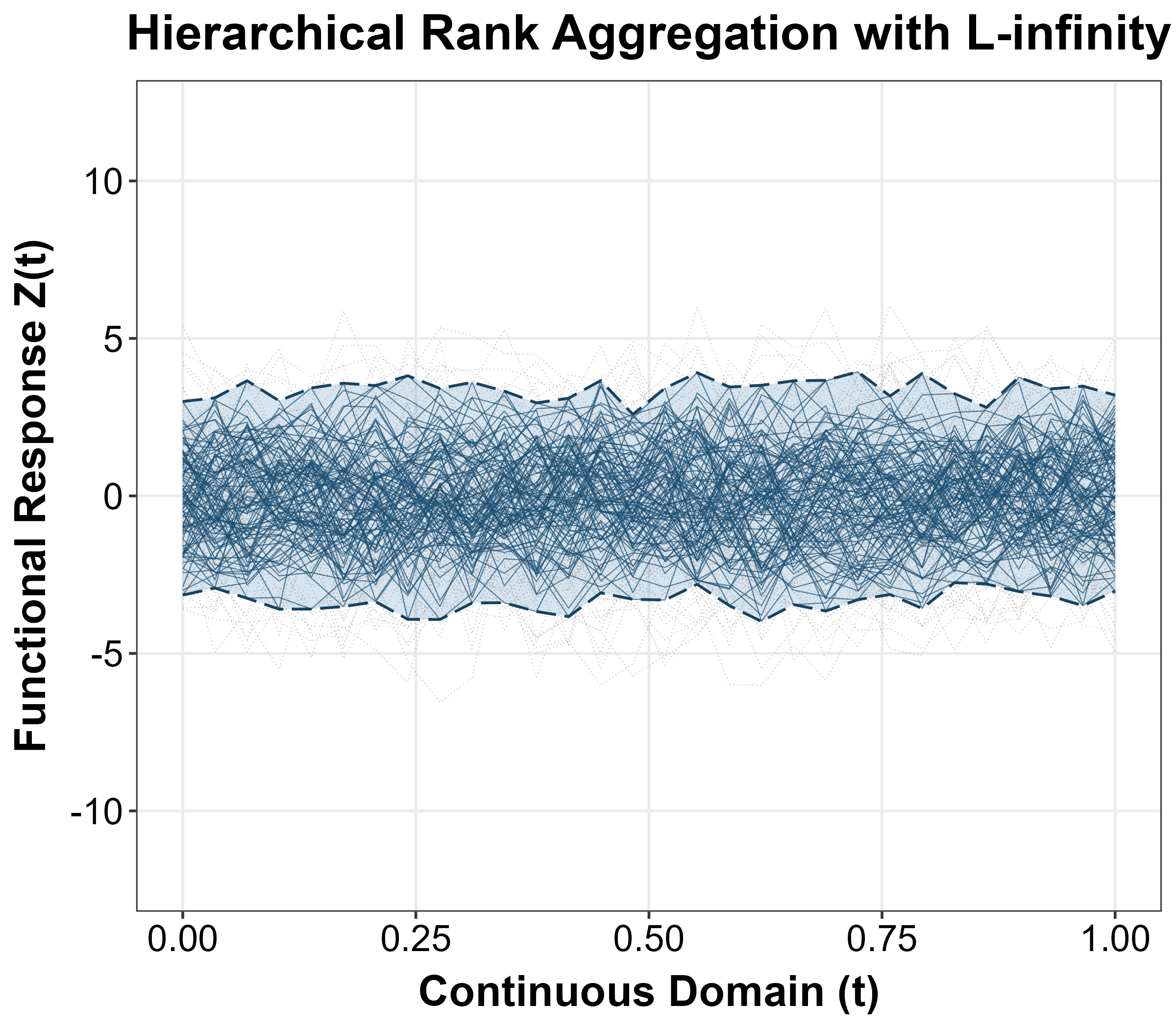}
        \caption{HRA $L^{\infty}$}
        \label{fig:geometry_1}
    \end{subfigure}
    \hfill
    \begin{subfigure}[b]{0.32\textwidth}
        \includegraphics[width=\textwidth]{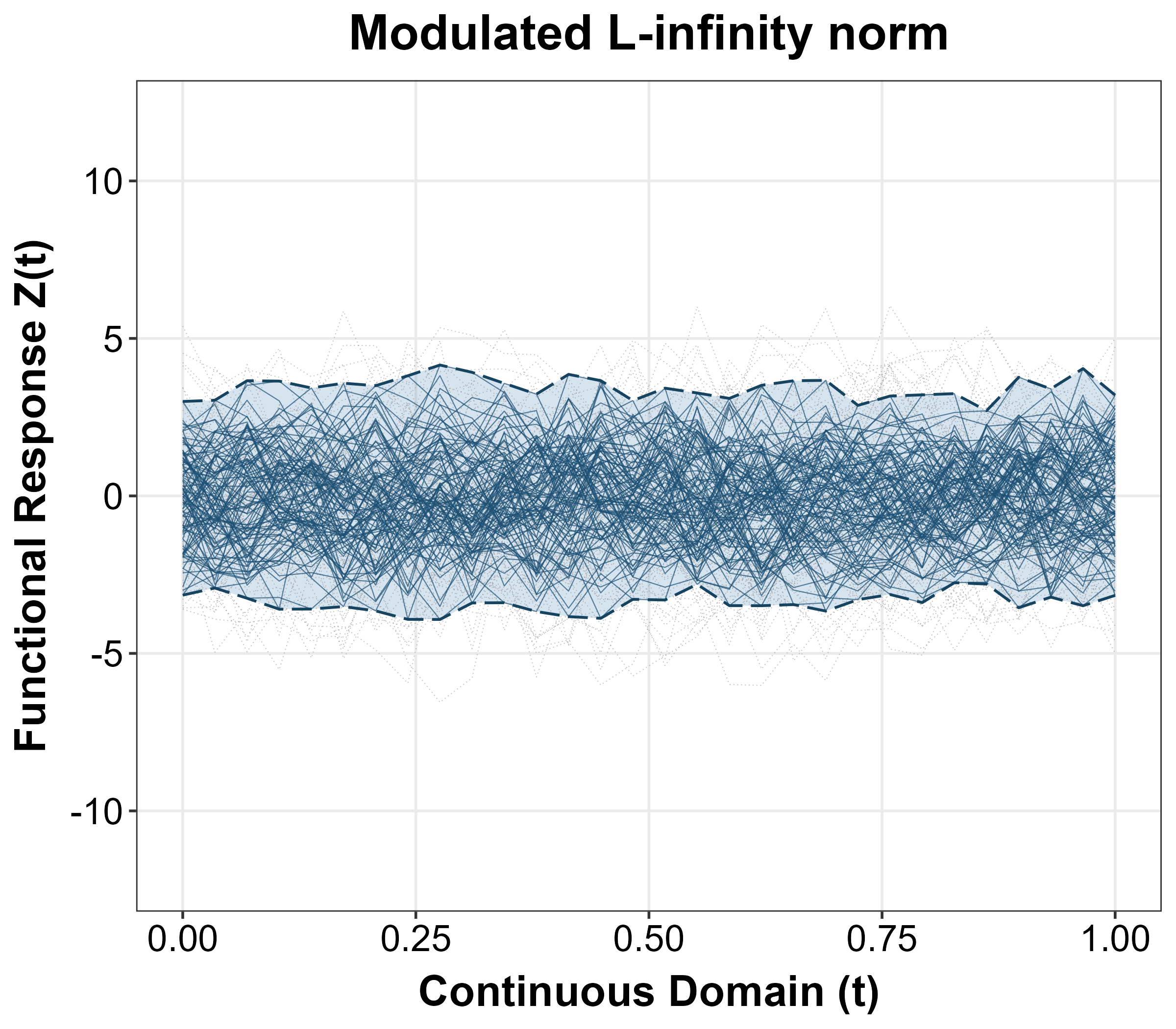}
        \caption{Modulated $L^{\infty}$ norm}
        \label{fig:geometry_2}
    \end{subfigure}
    \hfill
    \begin{subfigure}[b]{0.32\textwidth}
        \includegraphics[width=\textwidth]{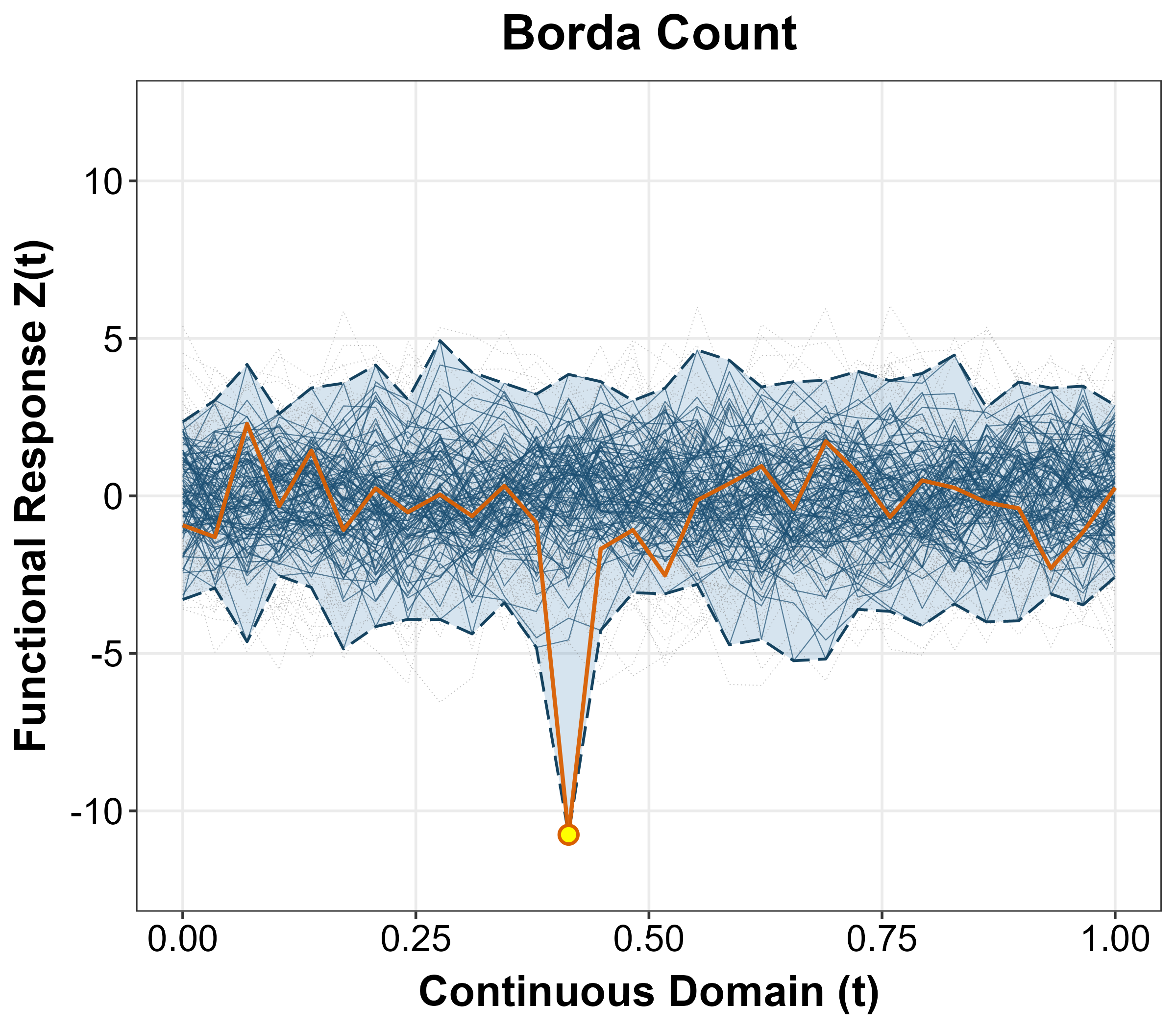}
        \caption{Borda count}
        \label{fig:geometry_3}
    \end{subfigure}
    \hfill
    \begin{subfigure}[b]{0.32\textwidth}
        \includegraphics[width=\textwidth]{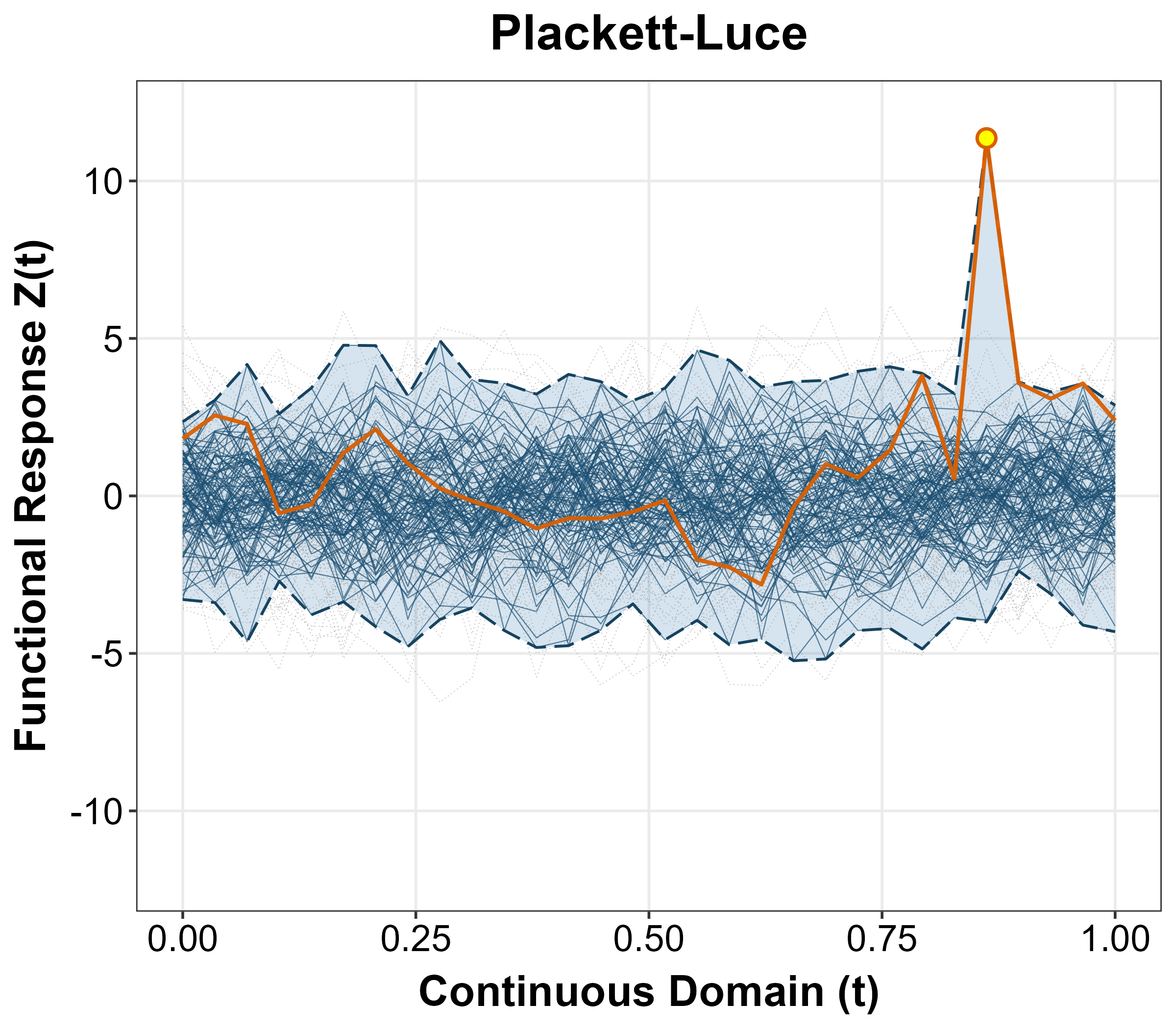}
        \caption{Plackett-Luce model}
        \label{fig:geometry_4}
    \end{subfigure}
    \hfill
    \begin{subfigure}[b]{0.32\textwidth}
        \includegraphics[width=\textwidth]{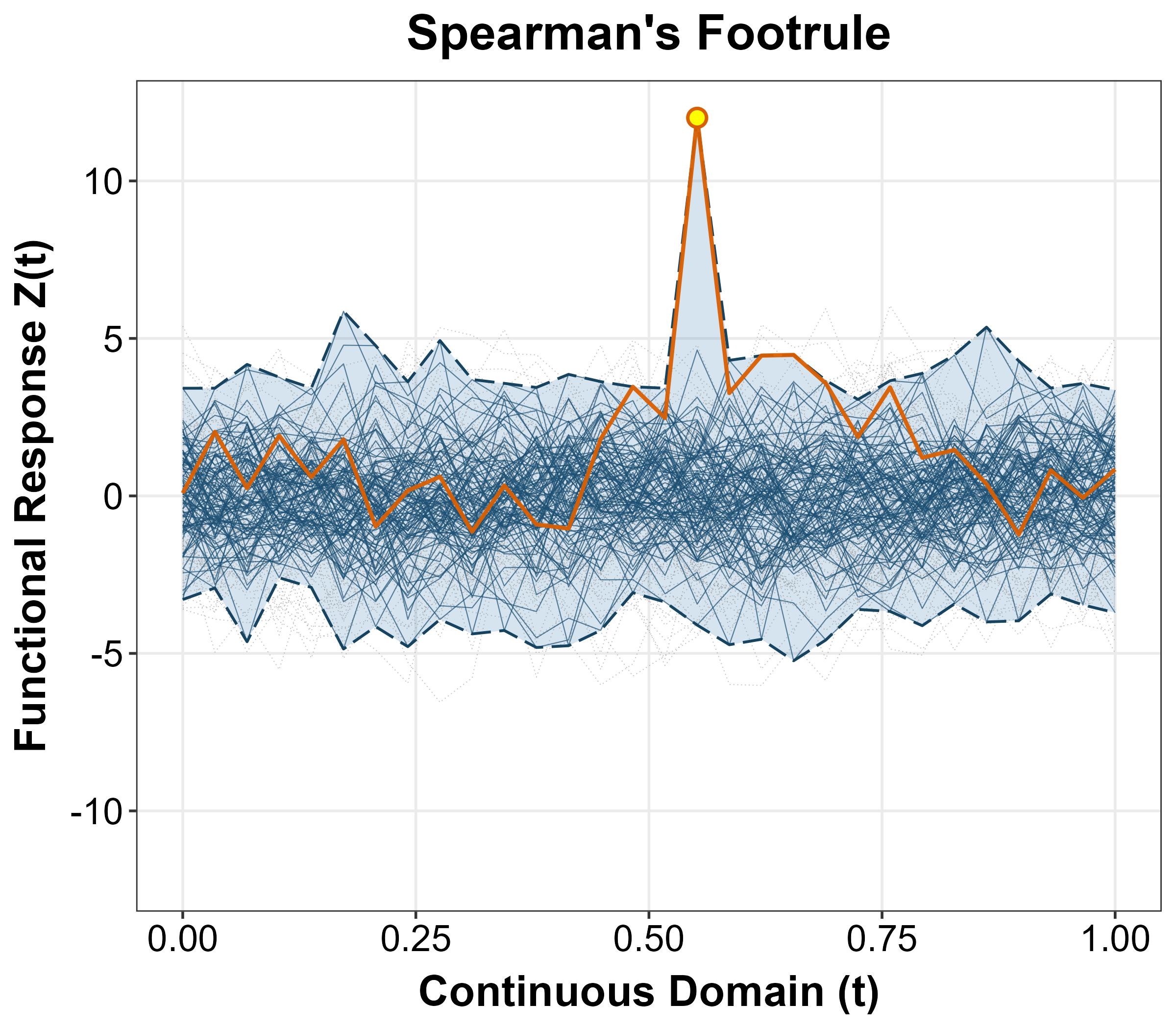}
        \caption{Spearman's footrule}
        \label{fig:geometry_5}
    \end{subfigure}
    \hfill
    \begin{subfigure}[b]{0.32\textwidth}
        \includegraphics[width=\textwidth]{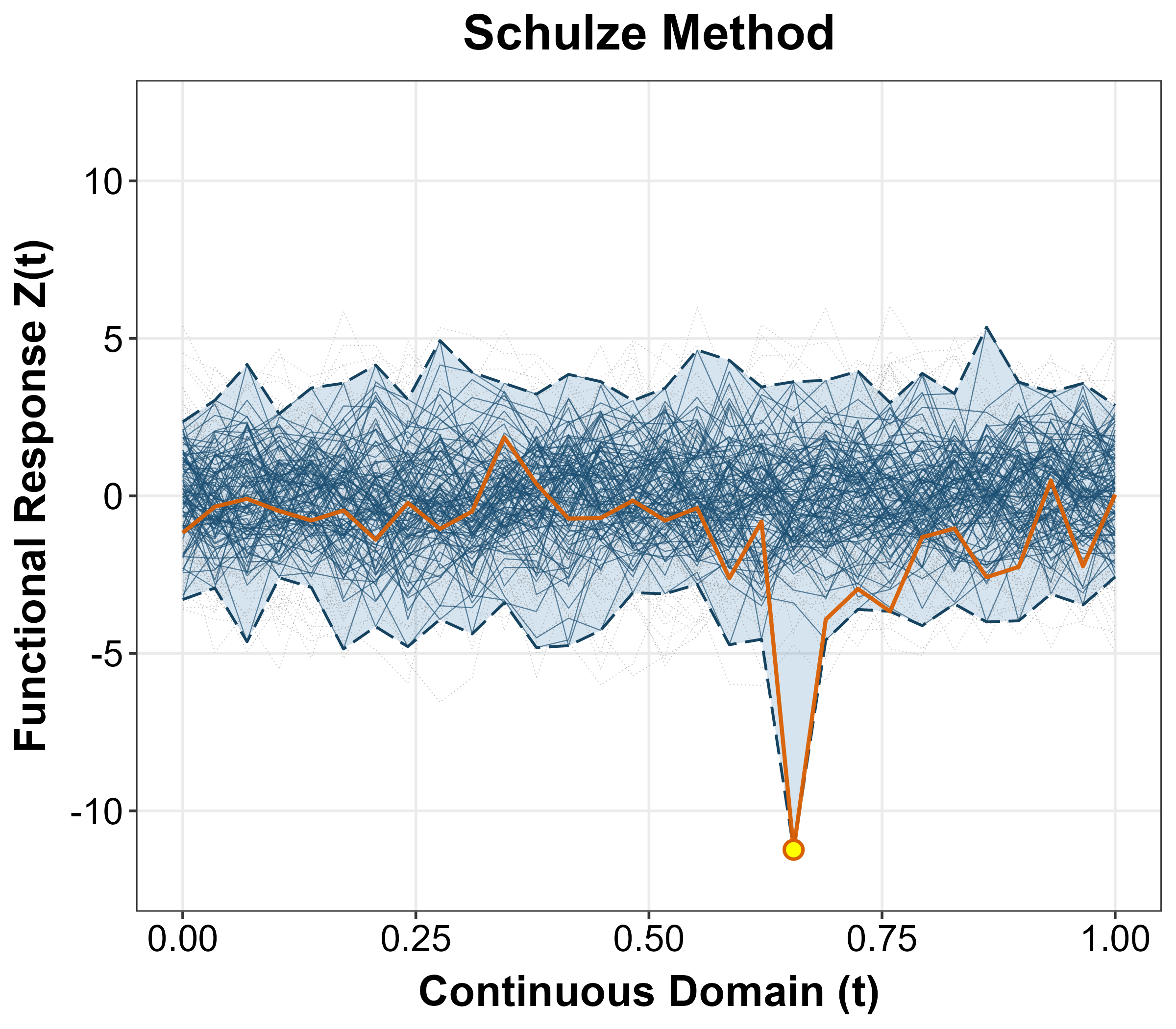}
        \caption{Schulze method}
        \label{fig:geometry_6}
    \end{subfigure}
    \caption{Geometric vulnerability under single-point extreme anomalies.}
    \label{fig:geometry}
\end{figure}

In stark contrast to traditional rank aggregation paradigms (Borda count, Plackett-Luce, Spearman's footrule, and Schulze methods), our $\text{HRA-}L^{\infty}$ framework and the Modulated $L^{\infty}$ norm guarantee explicit geometric clarity and robust prediction boundaries. Baseline mechanisms suffer from two structural drawbacks: their prediction region boundaries lack explicit analytic representations, and because they aggregate static rank vectors $\mathbf{N}_{i}$ without local score controls, functions containing a single extreme coordinate can still receive top aggregated ranks. As illustrated in Figures~\ref{fig:geometry_3}--\ref{fig:geometry_6}, shifting a single point toward infinity forces the prediction bands of all four baseline methods to expand infinitely along that dimension. In contrast, as shown in Figures~\ref{fig:geometry_1} and \ref{fig:geometry_2}, both $\text{HRA-}L^{\infty}$ and the Modulated $L^{\infty}$ naturally filter out such extreme functions from the deep reference set, keeping the conformal prediction regions compactly bounded.

\section{Numerical Comparisons of Competing Methods}
\label{Numeric}
To validate the empirical performance of the proposed Hierarchical Rank Aggregation (HRA) framework, this section performs comprehensive numerical evaluations against the standard score-based and rank-based paradigms introduced in Section~\ref{Section2} and Sections~\ref{app:scoring} and \ref{app:ranking} of the Supplementary Materials. Although the theoretical foundations and structural properties of HRA equipped with the supremum norm discrepancy (\mbox{HRA-$L^{\infty}$}) were extensively established in Section~\ref{theorems}, our empirical investigation also examines the formulation of the $\ell_1$-norm accumulator (\mbox{HRA-$L^{1}$}) to assess algorithmic robustness under alternative coordinate aggregation metrics. In conformal prediction, any exchangeable nonconformity score or rank mapping guarantees valid marginal coverage under the null distribution; for a nominal significance level $\alpha$, the prediction set $\mathcal{C}_{n+1}$ covers the true query instance with probability at least $1-\alpha$ \citep{shafer2008tutorial}. With marginal coverage rigorously calibrated across all valid methods, predictive efficiency is governed primarily by the compactness of the set.

A practical challenge in evaluating predictive efficiency across heterogeneous frameworks is that baseline rank aggregations (e.g., Borda count, Plackett--Luce, Spearman's footrule, and the Schulze method) lack explicit analytic boundary representations and exhibit non-convex geometries that are difficult to sample. To benchmark predictive efficiency across all methods, we implement an indirect evaluation protocol based on the empirical distributions of conformal $p$-values, namely conducting a Conformal Calibration Check and evaluating the Set Compactness Proxy under single-coordinate contamination ($z_{j_t} \to z_{j_t} \pm \Delta$). For a candidate instance $\mathbf{z}$, eligibility for inclusion in $\mathcal{C}_{n+1}$ at level $\alpha$ is governed by the conformal $p$-value $p(\mathbf{z}) \in [0,1]$:
\begin{equation}
    p(\mathbf{z}) = \frac{1 + \sum_{i=1}^{n} \mathbbm{1}\{ \mathcal{A}(\mathbf{Z}_{i}) \ge \mathcal{A}(\mathbf{z}) \}}{n+1} \quad \text{or} \quad \frac{\tau(\mathbf{z}; \{\mathbf{Z}_i\}_{i=1}^n \cup \{\mathbf{z}\})}{n+1},
\end{equation}
for score-based and rank-based paradigms, respectively. Under exchangeability, $p(\mathbf{z})$ is stochastically larger than or equal to Uniform$[0,1]$, defining prediction regions as $\{\mathbf{z} : p(\mathbf{z}) > \alpha\}$. Frameworks yielding tighter predictive regions reject coordinate-contaminated instances more rapidly, inducing higher concentrations of lower $p$-values under localized perturbations.

The candidate frameworks are parameterized as follows:
\begin{enumerate}
    \item \textbf{Modulated $L^{\infty}$-norm Method:} Standardizes coordinate $j$ via sample mean $\mu_j$ and sample standard deviation $\sigma_{j}$ before evaluating supremum norms across dimensions.
    \item \textbf{HRA-$L^{\infty}$:} Implements the maximum norm discrepancy score function $\Phi_{r}(\mathbf{Z}_{i}) = \max_{j : r_{i,j} = r} \left| \frac{z_{i,j} - \mu_{j}}{\sigma_{j}} \right|$ defined in Equation~\eqref{condition_1} of Section~\ref{theorems}.
    \item \textbf{HRA-$L^{1}$:} Implements the $\ell_1$-norm accumulator score function $\Phi_{r}(\mathbf{Z}_{i}) = \sum_{j : r_{i,j} = r} \left| \frac{z_{i,j} - \mu_{j}}{\sigma_{j}} \right|$ introduced in Section~\ref{Section2}.
\end{enumerate}
The remaining baseline methods follow the setups detailed in Sections~\ref{app:scoring} and \ref{app:ranking} of the Supplementary Materials.

To avoid computational degeneracies associated with tie-breaking in baseline rank aggregations, continuous synthetic distributions are employed. For empirical datasets with finite measurement precision, infinitesimal Gaussian noise is injected to break discrete ties at random. Consequently, non-trivial ties with $\Phi_{r}(\mathbf{Z}_{i_1}) = \Phi_{r}(\mathbf{Z}_{i_2}) > 0$ do not arise, allowing explicit conformal prediction sets for HRA-$L^{\infty}$ to be directly evaluated via Theorem~\ref{conformal_set}. Since both the Modulated $L^{\infty}$-norm and HRA-$L^{\infty}$ frameworks admit analytic boundary formulations, we complement the $p$-value evaluations with visual comparisons of explicit $(1-\alpha)$-confidence prediction envelopes across nominal levels $\alpha \in \{0.10, 0.25, 0.50\}$.

\subsection{Simulation Experiments on Multivariate Data}
\label{simulation_low_dim}
We first evaluate the empirical performance of the competing frameworks in a controlled vector setting ($p = 4$). We generate $n = 900$ independent observations $\mathbf{Z}_i = (Z_{i,1}, Z_{i,2}, Z_{i,3}, Z_{i,4})^\top \in \mathbb{R}^4$ ($i = 1, \dots, n$). The four coordinates of $\mathbf{Z}_i$ are mutually independent, centered at zero, and share an identical theoretical marginal variance of $\sigma_{j}^2 = 2/3$ for all $j \in \{1, \dots, 4\}$, while exhibiting distinct support and density geometries:
\begin{enumerate}
    \item \textbf{Uniform Coordinates ($j = 1, 2$):} Follow a continuous uniform distribution on $[-\sqrt{2}, \sqrt{2}]$ with density function $f_{1}(t) = \frac{1}{2\sqrt{2}} \, \mathbbm{1}_{\{|t| \le \sqrt{2}\}}$.
    \item \textbf{Cubic-Density Coordinates ($j = 3, 4$):} Supported on the narrower compact interval $[-1, 1]$ with density function $f_{2}(t) = 2|t|^{3} \, \mathbbm{1}_{\{|t| \le 1\}}$.
\end{enumerate}

Although coordinates $j \in \{1, 2\}$ possess support domains wider than coordinates $j \in \{3, 4\}$, their marginal variances are rigorously matched. Under this design, standardizing coordinates purely by marginal variances—as implemented in the Modulated $L^{\infty}$-norm framework—renders all dimensions scale-equivalent up to second moments, thereby completely overlooking the underlying distributional discrepancies, compact support variations, and tail geometries across coordinates.

Following random permutations to ensure exchangeability, each synthetic dataset is partitioned into three mutually exclusive subsets of equal size: a training ensemble $\mathcal{D}_{\text{train}}$, a calibration ensemble $\mathcal{D}_{\text{cali}}$, and a test ensemble $\mathcal{D}_{\text{test}}$, each containing $300$ instances. To quantify predictive efficiency under localized perturbations, we introduce single-coordinate anomalies into the test ensemble $\mathcal{D}_{\text{test}}$. For each test instance $\mathbf{Z}_i \in \mathcal{D}_{\text{test}}$, a coordinate index $j \in \{1, \dots, 4\}$ is selected uniformly at random and perturbed via:
\begin{equation}
    Z_{i,j} \leftarrow Z_{i,j} + 1.5 s_j \cdot W_i,
\end{equation}
where $W_i \sim \mathcal{N}(0, 1)$ is an independent standard normal variate and $s_j = \sqrt{\frac{1}{n-1}\sum_{i=1}^n (Z_{i,j} - \bar{Z}_j)^2}$ denotes the empirical marginal standard deviation along coordinate $j$ across the pooled dataset.

\begin{figure}[htbp]
    \centering
    \begin{subfigure}[t]{0.45\textwidth}
        \includegraphics[width=\textwidth]{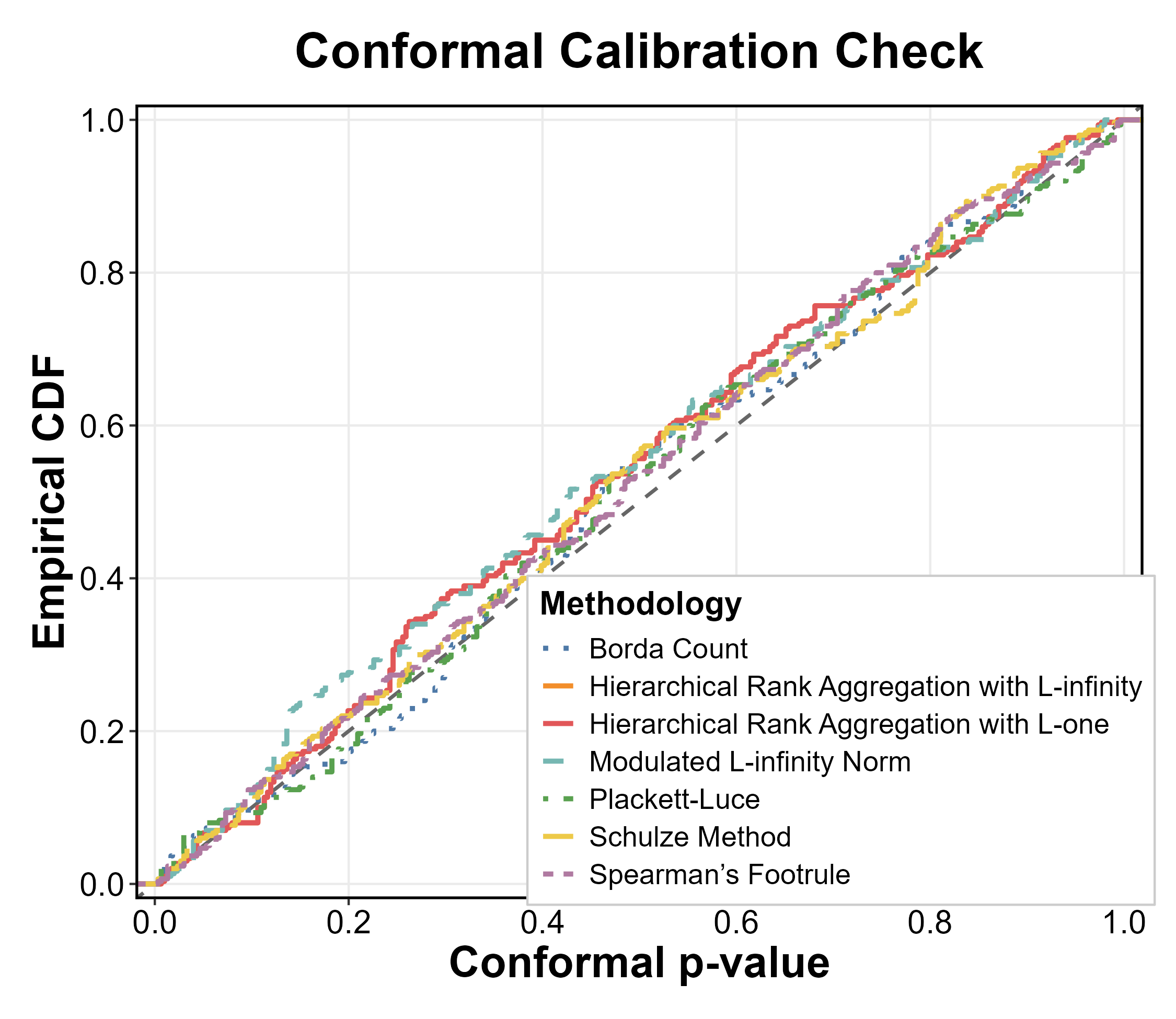}
        \caption{}
        \label{fig:L1_sub1}
    \end{subfigure}
    \hfill
    \begin{subfigure}[t]{0.45\textwidth}
        \includegraphics[width=\textwidth]{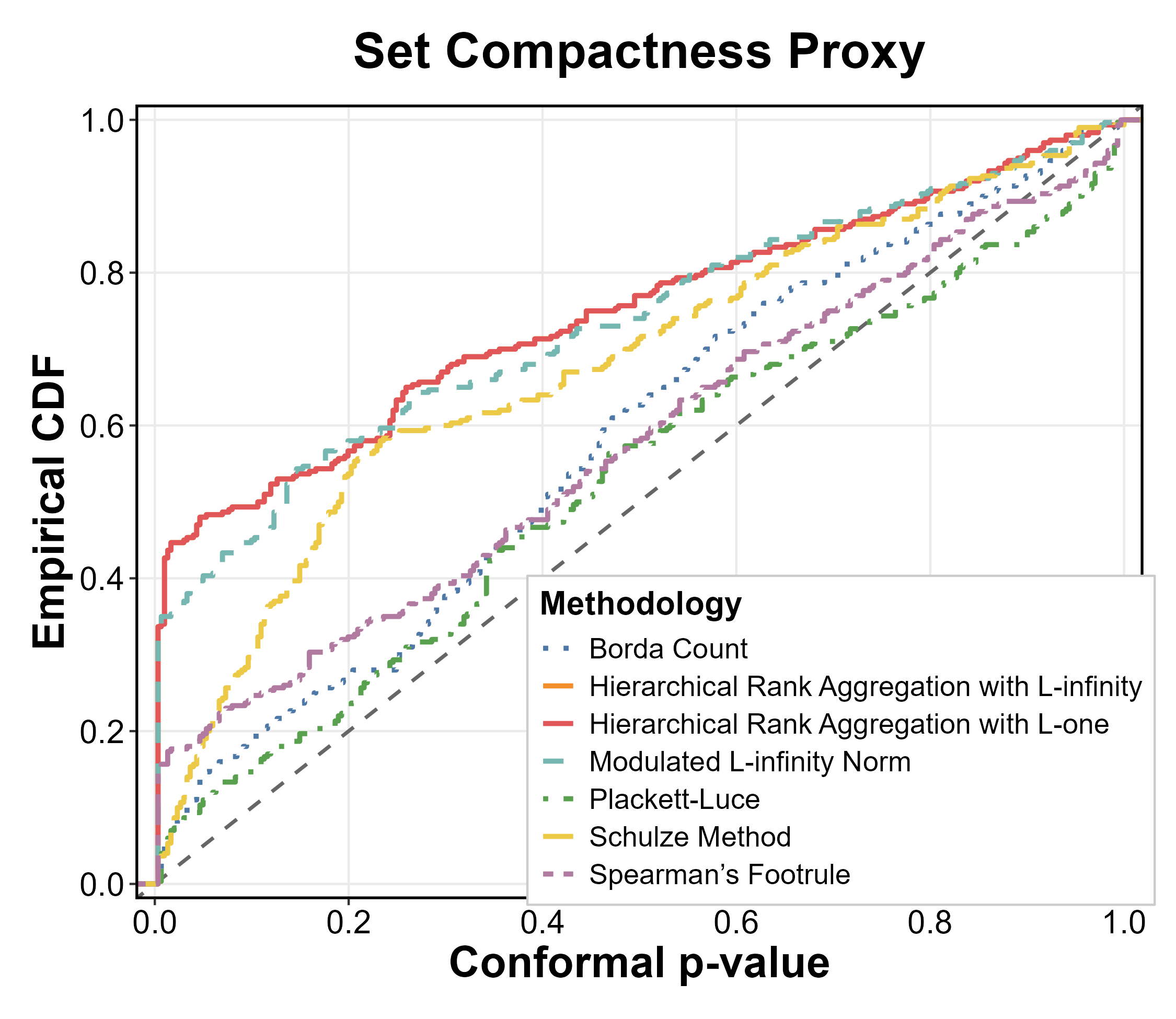}
        \caption{}
        \label{fig:L1_sub2}
    \end{subfigure}
    \hfill
    \begin{subfigure}[t]{0.32\textwidth}
        \includegraphics[width=\textwidth]{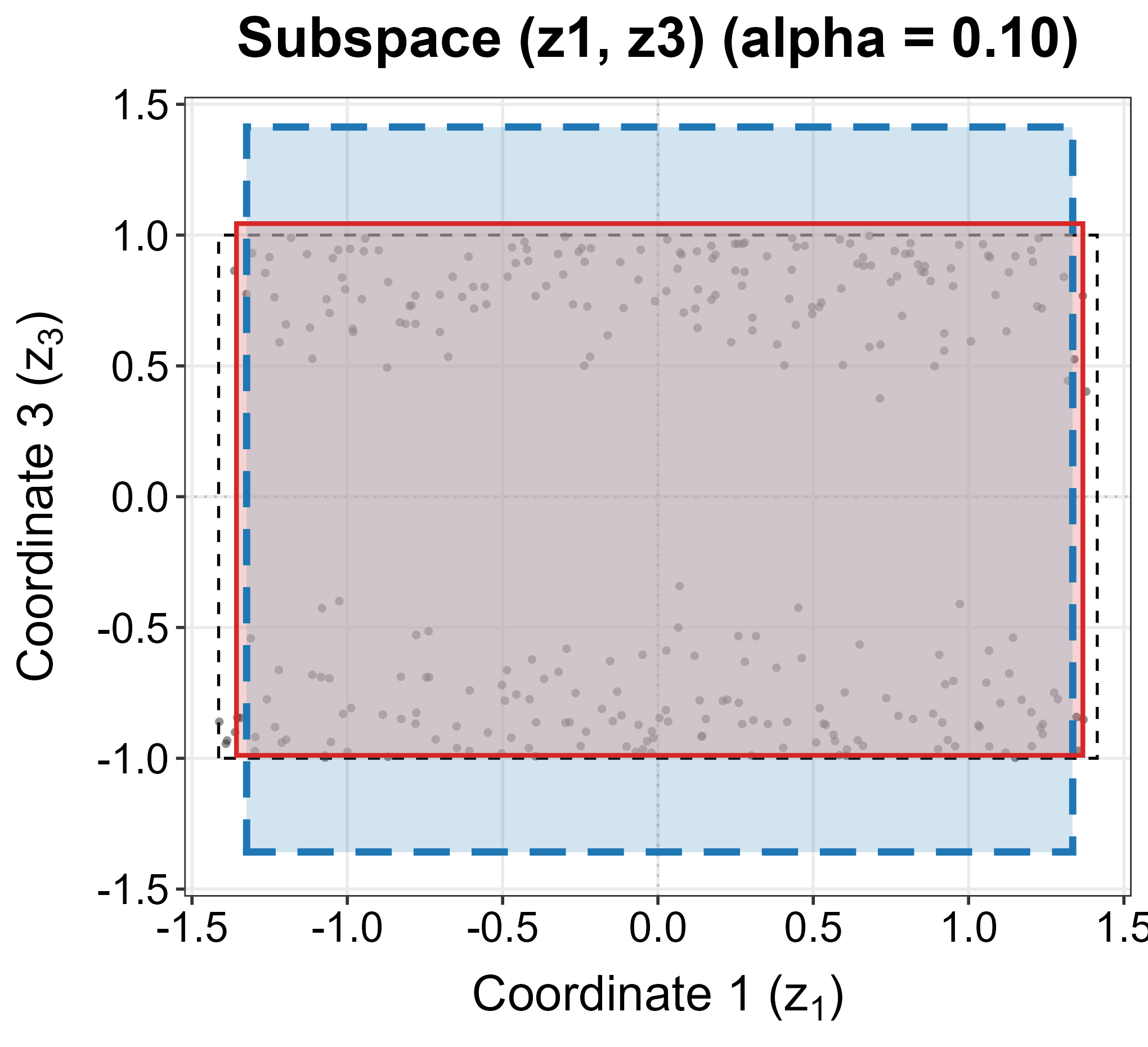}
        \caption{}
        \label{fig:L1_sub3}
    \end{subfigure}
    \hfill
    \begin{subfigure}[t]{0.32\textwidth}
        \includegraphics[width=\textwidth]{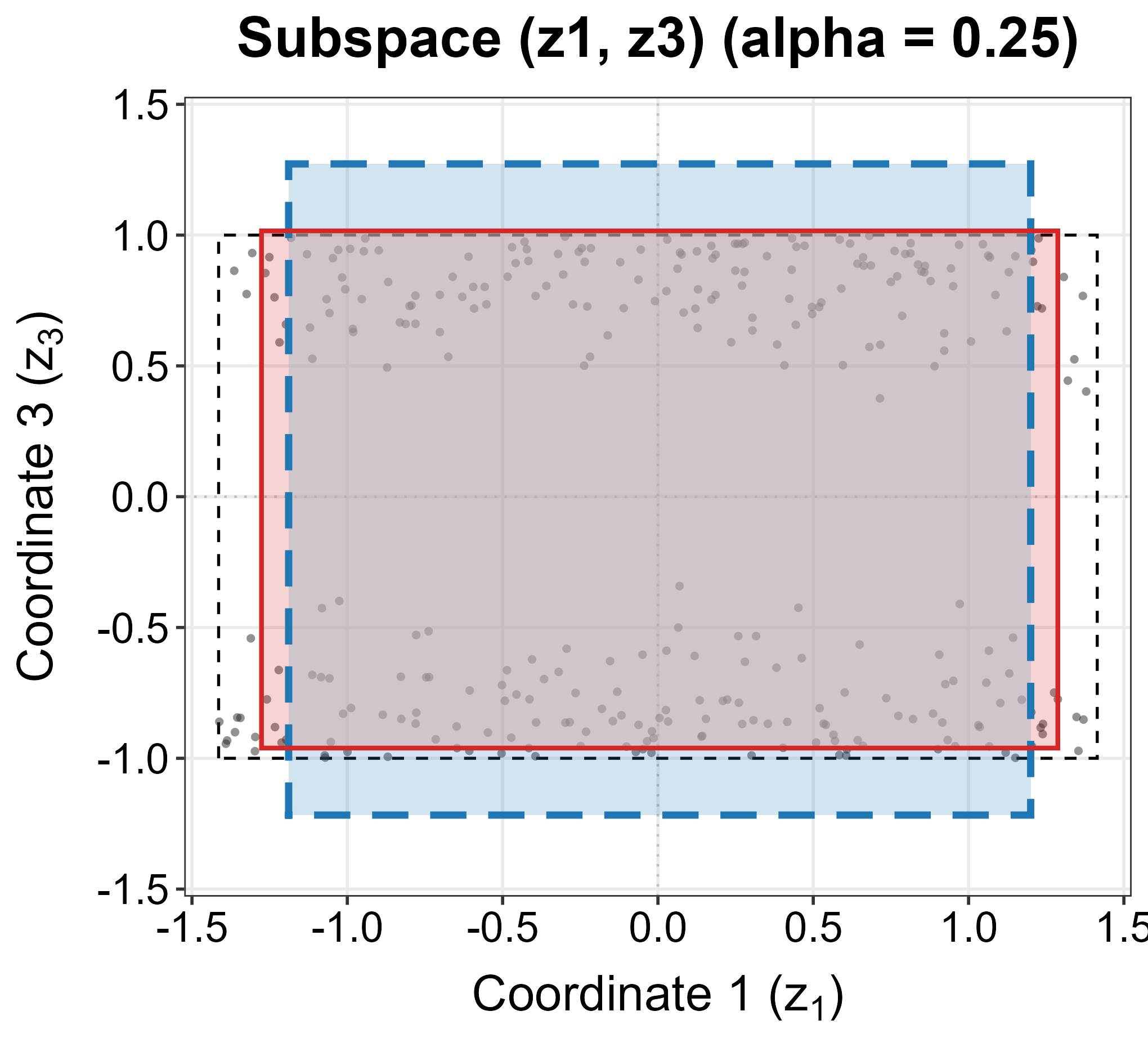}
        \caption{}
        \label{fig:L1_sub4}
    \end{subfigure}
    \hfill
    \begin{subfigure}[t]{0.32\textwidth}
        \includegraphics[width=\textwidth]{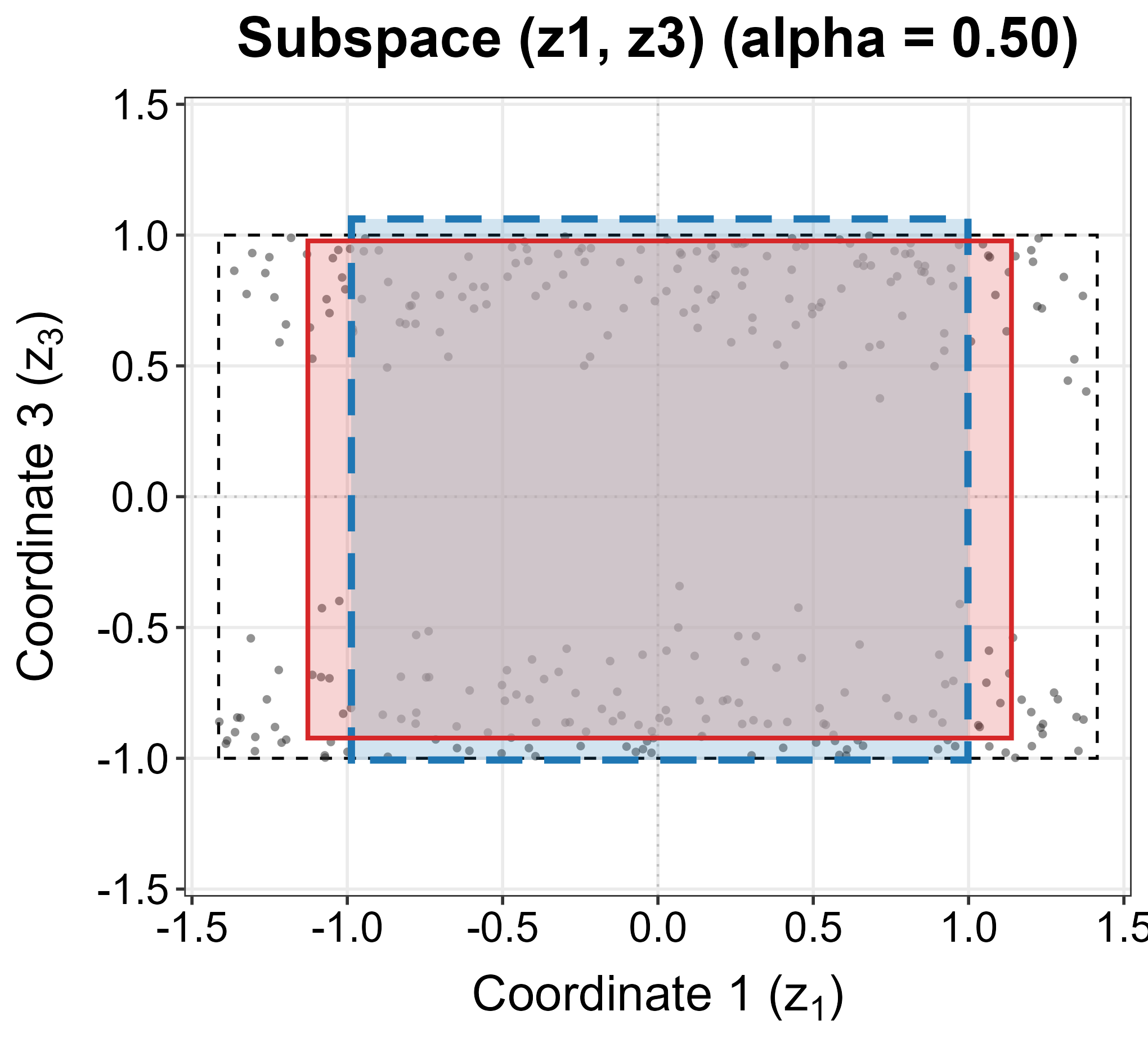}
        \caption{}
        \label{fig:L1_sub5}
    \end{subfigure}
    \hfill
    \begin{subfigure}[t]{0.32\textwidth}
        \includegraphics[width=\textwidth]{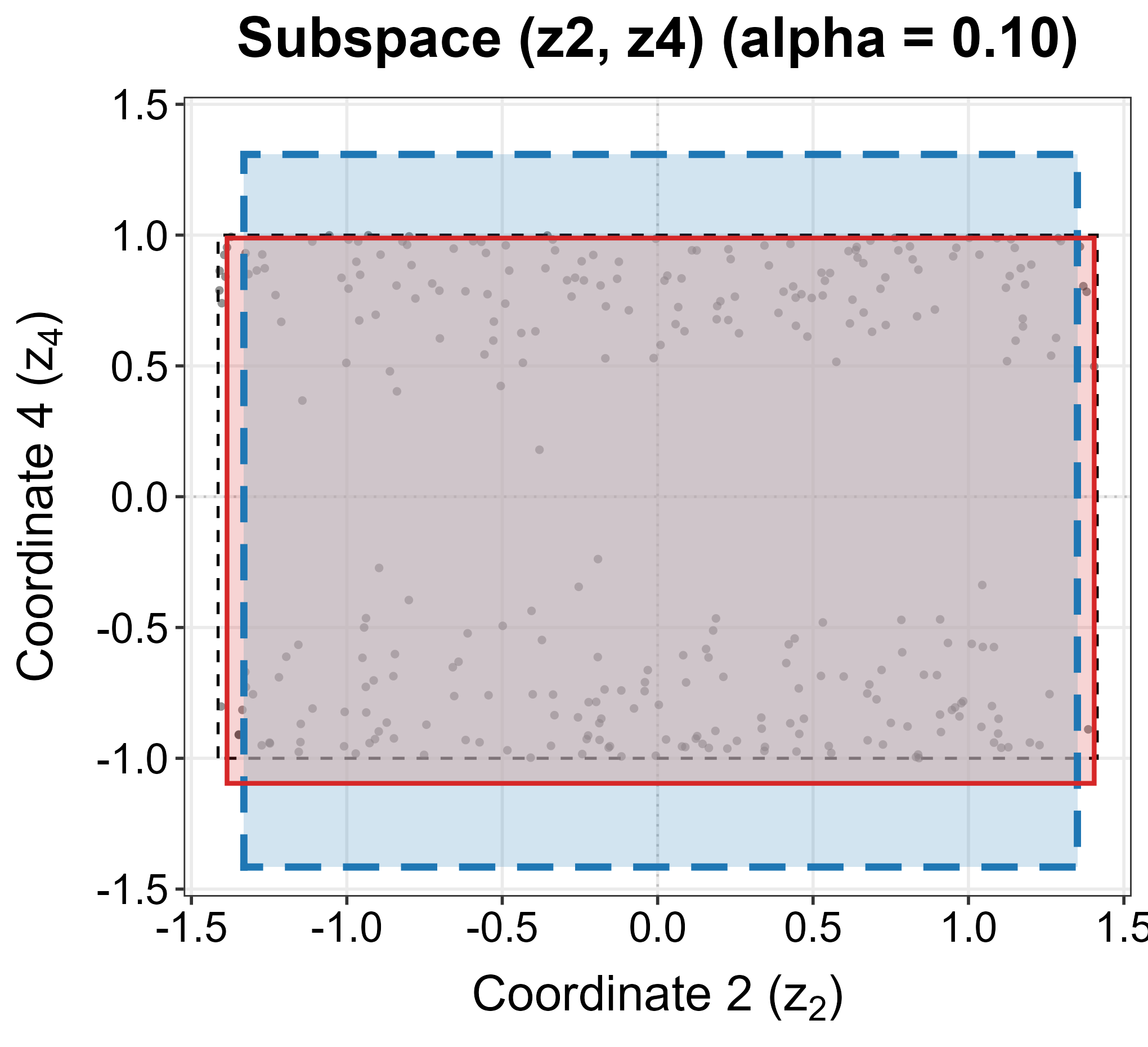}
        \caption{}
        \label{fig:L1_sub6}
    \end{subfigure}
    \hfill
    \begin{subfigure}[t]{0.32\textwidth}
        \includegraphics[width=\textwidth]{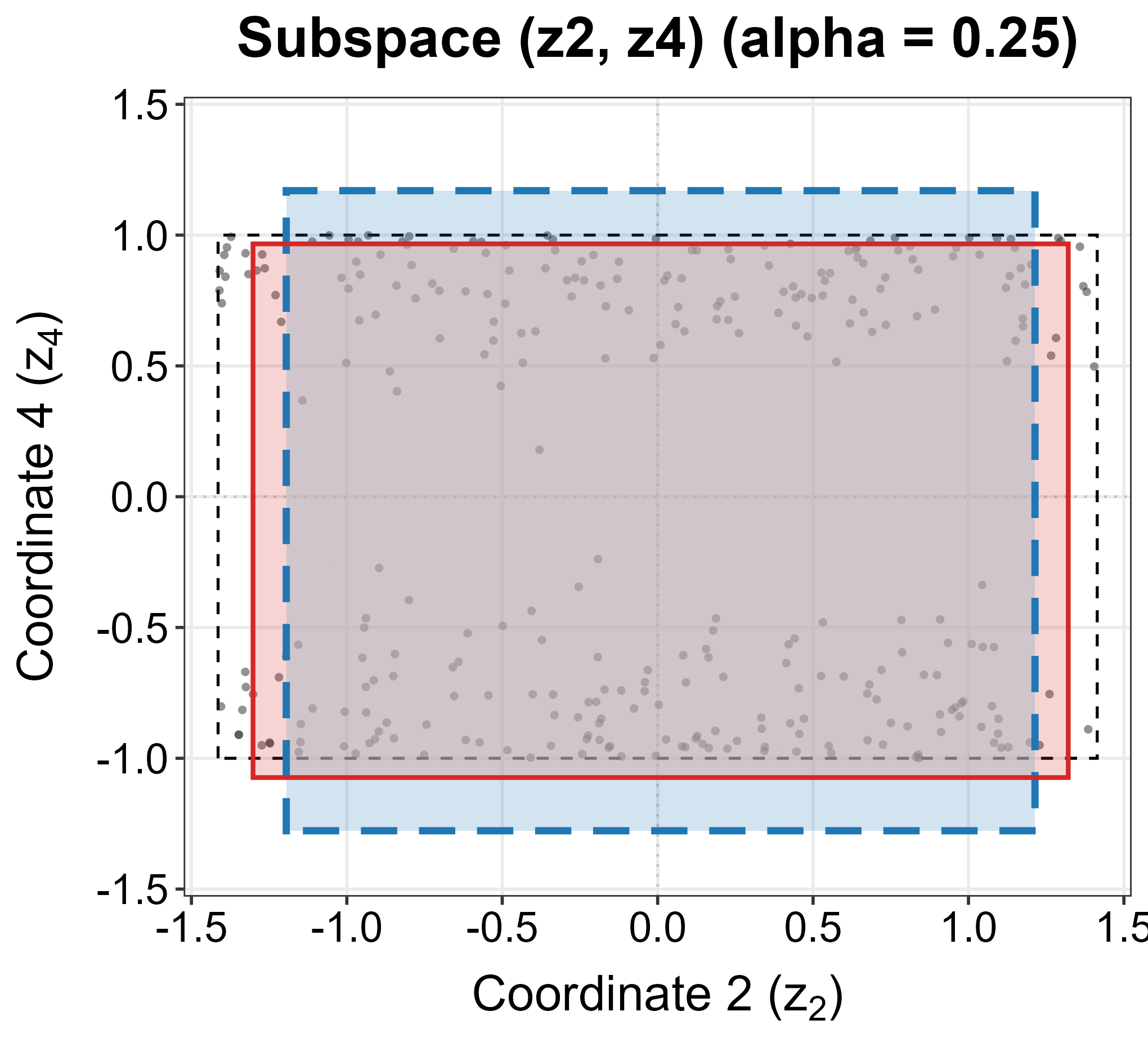}
        \caption{}
        \label{fig:L1_sub7}
    \end{subfigure}
    \hfill
    \begin{subfigure}[t]{0.32\textwidth}
        \includegraphics[width=\textwidth]{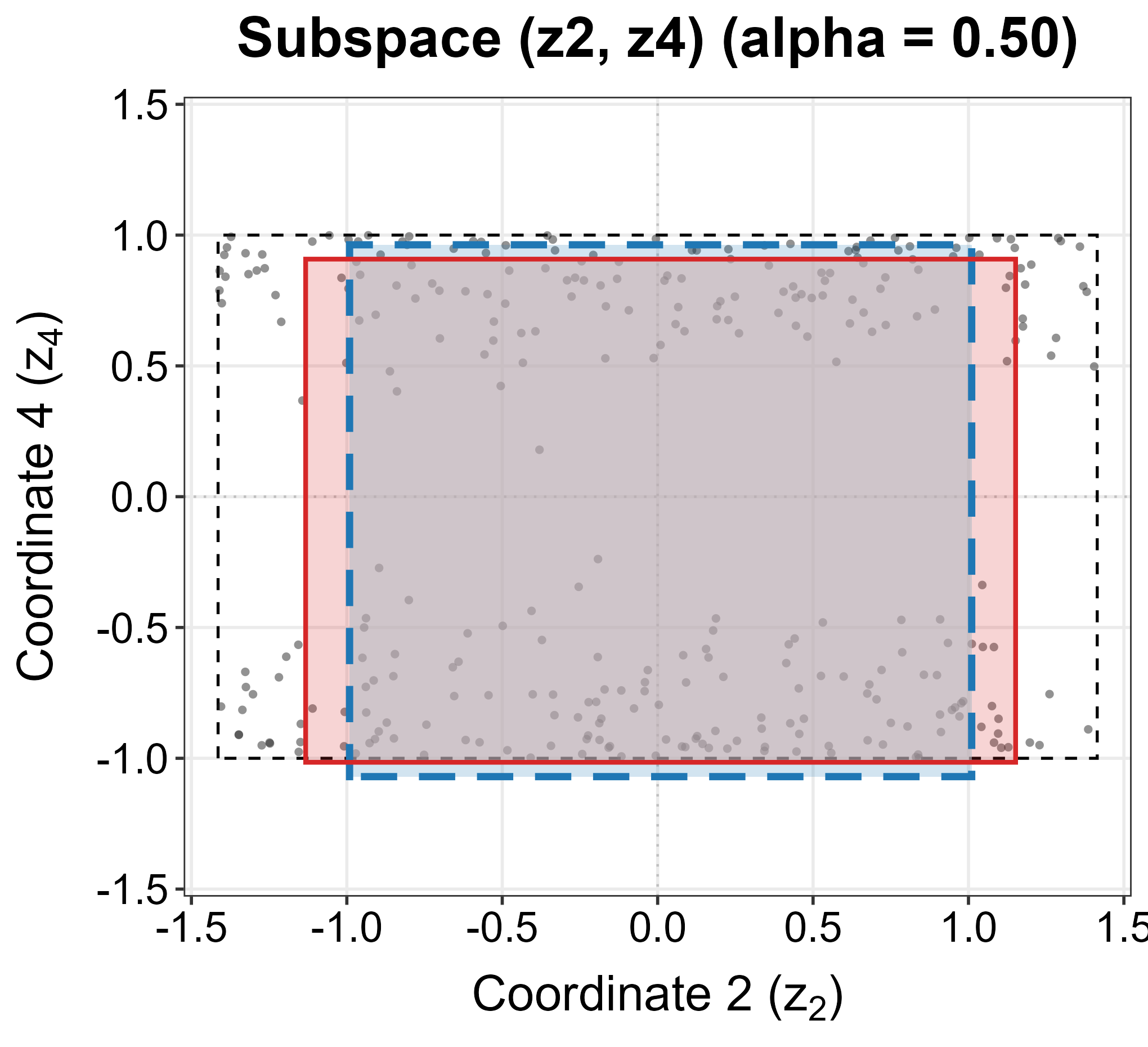}
        \caption{}
        \label{fig:L1_sub8}
    \end{subfigure}
    \caption{Diagnostic evaluations under Setting~L1 ($p=4$). (a)--(b) Conformal calibration check and perturbation compactness metrics. (c)--(h) 2D subspace projections of empirical conformal prediction sets: the proposed HRA-$L^{\infty}$ sets are delineated by the \textbf{solid rectangular boundaries}, the benchmark Modulated $L^{\infty}$-norm sets are delineated by the \textbf{thick dashed boundaries}, and the underlying true compact support $[-a_j, a_j] \times [-1, 1]$ is delineated by the outer \textbf{thin dashed reference frame}.}
    \label{fig:L1}
\end{figure}

\begin{table}[htbp]
\centering
\caption{Quantitative diagnostic metrics of conformal $p$-value distributions under Setting L1 ($p=4$) across baseline and point anomaly settings. Values report median, interquartile range (IQR), and mean $-\log(p)$ over test instances.}
\label{tab:L1}
\begin{tabular}{@{} l
                 S[table-format=1.3]
                 S[table-format=1.3]
                 S[table-format=1.3]
                 S[table-format=1.3]
                 S[table-format=1.3]
                 S[table-format=1.3] @{}}
\toprule
                        & \multicolumn{3}{l}{Baseline Setting} & \multicolumn{3}{l}{Point Anomaly Setting} \\ \midrule
Method                  & {Median} & {IQR} & {Mean $-\log(p)$} & {Median} & {IQR} & {Mean $-\log(p)$} \\ \midrule
Borda Count             & 0.451 & 0.455 & 1.044 & 0.402 & 0.452 & 1.350 \\
HRA-$L^{\infty}$         & 0.445 & 0.443 & 1.075 & \bfseries 0.110 & \bfseries 0.449 & \bfseries 3.010 \\
HRA-$L^{1}$             & 0.445 & 0.443 & 1.075 & \bfseries 0.110 & \bfseries 0.449 & \bfseries 3.010 \\
Modulated $L^\infty$-norm & 0.422 & 0.539 & 1.125 & 0.136 & 0.505 & 2.815 \\
Plackett-Luce           & 0.458 & 0.455 & 1.051 & 0.440 & 0.551 & 1.207 \\
Schulze Method          & 0.453 & 0.529 & 1.064 & 0.191 & 0.485 & 1.780 \\
Spearman's Footrule     & 0.480 & 0.474 & 1.054 & 0.415 & 0.580 & 1.710 \\ \bottomrule
\end{tabular}
\end{table}

As shown in Figure~\ref{fig:L1_sub1} and Table~\ref{tab:L1}, all candidate frameworks satisfy marginal coverage on unperturbed validation instances, with empirical CDF (ECDF) curves adhering closely to the uniform reference line. Under localized coordinate contamination (Figure~\ref{fig:L1_sub2} and Table~\ref{tab:L1}), HRA-$L^\infty$ and HRA-$L^1$ achieve the sharpest concentration of low $p$-values (median $0.110$, mean $-\log(p)$ of $3.010$), outperforming both the Modulated $L^\infty$-norm and traditional rank baselines.

Figures~\ref{fig:L1_sub3}--\ref{fig:L1_sub8} visualize this mechanism via 2D orthogonal projections of the 4D prediction region $\mathcal{C}_{n+1}$ onto the coordinate planes $(z_1, z_3)$ and $(z_2, z_4)$ across nominal coverage levels $1-\alpha \in \{0.90, 0.75, 0.50\}$. Because the Modulated $L^\infty$-norm standardizes coordinates solely via empirical means and variances, it implicitly assumes that moment matching suffices to govern geometric dispersion. However, distributions that share identical first two moments can exhibit drastically different tail behaviors and compact support geometries. Consequently, the Modulated $L^\infty$-norm expands isotropically across standardized coordinates. As delineated by the \textbf{thick dashed boundaries} in Figures~\ref{fig:L1_sub3}, \ref{fig:L1_sub4}, \ref{fig:L1_sub6}, and \ref{fig:L1_sub7}, it visibly overextends beyond the true compact support limit $[-1, 1]$ along $z_3$ and $z_4$ (marked by the \textbf{thin dashed reference frames}) at nominal coverage levels $1-\alpha \in \{0.90, 0.75\}$, thereby generating redundant volume over zero-density regions.

In sharp contrast, although \mbox{HRA-$L^\infty$} evaluates coordinate-wise identical discrepancy scores as the Modulated $L^\infty$-norm, its hierarchical tier-filtering mechanism adaptively isolates extreme coordinate deviations. As delineated by the \textbf{solid rectangular boundaries}, \mbox{HRA-$L^\infty$} closely aligns its prediction boundaries with the true underlying support across all dimensions. Although minor empirical boundary overshoot may occasionally occur due to finite-sample calibration fluctuations, \mbox{HRA-$L^\infty$} substantially restricts redundant volume outside the compact support compared to the pronounced overextension of the baseline. At nominal coverage $1-\alpha=0.50$ (Figures~\ref{fig:L1_sub5} and \ref{fig:L1_sub8}), whereas the benchmark region (\textbf{thick dashed boundary}) over-contracts along $z_1$ and $z_2$ while excessively spanning nearly the entire domain on $z_3$ and $z_4$, \mbox{HRA-$L^\infty$} (\textbf{solid boundary}) contracts non-isotropically in close fidelity to the heterogeneous coordinate geometries.

\subsection{Simulation Experiments on Functional Data}
\label{simulation_functional}
Beyond finite-dimensional vector regimes, we extend empirical evaluations to functional data analysis (FDA) to investigate continuous spatio-temporal dependencies. We synthesize $n = 600$ functional trajectories evaluated on an equidistant grid of $p = 30$ time points $t_j \in [0, 1]$ ($j = 1, \dots, p$) via a regularized Karhunen--Loève expansion:
\begin{equation}
    Y_i(t_j) = \mu(t_j) + \sum_{k=1}^{K} \xi_{i,k} \phi_{k}(t_j) + \epsilon_{i,j},
\end{equation}
where the mean profile is $\mu(t) = 10\sin(2\pi t) + 5\cos(4\pi t)$, and the truncation rank is $K = 5$. The orthonormal basis comprises $\phi_{1}(t) = 1$, supplemented by trigonometric pairs $\phi_{k}(t) = \sqrt{2}\sin(k\pi t)$ for even $k$ and $\phi_{k}(t) = \sqrt{2}\cos((k-1)\pi t)$ for odd $k$. The principal scores are independently sampled from $\xi_{i,k} \sim \mathcal{N}(0, \lambda_k)$ with eigenvalue decay $\boldsymbol{\lambda} = (1, 1/2, 1/2, 1/4, 1/4)^\top$, and the baseline measurement noise follows $\epsilon_{i,j} \sim \mathcal{N}(0, 1.0)$.

We investigate three distinct functional regimes:
\begin{enumerate}
    \item \textbf{Setting M1 (Vanilla Smooth Functional Data):} Unperturbed baseline trajectories generated directly from the reference model.
    \item \textbf{Setting M2 (Mid-to-Late Jumps):} For time points in the latter half of the domain ($t_j \in [0.5, 1]$, corresponding to $j \in \{16, \dots, 30\}$), independent jumps of magnitude $9.0$ are added to $\epsilon_{i,j}$ with activation probability $p_0 = 0.1$.
    \item \textbf{Setting M3 (Late-Domain Jumps):} Identical to Setting M2, with the sparse jumps ($p_0 = 0.1$, magnitude $9.0$) restricted to the final third of the time domain ($t_j \in [2/3, 1]$, corresponding to $j \in \{21, \dots, 30\}$).
\end{enumerate}

Following the protocol in Section~\ref{simulation_low_dim}, generated datasets are partitioned into training ($\mathcal{D}_{\text{train}}$), calibration ($\mathcal{D}_{\text{cali}}$), and test ($\mathcal{D}_{\text{test}}$) sets of $200$ trajectories each. For each trajectory in $\mathcal{D}_{\text{test}}$, a time index $j \in \{1, \dots, p\}$ is randomly selected and perturbed via:
\begin{equation}
    Y_i(t_j) \leftarrow Y_i(t_j) + 3 s_j \cdot W_i,
\end{equation}
where $W_i \sim \mathcal{N}(0, 1)$ and $s_j = \sqrt{\frac{1}{n-1}\sum_{i=1}^n (Y_i(t_j) - \bar{Y}(t_j))^2}$ denotes the empirical standard deviation across the pooled dataset at grid point $t_j$.

\begin{figure}[htbp]
    \centering
    \begin{subfigure}[t]{0.45\textwidth}
        \includegraphics[width=\textwidth]{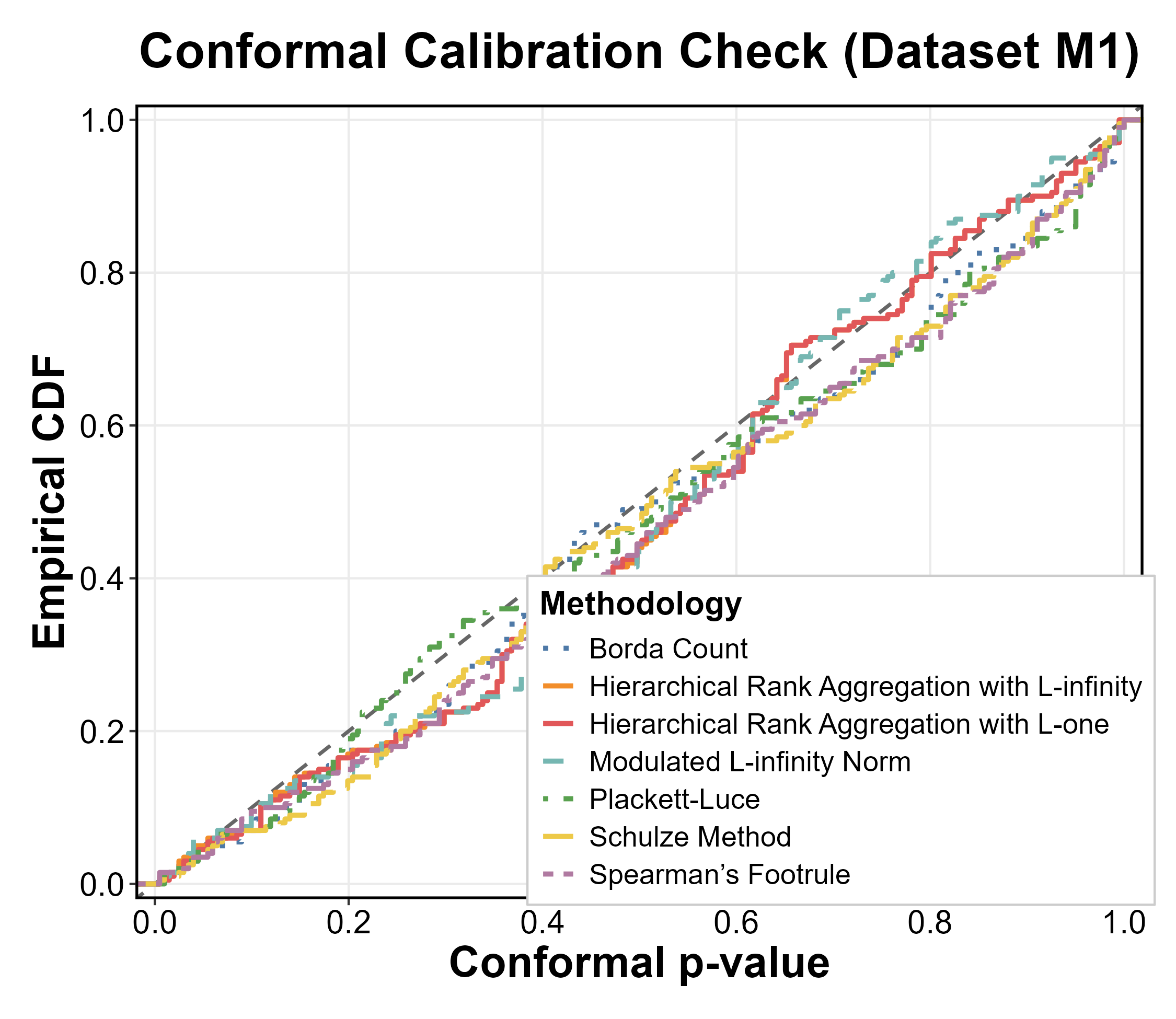}
        \caption{}
        \label{fig:M1_sub1}
    \end{subfigure}
    \hfill
    \begin{subfigure}[t]{0.45\textwidth}
        \includegraphics[width=\textwidth]{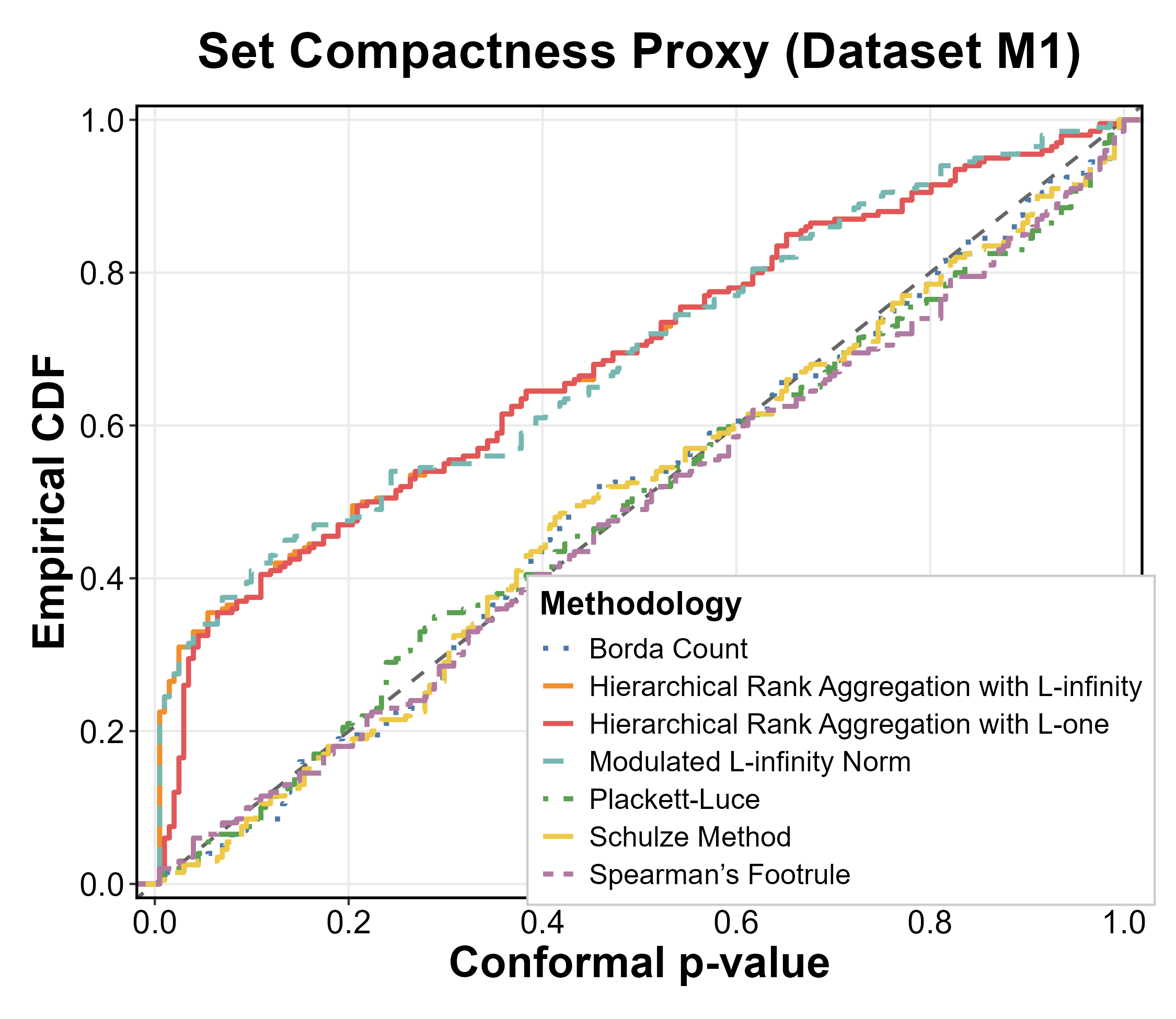}
        \caption{}
        \label{fig:M1_sub2}
    \end{subfigure}
    \hfill
    \begin{subfigure}[t]{0.32\textwidth}
        \includegraphics[width=\textwidth]{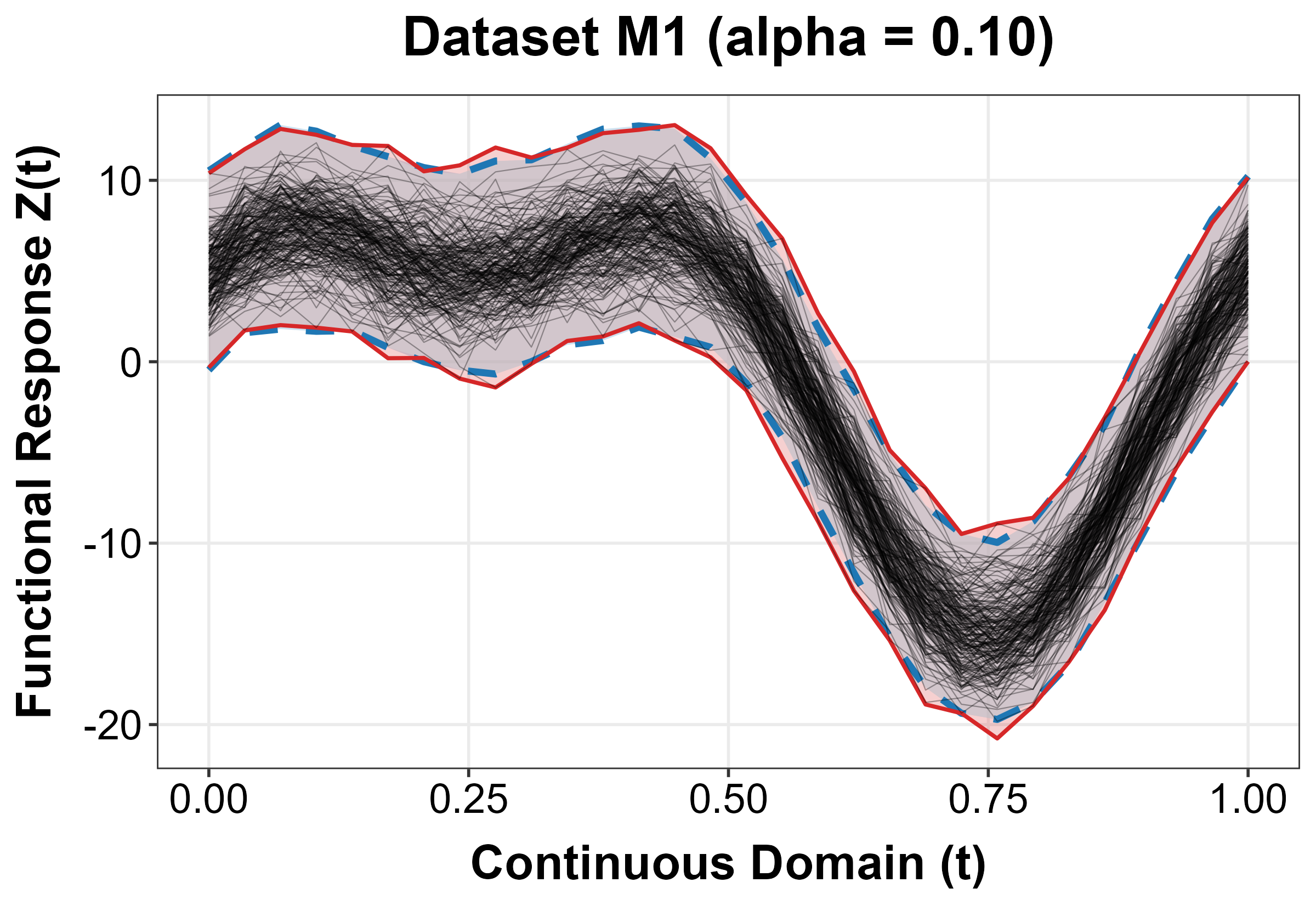}
        \caption{}
        \label{fig:M1_sub3}
    \end{subfigure}
    \hfill
    \begin{subfigure}[t]{0.32\textwidth}
        \includegraphics[width=\textwidth]{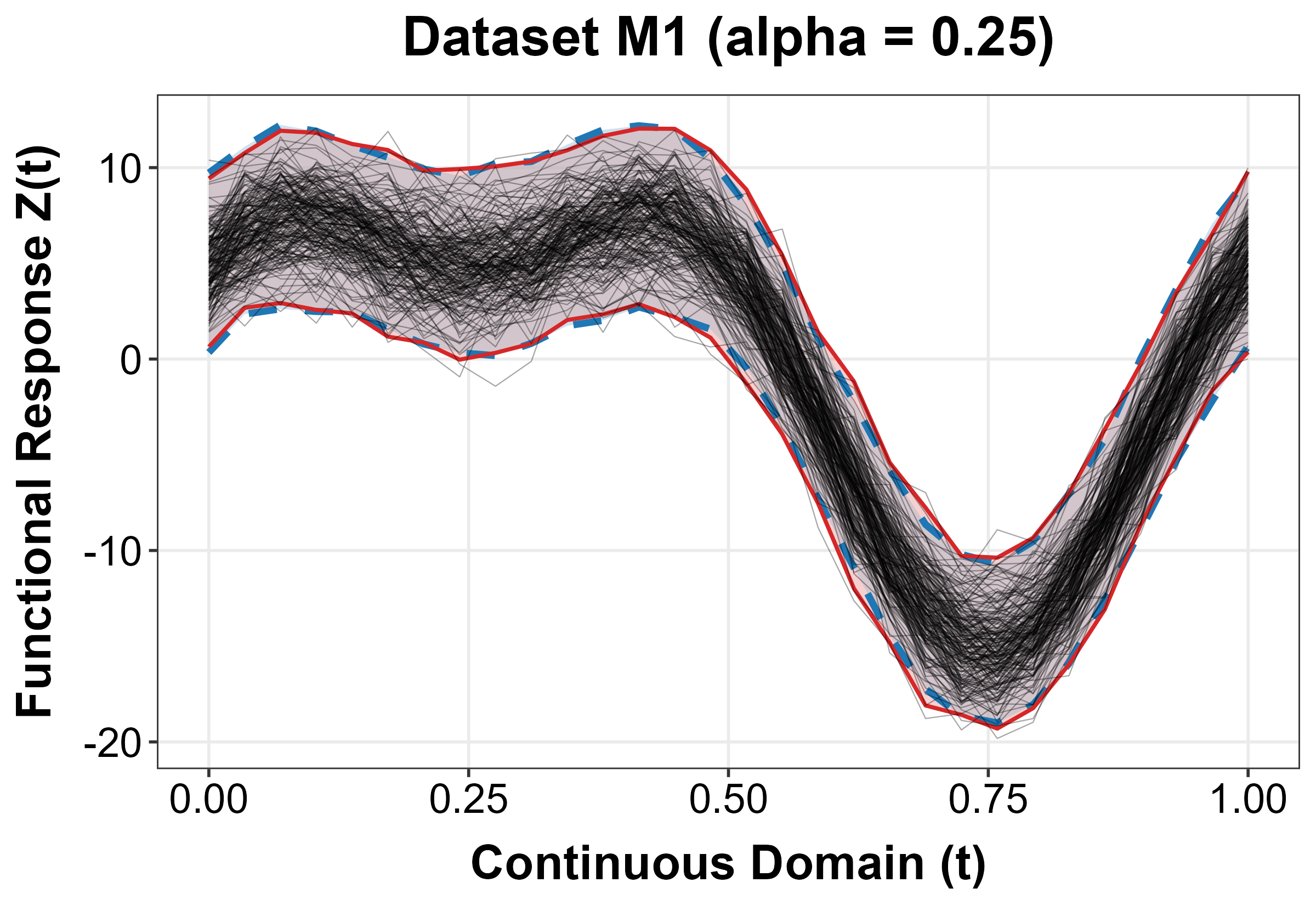}
        \caption{}
        \label{fig:M1_sub4}
    \end{subfigure}
    \hfill
    \begin{subfigure}[t]{0.32\textwidth}
        \includegraphics[width=\textwidth]{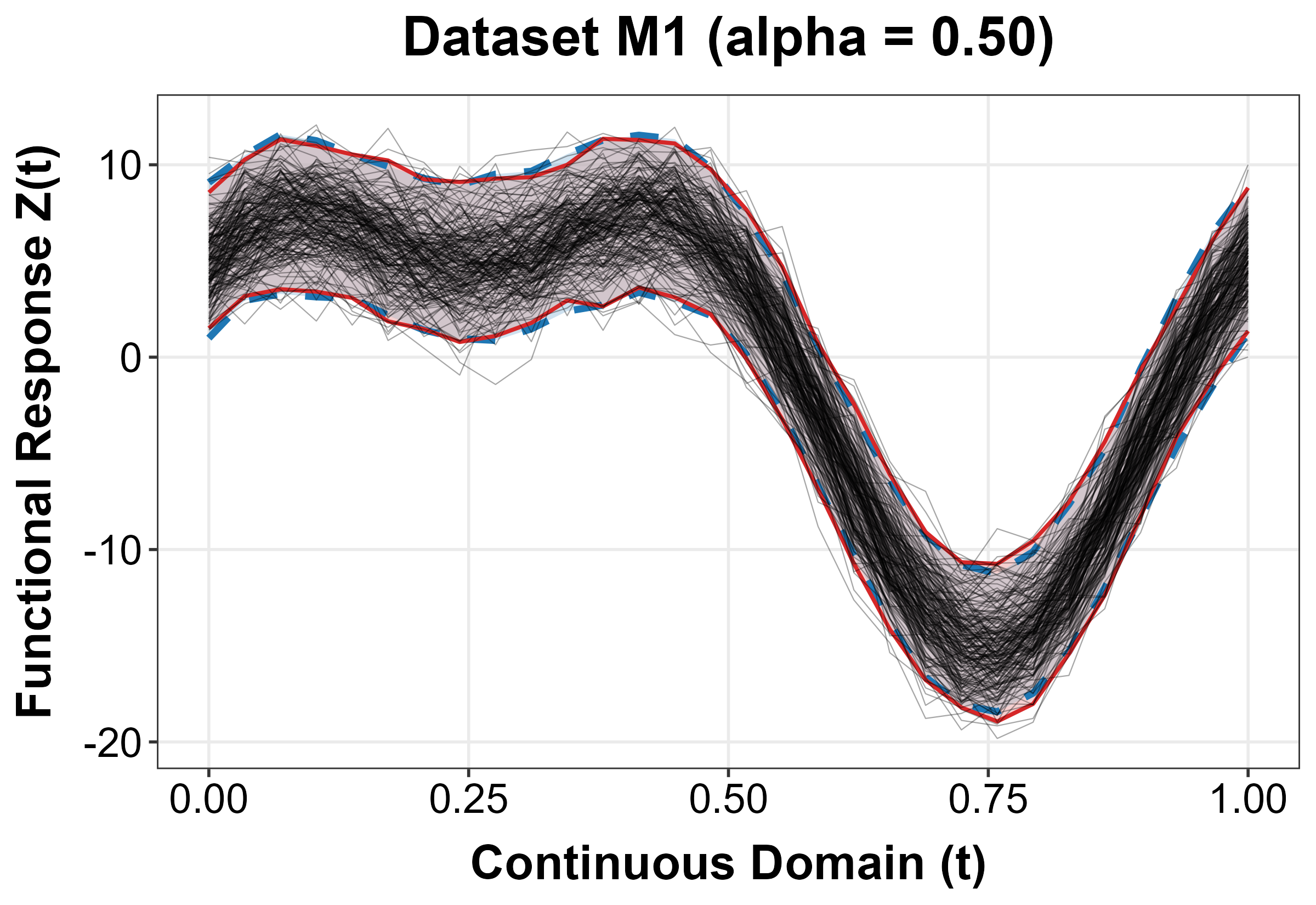}
        \caption{}
        \label{fig:M1_sub5}
    \end{subfigure}
    \caption{Diagnostic evaluations under Setting~M1. (a)--(b) Empirical CDF curves of conformal $p$-values under nominal unperturbed regimes and localized spectral contamination. (c)--(e) Visual overlays of functional conformal prediction bands constructed by \mbox{HRA-$L^{\infty}$} (delineated by the \textbf{solid outer envelopes}) versus the benchmark Modulated $L^{\infty}$-norm (delineated by the \textbf{dashed outer envelopes}), with individual trajectory realizations displayed in the background.}
    \label{fig:M1}
\end{figure}

\begin{table}[htbp]
\centering
\caption{Quantitative diagnostic metrics of conformal $p$-value distributions under Setting M1 across $200$ evaluation trajectories. Values report median, interquartile range (IQR), and mean $-\log(p)$ over test instances.}
\label{tab:M1}
\begin{tabular}{@{} l
                 S[table-format=1.3]
                 S[table-format=1.3]
                 S[table-format=1.3]
                 S[table-format=1.3]
                 S[table-format=1.3]
                 S[table-format=1.3] @{}}
\toprule
                        & \multicolumn{3}{l}{Baseline Setting} & \multicolumn{3}{l}{Point Anomaly Setting} \\ \midrule
Method                  & {Median} & {IQR} & {Mean $-\log(p)$} & {Median} & {IQR} & {Mean $-\log(p)$} \\ \midrule
Borda Count             & 0.515 & 0.498 & 0.888 & 0.449 & 0.480 & 0.960 \\
HRA-$L^{\infty}$         & 0.547 & 0.417 & 0.906 & \bfseries 0.221 & \bfseries 0.527 & \bfseries 2.280 \\
HRA-$L^{1}$             & 0.547 & 0.417 & 0.890 & 0.226 & 0.512 & 1.929 \\
Modulated $L^\infty$-norm & 0.535 & 0.347 & 0.909 & 0.234 & 0.545 & \bfseries 2.290 \\
Plackett-Luce           & 0.527 & 0.577 & 0.923 & 0.490 & 0.539 & 0.982 \\
Schulze Method          & 0.512 & 0.522 & 0.861 & 0.465 & 0.500 & 0.946 \\
Spearman's Footrule     & 0.560 & 0.504 & 0.867 & 0.510 & 0.527 & 0.980 \\ \bottomrule
\end{tabular}
\end{table}

Under Setting M1 (Table~\ref{tab:M1} and Figure~\ref{fig:M1}), all candidate paradigms validate nominal marginal coverage under exchangeability (Figure~\ref{fig:M1_sub1}). Under localized point anomalies (Figure~\ref{fig:M1_sub2}), HRA-$L^\infty$, HRA-$L^1$, and the Modulated $L^\infty$-norm demonstrate rapid leftward ECDF concentrations, whereas traditional rank aggregations display marked diagnostic inertia. Because this baseline setting exhibits variance homogeneity across time, Figures~\ref{fig:M1_sub3}--\ref{fig:M1_sub5} show that HRA-$L^\infty$ and the Modulated $L^\infty$-norm produce matching functional envelopes across all coverage levels, demonstrating that HRA-$L^\infty$ achieves predictive compactness equivalent to continuous supremum norms.

\begin{figure}[htbp]
    \centering
    \begin{subfigure}[t]{0.45\textwidth}
        \includegraphics[width=\textwidth]{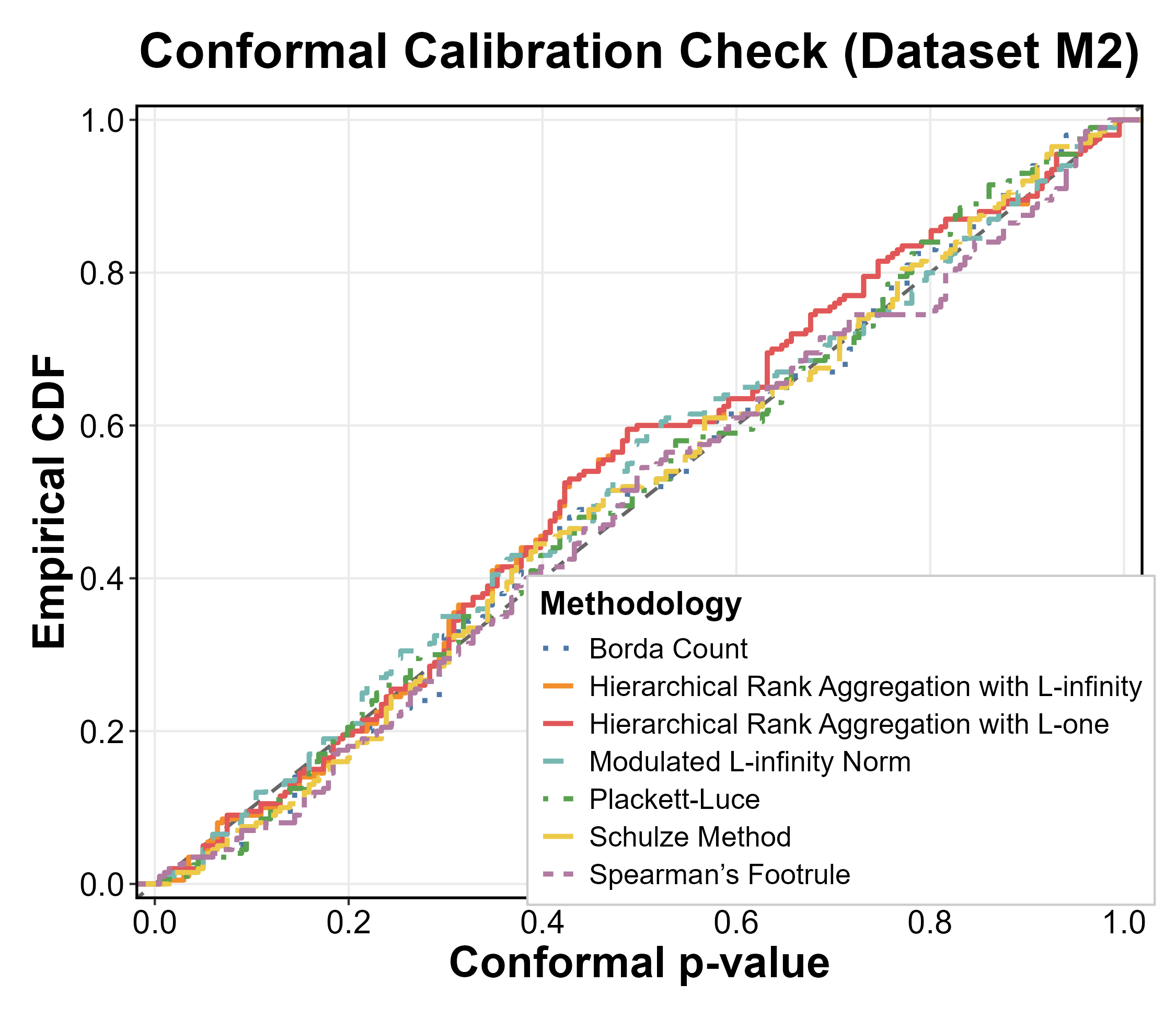}
        \caption{}
        \label{fig:M2_sub1}
    \end{subfigure}
    \hfill
    \begin{subfigure}[t]{0.45\textwidth}
        \includegraphics[width=\textwidth]{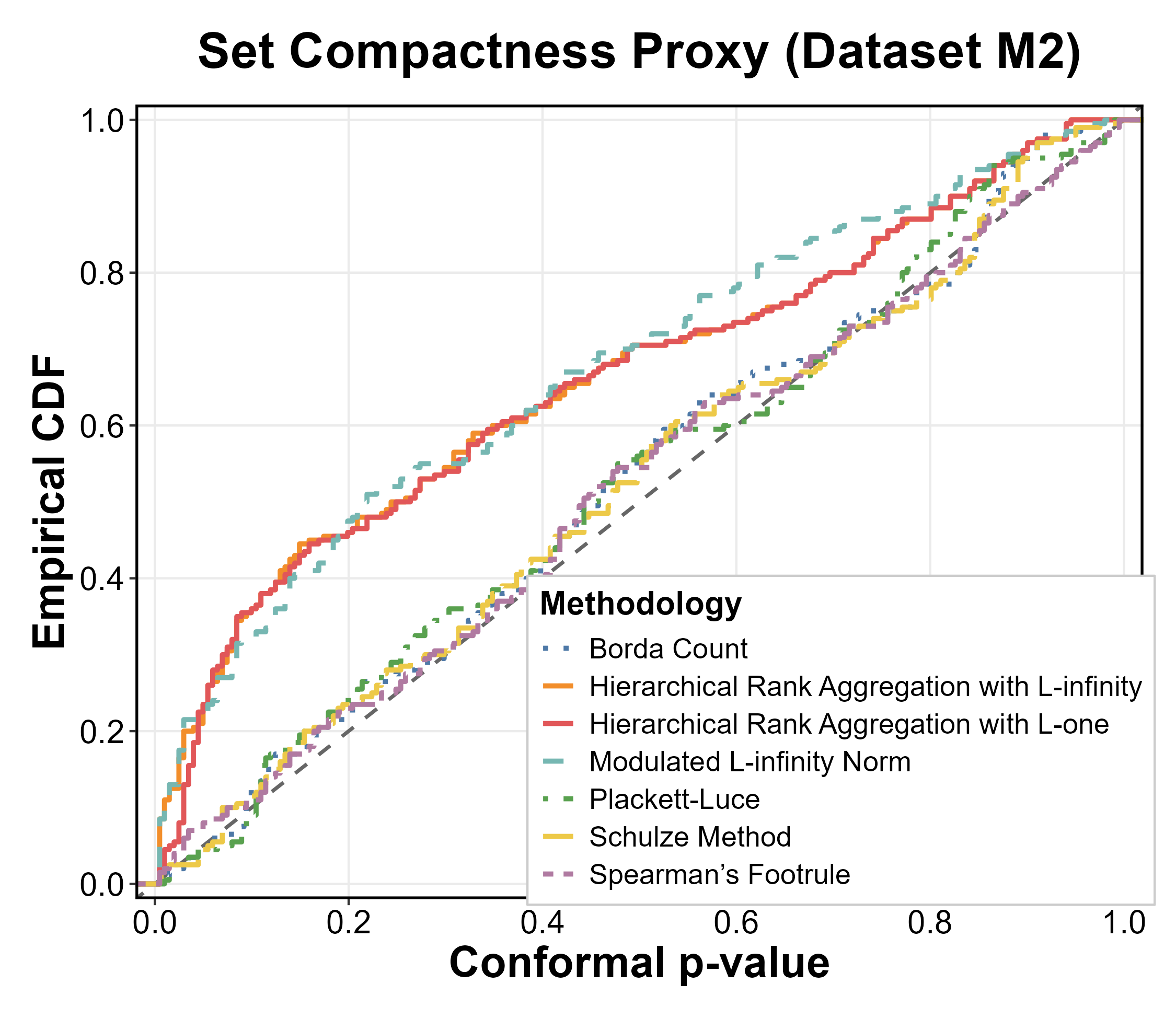}
        \caption{}
        \label{fig:M2_sub2}
    \end{subfigure}
    \hfill
    \begin{subfigure}[t]{0.32\textwidth}
        \includegraphics[width=\textwidth]{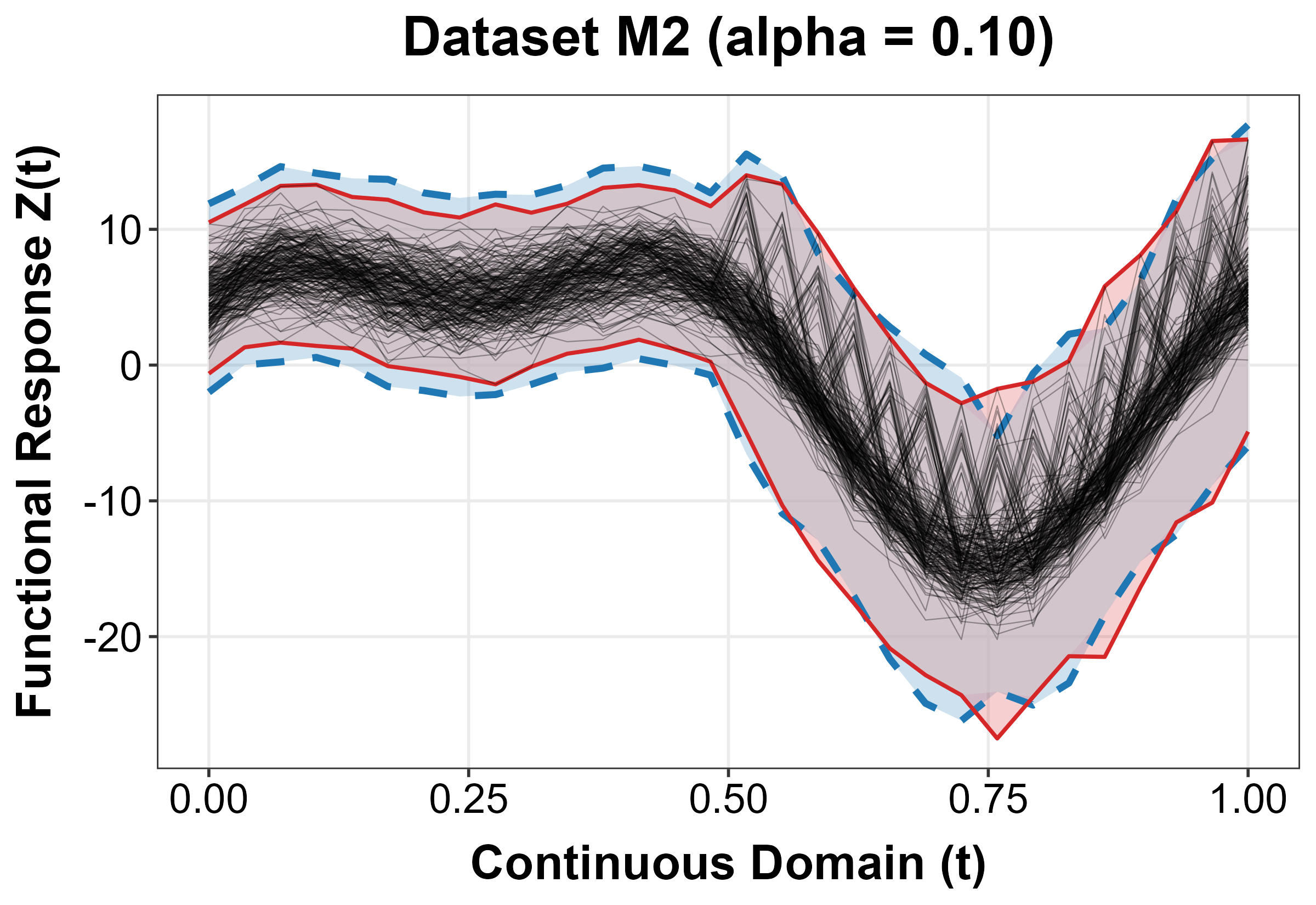}
        \caption{}
        \label{fig:M2_sub3}
    \end{subfigure}
    \hfill
    \begin{subfigure}[t]{0.32\textwidth}
        \includegraphics[width=\textwidth]{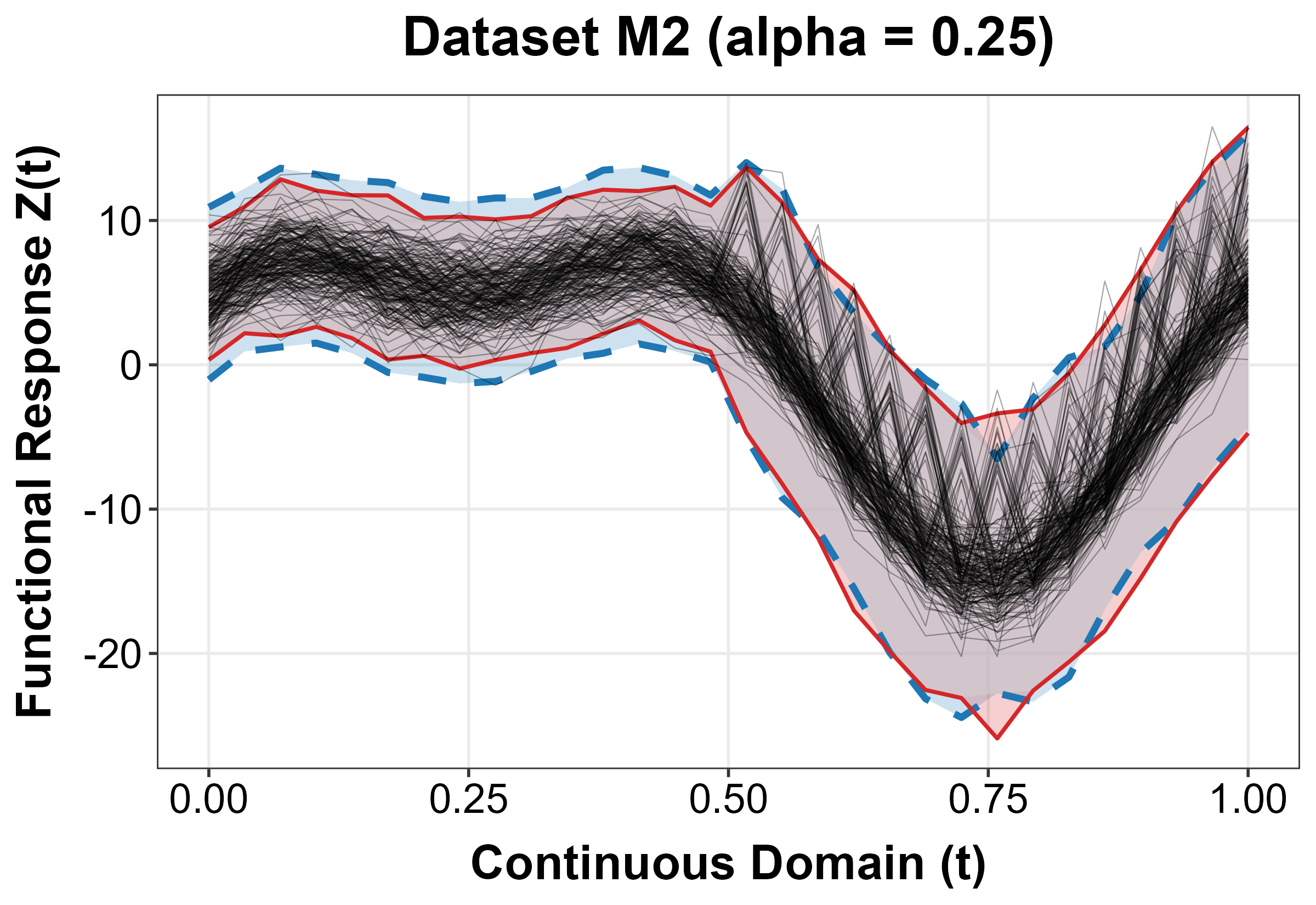}
        \caption{}
        \label{fig:M2_sub4}
    \end{subfigure}
    \hfill
    \begin{subfigure}[t]{0.32\textwidth}
        \includegraphics[width=\textwidth]{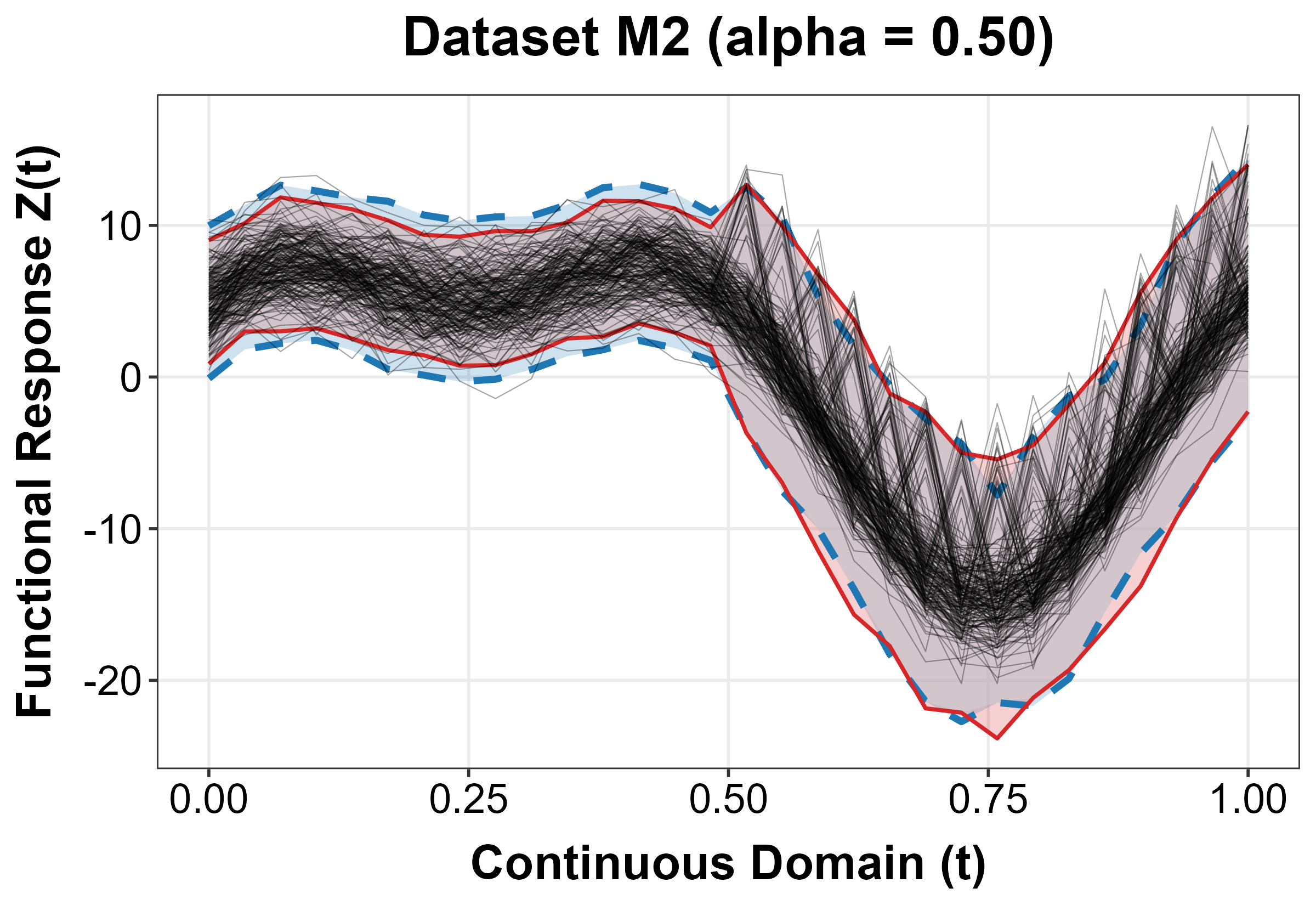}
        \caption{}
        \label{fig:M2_sub5}
    \end{subfigure}
    \caption{Diagnostic evaluations under Setting M2 with localized jumps for $t \ge 0.5$.}
    \label{fig:M2}
\end{figure}

\begin{table}[htbp]
\centering
\caption{Quantitative diagnostic metrics of conformal $p$-value distributions under Setting M2 across $200$ evaluation trajectories. Values report median, interquartile range (IQR), and mean $-\log(p)$ over test instances.}
\label{tab:M2}
\begin{tabular}{@{} l
                 S[table-format=1.3]
                 S[table-format=1.3]
                 S[table-format=1.3]
                 S[table-format=1.3]
                 S[table-format=1.3]
                 S[table-format=1.3] @{}}
\toprule
                        & \multicolumn{3}{l}{Baseline Setting} & \multicolumn{3}{l}{Point Anomaly Setting} \\ \midrule
Method                  & {Median} & {IQR} & {Mean $-\log(p)$} & {Median} & {IQR} & {Mean $-\log(p)$} \\ \midrule
Borda Count             & 0.484 & 0.443 & 0.952 & 0.458 & 0.532 & 1.044 \\
HRA-$L^{\infty}$         & 0.423 & 0.428 & 1.021 & 0.251 & 0.573 & 1.886 \\
HRA-$L^{1}$             & 0.420 & 0.442 & 1.033 & 0.256 & 0.575 & 1.747 \\
Modulated $L^\infty$-norm & 0.453 & 0.532 & 1.022 & \bfseries 0.216 & \bfseries 0.489 & \bfseries 1.890 \\
Plackett-Luce           & 0.493 & 0.515 & 0.957 & 0.453 & 0.547 & 1.047 \\
Schulze Method          & 0.498 & 0.500 & 0.946 & 0.445 & 0.572 & 1.052 \\
Spearman's Footrule     & 0.483 & 0.535 & 0.944 & 0.443 & 0.511 & 1.082 \\ \bottomrule
\end{tabular}
\end{table}

When localized heavy-tailed jumps are introduced for $t \ge 0.5$ in Setting M2 (Table~\ref{tab:M2} and Figure~\ref{fig:M2}), the visual prediction envelopes exhibit clear domain-adaptive behavior (Figures~\ref{fig:M2_sub3}--\ref{fig:M2_sub5}). Because the Modulated $L^{\infty}$-norm scales boundaries uniformly via global dispersion metrics, it fails to capture the heterogeneous domain distributions across the transition boundary. Consequently, on the unperturbed sub-domain ($t < 0.5$), the Modulated $L^{\infty}$-norm over-expands into low-density functional regions containing virtually no observed trajectories, while on the contaminated sub-domain ($t \ge 0.5$), it exhibits inadequate sensitivity to anomalous spikes and elevated tail variance. In contrast, although \mbox{HRA-$L^{\infty}$} employs identical coordinate discrepancy scores, its hierarchical rank aggregation mechanism enables localized geometric adaptation. Specifically, \mbox{HRA-$L^{\infty}$} constructs tighter envelopes that strictly avoid empty function space over the clean region ($t < 0.5$) while expanding responsively over the jump region ($t \ge 0.5$), effectively tailoring the envelope geometry to the localized data density across both sides of the change point.

\begin{figure}[htbp]
    \centering
    \begin{subfigure}[t]{0.45\textwidth}
        \includegraphics[width=\textwidth]{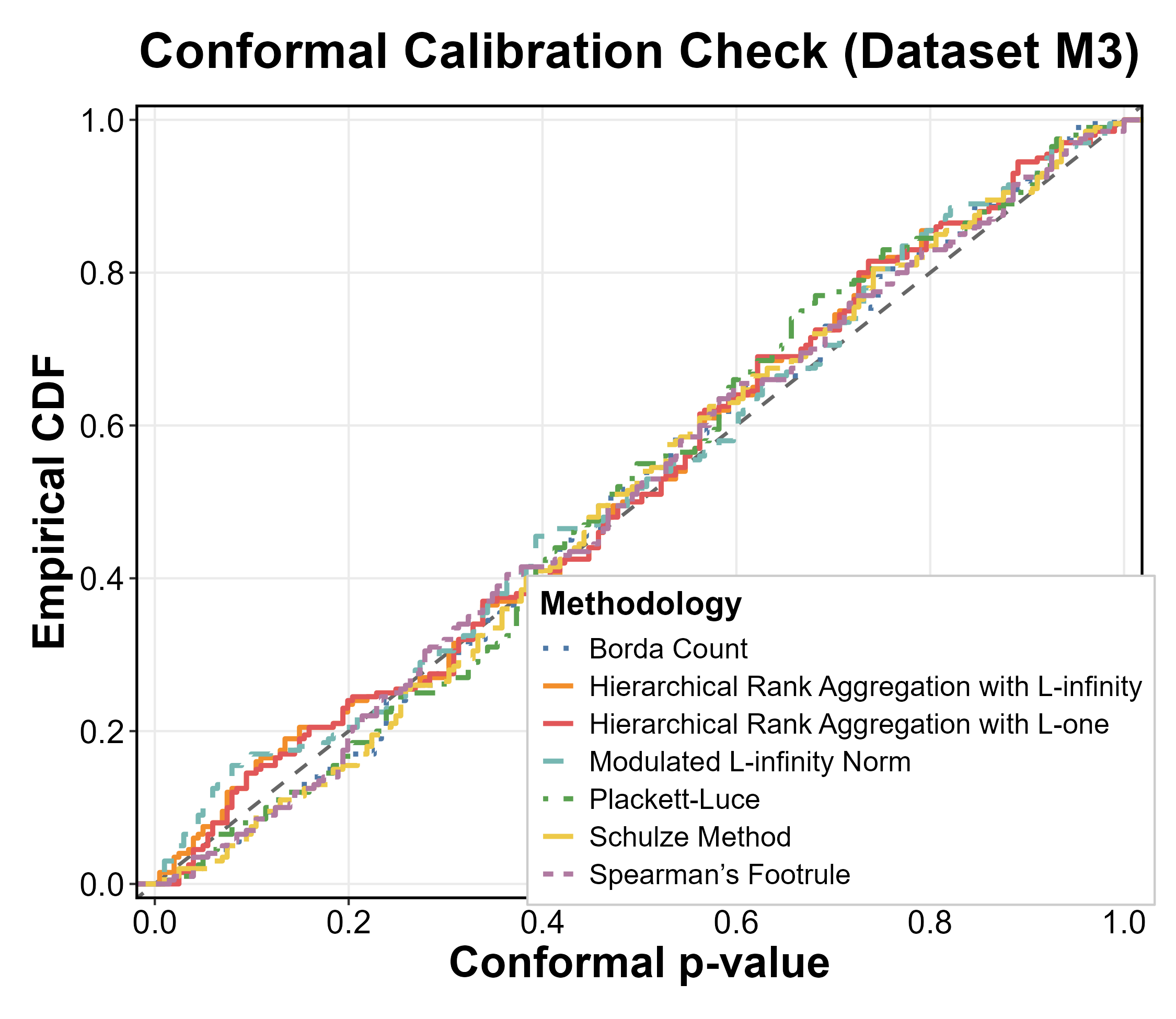}
        \caption{}
        \label{fig:M3_sub1}
    \end{subfigure}
    \hfill
    \begin{subfigure}[t]{0.45\textwidth}
        \includegraphics[width=\textwidth]{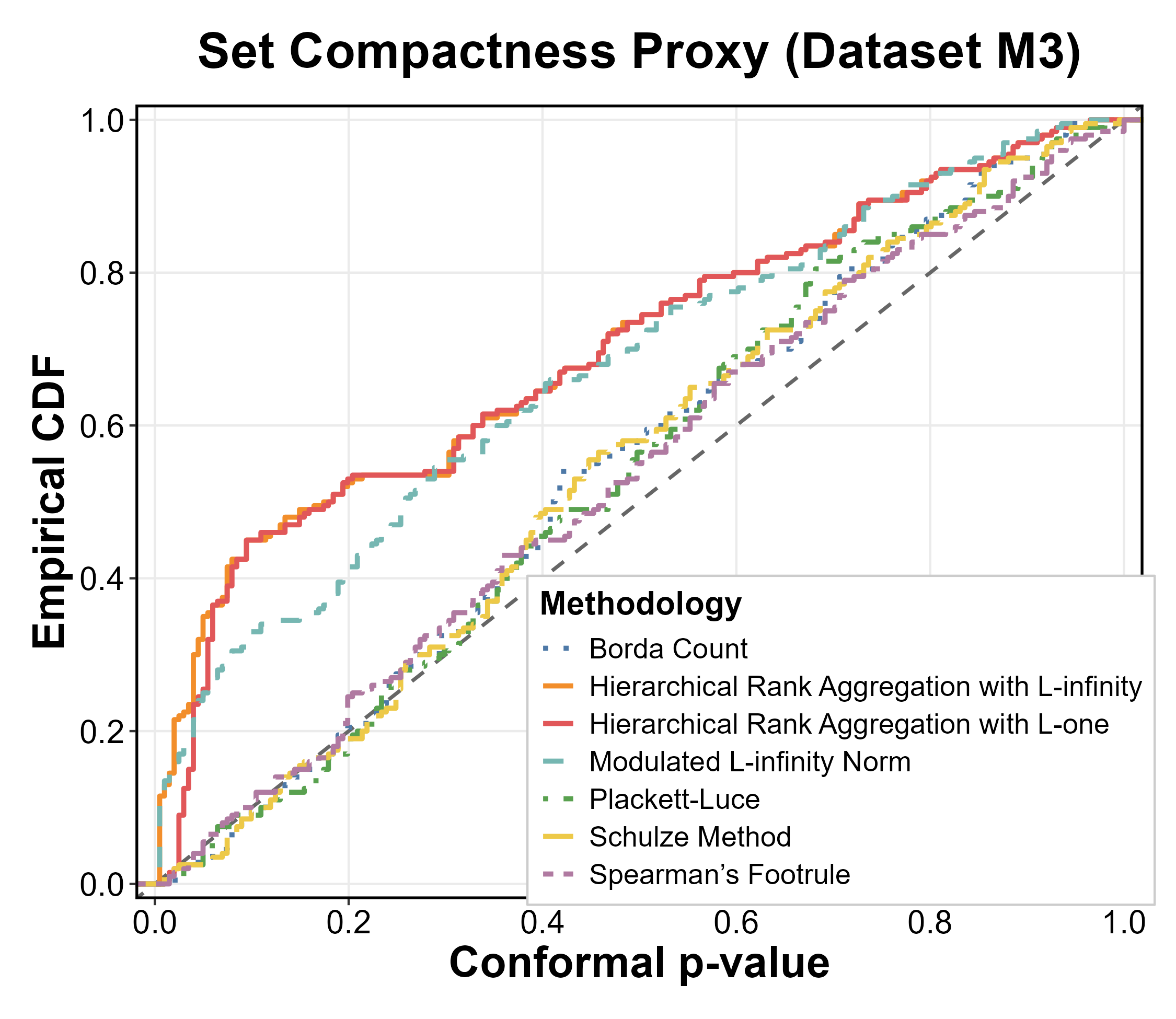}
        \caption{}
        \label{fig:M3_sub2}
    \end{subfigure}
    \hfill
    \begin{subfigure}[t]{0.32\textwidth}
        \includegraphics[width=\textwidth]{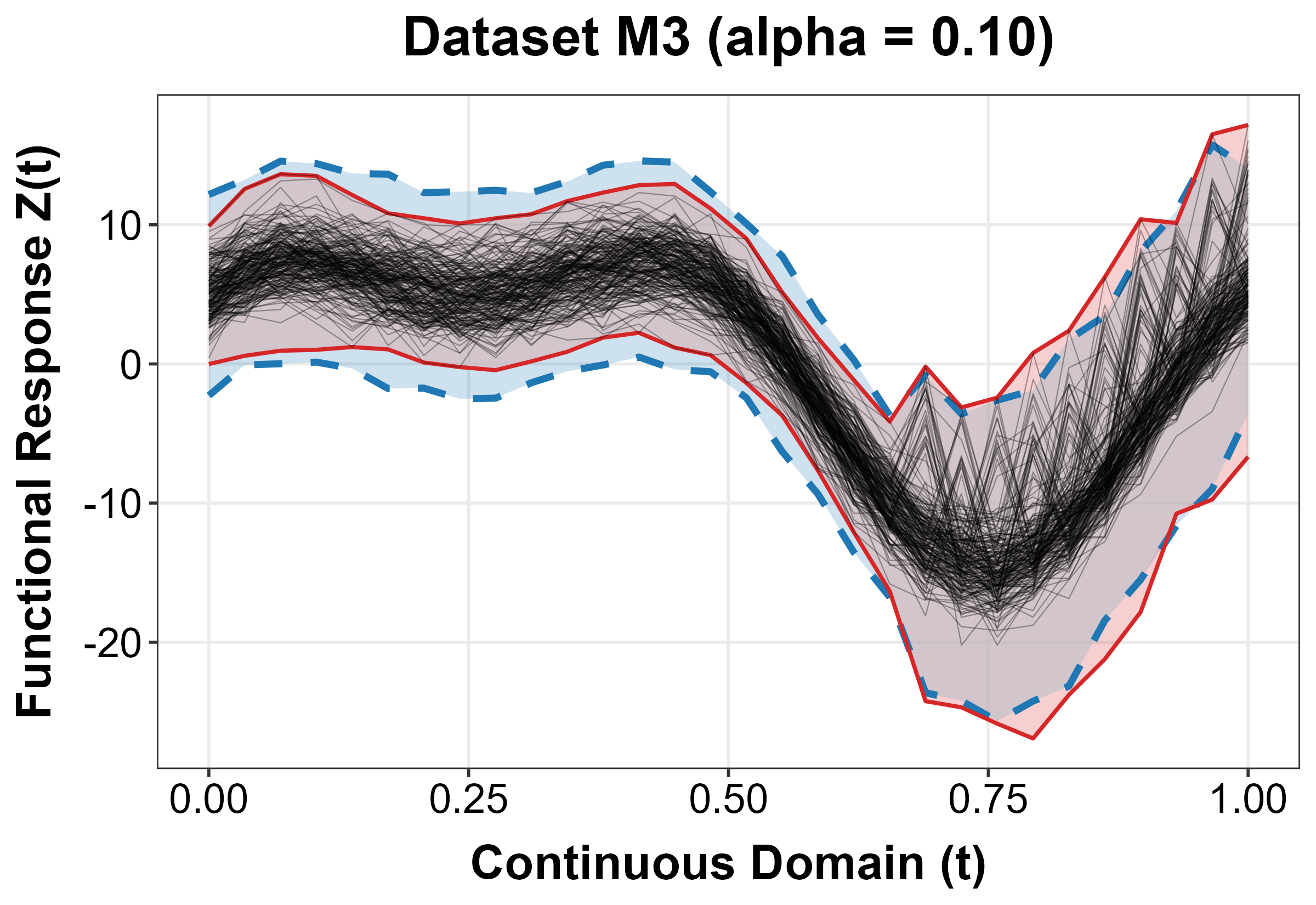}
        \caption{}
        \label{fig:M3_sub3}
    \end{subfigure}
    \hfill
    \begin{subfigure}[t]{0.32\textwidth}
        \includegraphics[width=\textwidth]{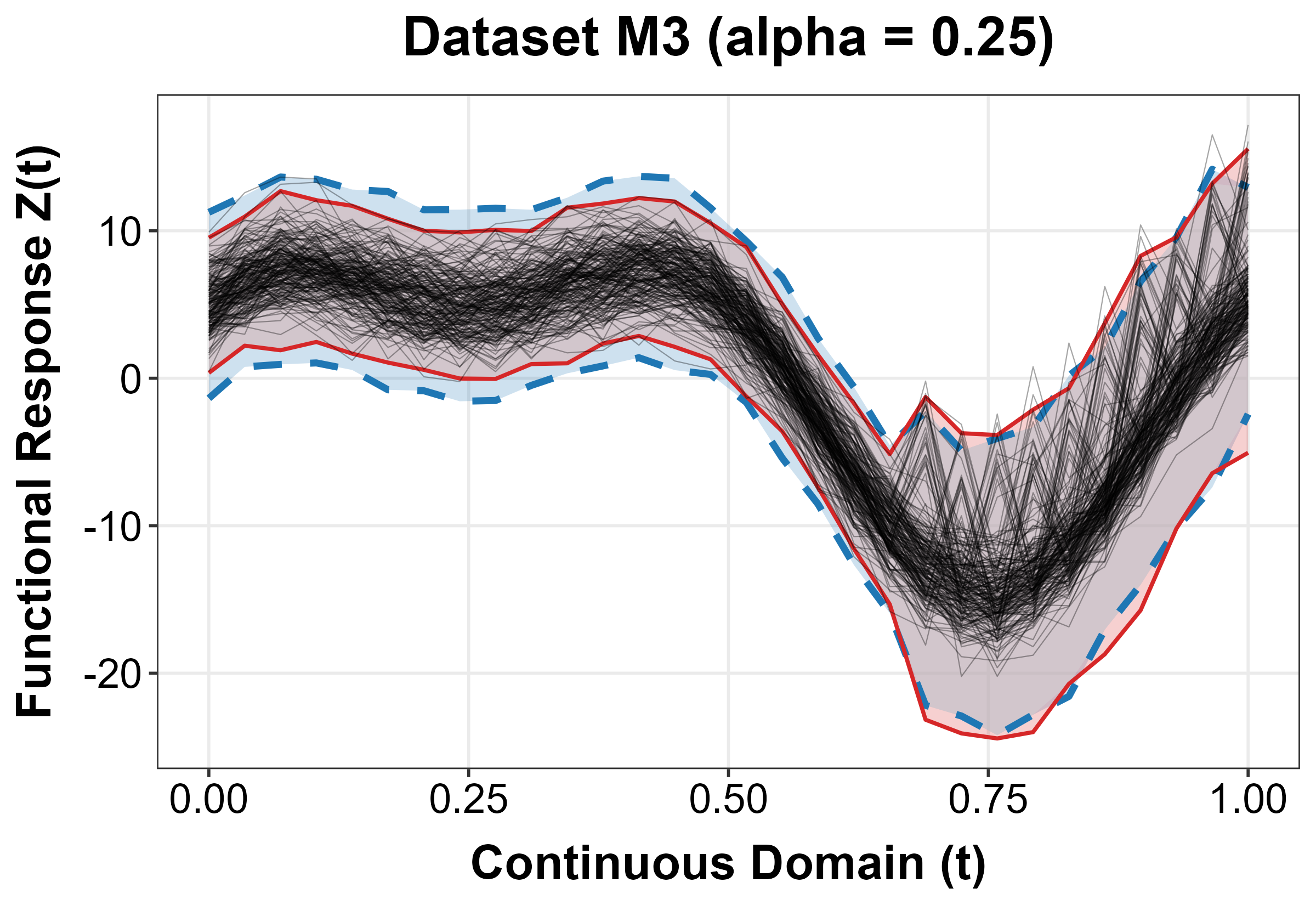}
        \caption{}
        \label{fig:M3_sub4}
    \end{subfigure}
    \hfill
    \begin{subfigure}[t]{0.32\textwidth}
        \includegraphics[width=\textwidth]{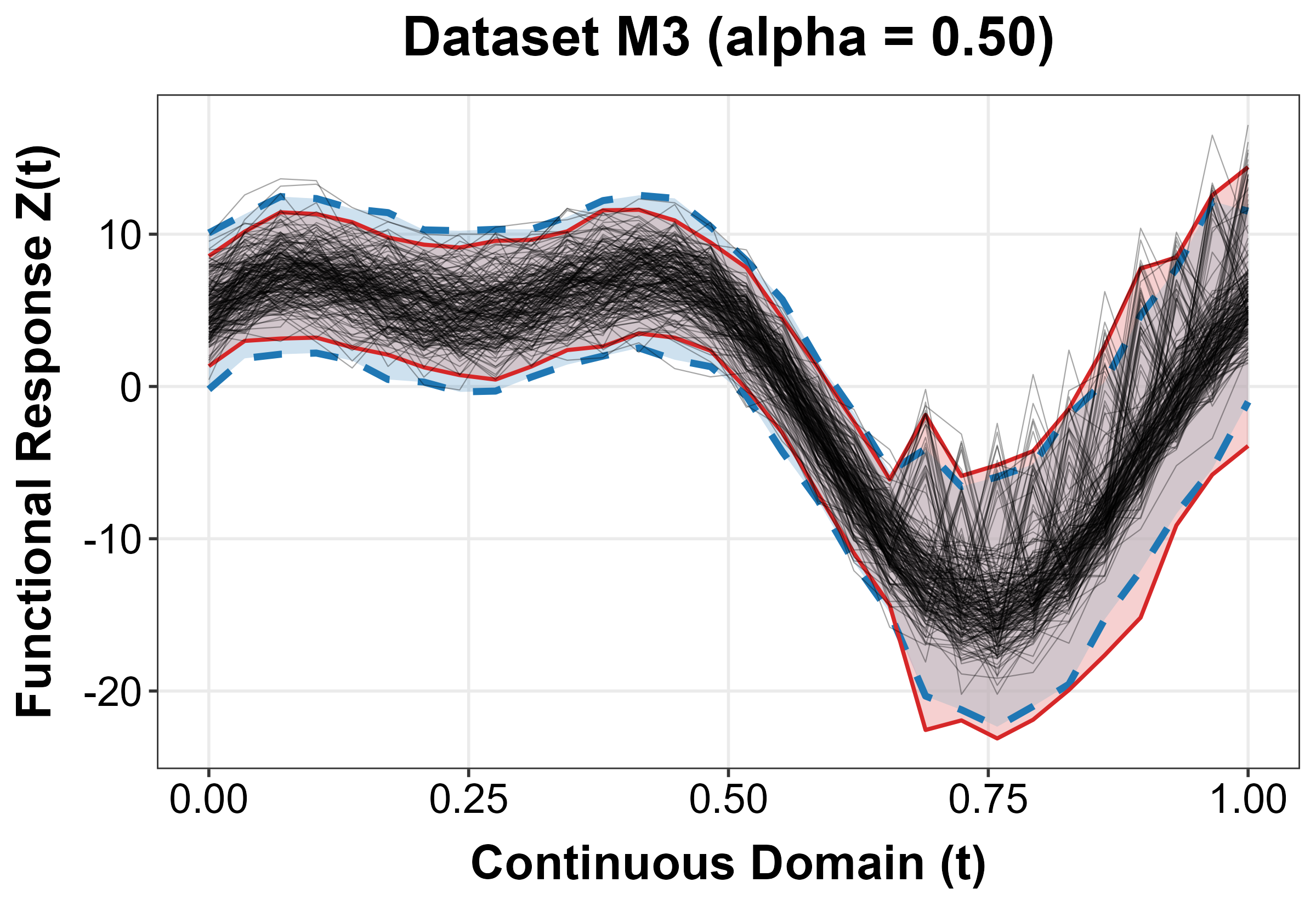}
        \caption{}
        \label{fig:M3_sub5}
    \end{subfigure}
    \caption{Diagnostic evaluations under Setting M3 with localized jumps for $t \ge 2/3$.}
    \label{fig:M3}
\end{figure}

\begin{table}[htbp]
\centering
\caption{Quantitative diagnostic metrics of conformal $p$-value distributions under Setting M3 across $200$ evaluation trajectories. Values report median, interquartile range (IQR), and mean $-\log(p)$ over test instances.}
\label{tab:M3}
\begin{tabular}{@{} l
                 S[table-format=1.3]
                 S[table-format=1.3]
                 S[table-format=1.3]
                 S[table-format=1.3]
                 S[table-format=1.3]
                 S[table-format=1.3] @{}}
\toprule
                        & \multicolumn{3}{l}{Baseline Setting} & \multicolumn{3}{l}{Point Anomaly Setting} \\ \midrule
Method                  & {Median} & {IQR} & {Mean $-\log(p)$} & {Median} & {IQR} & {Mean $-\log(p)$} \\ \midrule
Borda Count             & 0.465 & 0.456 & 0.938 & 0.410 & 0.453 & 1.028 \\
HRA-$L^{\infty}$         & 0.493 & 0.465 & 1.085 & \bfseries 0.179 & \bfseries 0.483 & \bfseries 2.145 \\
HRA-$L^{1}$             & 0.495 & 0.470 & 1.032 & 0.182 & 0.473 & 1.852 \\
Modulated $L^\infty$-norm & 0.488 & 0.468 & 1.132 & 0.259 & 0.479 & 1.896 \\
Plackett-Luce           & 0.468 & 0.379 & 0.953 & 0.468 & 0.420 & 1.023 \\
Schulze Method          & 0.463 & 0.464 & 0.938 & 0.433 & 0.459 & 1.028 \\
Spearman's Footrule     & 0.490 & 0.460 & 0.956 & 0.465 & 0.483 & 1.048 \\ \bottomrule
\end{tabular}
\end{table}

In Setting M3 (Table~\ref{tab:M3} and Figure~\ref{fig:M3}), where perturbations are concentrated in the final third ($t \ge 2/3$), \mbox{HRA-$L^{\infty}$} similarly delivers superior anomaly sensitivity, achieving a median $p$-value of $0.179$ and mean $-\log(p)$ of $2.145$ compared to $0.259$ and $1.896$ for the Modulated $L^{\infty}$-norm. The envelope visualizations (Figures~\ref{fig:M3_sub3}--\ref{fig:M3_sub5}) further highlight the structural limitations of the Modulated $L^{\infty}$-norm, which suffers from simultaneous over-inflation over the clean interval ($t < 2/3$) and suboptimal coverage fidelity over the contaminated regime. In contrast, \mbox{HRA-$L^\infty$} dynamically reconciles these disparate segments without inflating global margins, preserving narrower boundaries over the unperturbed domain while promptly adapting to localized perturbations in the terminal regime.

\subsection{Experiments on Real-World Satellite Data}
\label{simulation_satellite}
We extend empirical evaluations to multivariate data remote sensing data using the Statlog (Landsat Satellite) benchmark \citep{liu2008isolation,ting2009mass, rayana2016odds}, which contains 36 continuous spectral features. We sample $600$ nominal observations and $200$ anomalous instances. The nominal cohort is partitioned into three equal subsets of $200$ instances ($\mathcal{D}_{\text{train}}$, $\mathcal{D}_{\text{cali}}$, and nominal $\mathcal{D}_{\text{test}}$), with infinitesimal Gaussian noise added to break discrete ties.

We evaluate across two distinct setups: the pristine \textbf{Uncontaminated Dataset} and a synthetically perturbed \textbf{Contaminated Dataset}. In the contaminated regime, for each test instance, a feature coordinate $j$ is sampled uniformly at random from the first $9$ spectral bands and shifted by $3s_j$ from its nominal mean $\mu_j$, where $s_j$ is the empirical nominal standard deviation along coordinate $j$.

\begin{figure}[htbp]
    \centering
    \begin{subfigure}[t]{0.45\textwidth}
        \includegraphics[width=\textwidth]{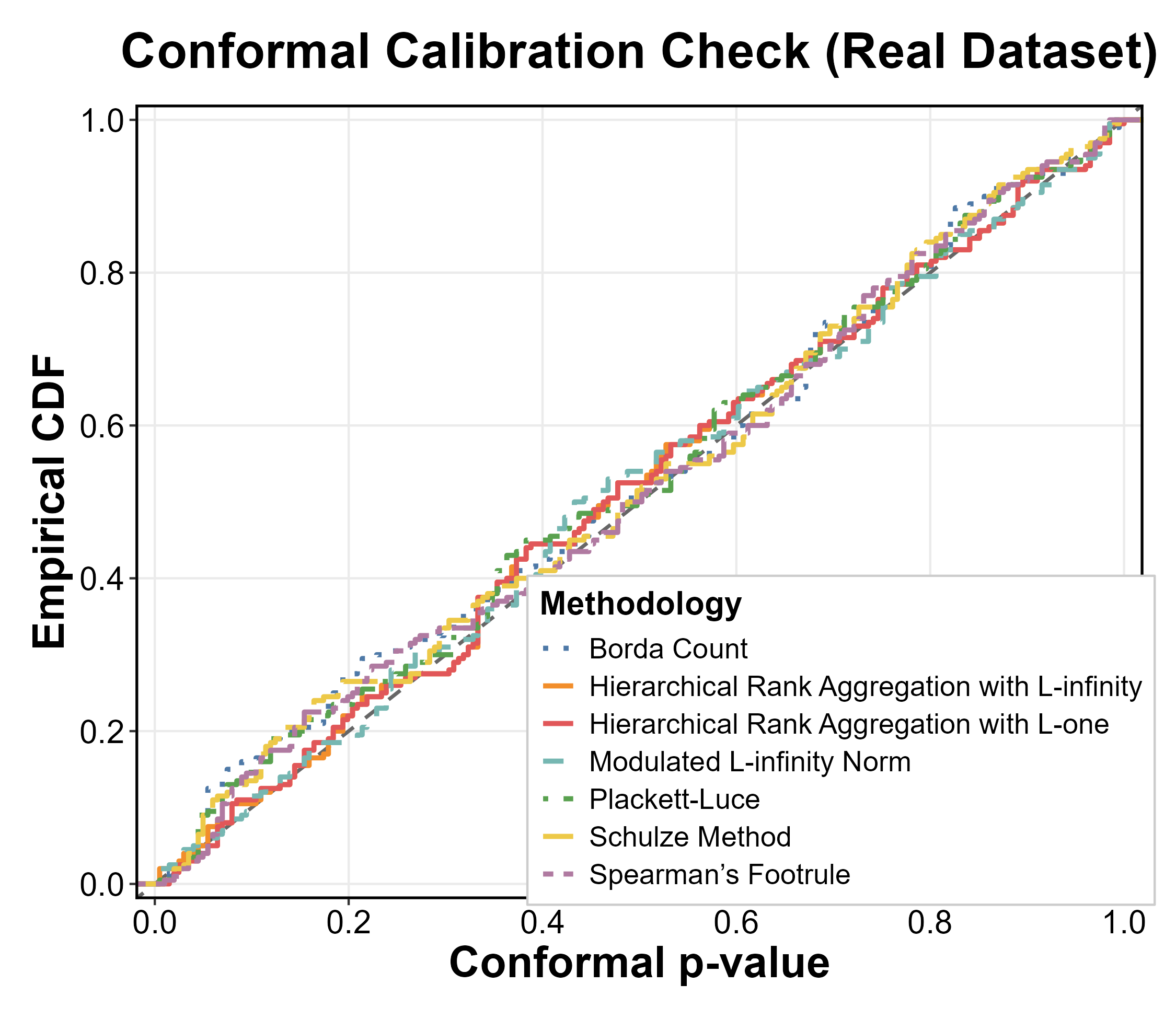}
        \caption{}
        \label{satellite_1_sub1}
    \end{subfigure}
    \hfill
    \begin{subfigure}[t]{0.45\textwidth}
        \includegraphics[width=\textwidth]{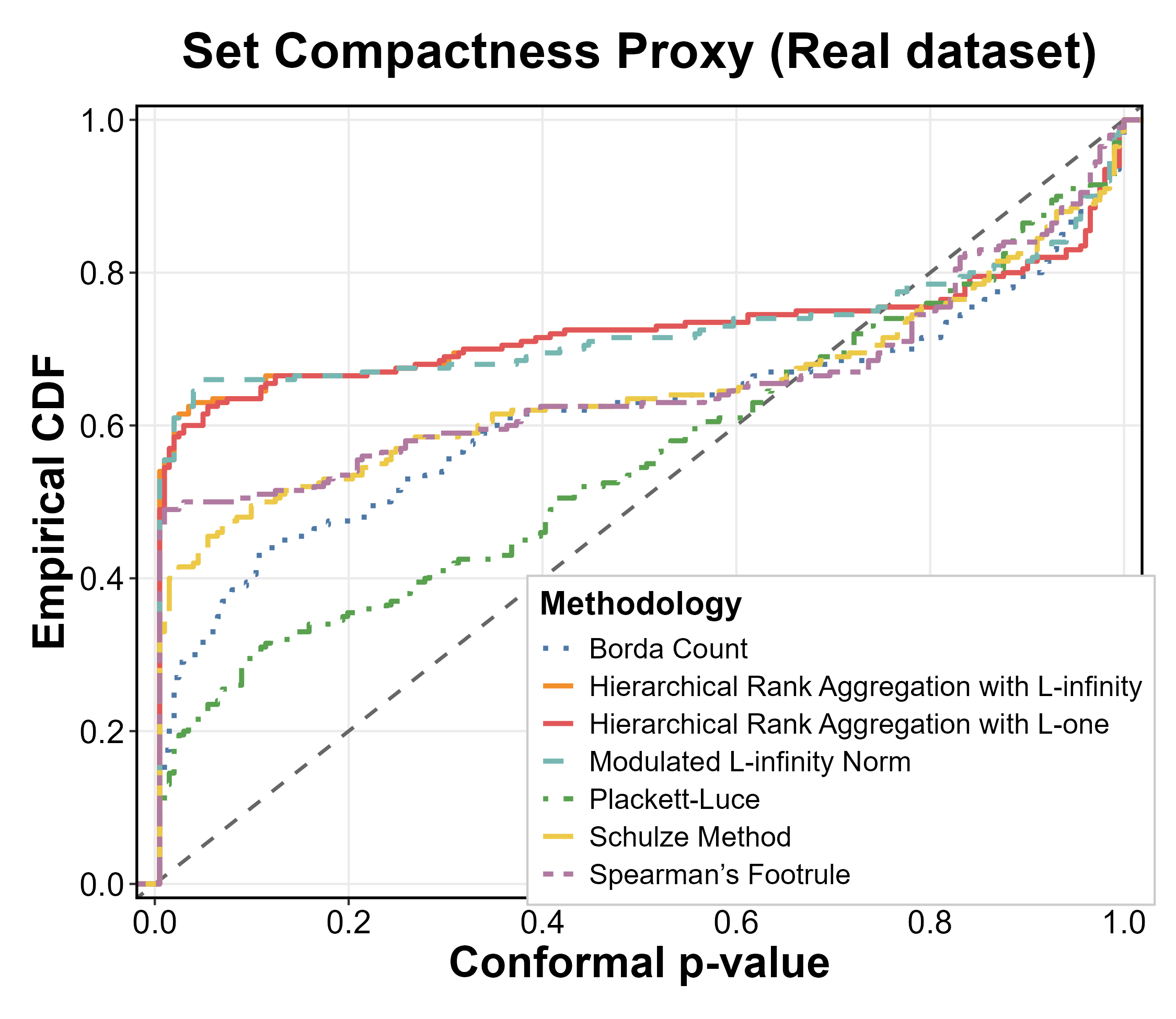}
        \caption{}
        \label{satellite_1_sub2}
    \end{subfigure}
    \caption{ECDFs of conformal $p$-values across competing paradigms on the uncontaminated satellite dataset. Dashed diagonals denote theoretical Uniform$[0,1]$ reference lines.}
    \label{ecdf_2_plots_satellite_1}
\end{figure}

\begin{table}[htbp]
\centering
\caption{Quantitative calibration and efficiency diagnostics on uncontaminated satellite data across 200 evaluation instances. Values report median, interquartile range (IQR), and mean $-\log(p)$ over test instances.}
\label{conformal_p_table_satellite_1}
\begin{tabular}{@{} l
                 S[table-format=1.3]
                 S[table-format=1.3]
                 S[table-format=1.3]
                 S[table-format=1.3]
                 S[table-format=1.3]
                 S[table-format=1.3] @{}}
\toprule
                        & \multicolumn{3}{l}{Baseline Setting} & \multicolumn{3}{l}{Point Anomaly Setting} \\ \midrule
Method                  & {Median} & {IQR} & {Mean $-\log(p)$} & {Median} & {IQR} & {Mean $-\log(p)$} \\ \midrule
Borda Count             & 0.560 & 0.509 & 0.933 & 0.201 & 0.755 & 2.238 \\
HRA-$L^{\infty}$         & 0.552 & 0.526 & 0.898 & \bfseries 0.010 & \bfseries 0.354 & 3.448 \\
HRA-$L^{1}$             & 0.552 & 0.531 & 0.871 & \bfseries 0.010 & \bfseries 0.354 & \bfseries 3.451 \\
Modulated $L^\infty$-norm & 0.498 & 0.519 & 0.901 & 0.010 & 0.409 & 3.474 \\
Plackett-Luce           & 0.510 & 0.449 & 0.951 & 0.396 & 0.736 & 1.867 \\
Schulze Method          & 0.567 & 0.511 & 0.928 & 0.194 & 0.751 & 2.580 \\
Spearman's Footrule     & 0.547 & 0.489 & 0.885 & 0.162 & 0.796 & 2.713 \\ \bottomrule
\end{tabular}
\end{table}

On the uncontaminated dataset (Figure~\ref{ecdf_2_plots_satellite_1} and Table~\ref{conformal_p_table_satellite_1}), all candidate frameworks maintain valid marginal coverage on nominal test instances. In the anomaly cohort, both HRA variants and the Modulated $L^\infty$-norm achieve near-instantaneous anomaly rejection, yielding median $p$-values of $0.010$ and mean $-\log(p)$ statistics exceeding $3.44$.

\begin{figure}[htbp]
    \centering
    \begin{subfigure}[t]{0.45\textwidth}
        \includegraphics[width=\textwidth]{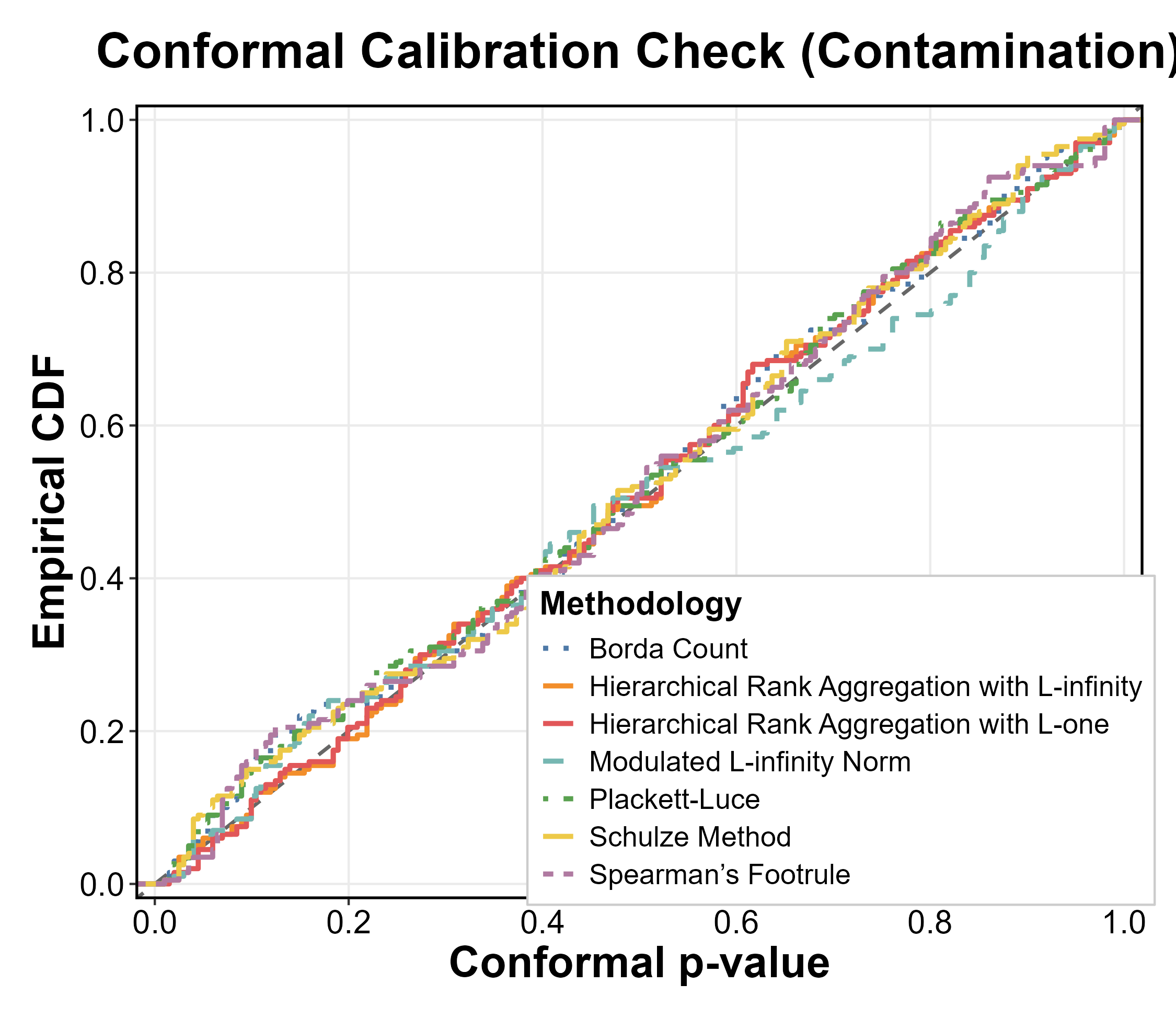}
        \caption{}
        \label{satellite_2_sub1}
    \end{subfigure}
    \hfill
    \begin{subfigure}[t]{0.45\textwidth}
        \includegraphics[width=\textwidth]{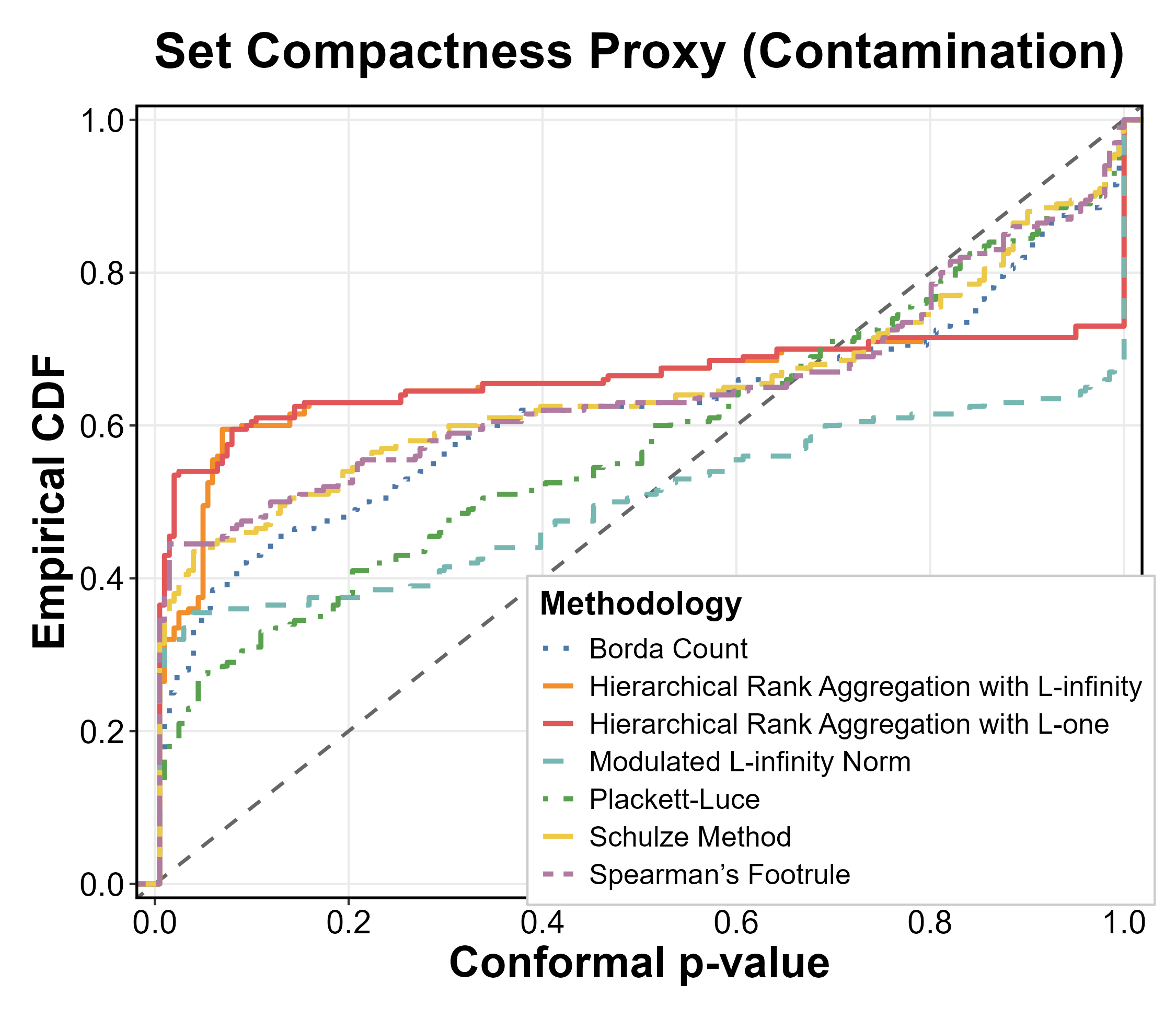}
        \caption{}
        \label{satellite_2_sub2}
    \end{subfigure}
    \caption{ECDFs of conformal $p$-values across competing paradigms on contaminated satellite data.}
    \label{ecdf_2_plots_satellite_2}
\end{figure}

\begin{table}[htbp]
\centering
\caption{Quantitative calibration and efficiency diagnostics on contaminated satellite data across 200 evaluation instances. Values report median, interquartile range (IQR), and mean $-\log(p)$ over test instances.}
\label{conformal_p_table_satellite_2}
\begin{tabular}{@{} l
                 S[table-format=1.3]
                 S[table-format=1.3]
                 S[table-format=1.3]
                 S[table-format=1.3]
                 S[table-format=1.3]
                 S[table-format=1.3] @{}}
\toprule
                        & \multicolumn{3}{l}{Baseline Setting} & \multicolumn{3}{l}{Point Anomaly Setting} \\ \midrule
Method                  & {Median} & {IQR} & {Mean $-\log(p)$} & {Median} & {IQR} & {Mean $-\log(p)$} \\ \midrule
Borda Count             & 0.547 & 0.507 & 0.947 & 0.168 & 0.724 & 2.324 \\
HRA-$L^{\infty}$         & 0.522 & 0.484 & 0.923 & 0.050 & 0.726 & 2.943 \\
HRA-$L^{1}$             & 0.522 & 0.484 & 0.893 & \bfseries 0.005 & \bfseries 0.726 & \bfseries 3.382 \\
Modulated $L^\infty$-norm & 0.517 & 0.598 & 0.974 & 0.396 & 0.995 & 2.344 \\
Plackett-Luce           & 0.535 & 0.473 & 0.957 & 0.313 & 0.703 & 1.909 \\
Schulze Method          & 0.550 & 0.516 & 0.943 & 0.134 & 0.703 & 2.762 \\
Spearman's Footrule     & 0.532 & 0.486 & 0.903 & 0.169 & 0.774 & 2.746 \\ \bottomrule
\end{tabular}
\end{table}

Under the contaminated regime (Figure~\ref{ecdf_2_plots_satellite_2} and Table~\ref{conformal_p_table_satellite_2}), all methods preserve valid coverage on nominal instances. However, under spectral anomalies, the Modulated $L^\infty$ Norm experiences reduced sensitivity, with its median anomaly $p$-value increasing to $0.396$ due to coordinate distortions. In contrast, HRA-$L^1$ and HRA-$L^\infty$ maintain robust detection power, achieving median $p$-values of $0.005$ and $0.050$, respectively, demonstrating superior resilience against localized corruptions in multivariate data from the real-world.

\section{Conclusion}
\label{conclusion}

In this paper, we introduced Hierarchical Rank Aggregation (HRA), a rank-based framework for multivariate conformal prediction. By directly evaluating permutation-equivariant ranking operators across sequential coordinate tiers, HRA circumvents the geometric distortions of scalar nonconformity scores. We proved that HRA satisfies envelope fidelity and local ordinal stability, ensuring that the resulting conformal prediction regions decouple into coordinate-wise hyper-rectangles with exact finite-sample coverage. Numerical experiments across synthetic vectors, functional trajectories, and satellite remote sensing data confirm that HRA constructs compact, boundary-adaptive prediction sets without over-expanding into low-density regions.

Looking ahead, this framework presents several promising avenues for future research in two key directions. 
First, within conformal prediction, our rank-based mechanism can be extended to modern generative models (such as diffusion processes and large language models), where rank consensus across sample trajectories or feature embeddings enables valid uncertainty quantification for high-dimensional multimodal outputs. 
Second, the properties of HRA—namely its tie-free total ordering and envelope fidelity—naturally motivate new definitions of the depth of multivariate and functional statistical data. These depth measures can facilitate exploratory data analysis, including the construction of functional boxplots, multivariate bagplots, and robust outlier detection methods.

\section*{SUPPLEMENTARY MATERIAL}
\addcontentsline{toc}{section}{Supplementary Material}
\begin{description}
    \item[Supplementary Materials:] Contains an illustrative Olympic case study (Section~\ref{app1}) and technical proofs for Theorems~\ref{envelope_fidelity}--\ref{conformal_set} and Proposition~\ref{prop:subspace_inheritance} (Section~\ref{proofs}) (.pdf file).
    \item[Replication Code:] R code reproducing all simulation benchmarks, functional data evaluations, and real-world satellite analyses (.zip archive).
\end{description}

\section*{AUTHOR DECLARATIONS}

\subsection*{Conflict of Interest}
The authors declare no competing interests.

\subsection*{Ethics Approval}
Ethics approval was not required as this study relies solely on methodological derivations, simulations, and benchmark datasets.

\subsection*{Generative AI Statement}
During the preparation of this work, the authors used Google Gemini 3.1 Flash-lite for language polishing, code improvement, and proofreading. The authors reviewed and edited all content and take full responsibility for the manuscript.

\section*{DATA AND CODE AVAILABILITY}
The satellite benchmark data and complete R replication code supporting this study are provided as supplementary material for review and will be made publicly available in a permanent repository upon acceptance.

\begin{spacing}{1.5}   
\bibliography{bibliography.bib}
\end{spacing}

\clearpage

\cleardoublepage

\setcounter{section}{0}
\setcounter{equation}{0}
\setcounter{figure}{0}
\setcounter{table}{0}
\setcounter{theorem}{0}
\setcounter{page}{1} 

\renewcommand{\thesection}{S\arabic{section}}
\renewcommand{\theequation}{S\arabic{equation}}
\renewcommand{\thefigure}{S\arabic{figure}}
\renewcommand{\thetable}{S\arabic{table}}
\renewcommand{\thetheorem}{S\arabic{theorem}}
\renewcommand{\thelemma}{S\arabic{lemma}}
\renewcommand{\thepage}{S\arabic{page}}

\begin{center}

{\large\bf SUPPLEMENTARY MATERIAL of Hierarchical Rank Aggregation: A Unified
Framework for Conformal Prediction}

\end{center}

\begin{abstract}
    This supplement has two parts. Section S1 introduces multivariate entity evaluation through an Olympic case study, where four nations are ranked across four disciplines. We compare score-based scalarization (Modulated L-$\infty$ Norm, Borda Count, Plackett-Luce), rank-based aggregation (Spearman's Footrule, Schulze Method), and our Hierarchical Rank Aggregation (HRA). The comparison shows that scalarization either rewards extreme specialization or yields unresolvable ties, while classical rank aggregation violates the Independence of Irrelevant Alternatives. HRA avoids both defects through tier-wise lexicographic filtering. Section S2 provides complete proofs of all theoretical results in the main text, including envelope fidelity, local ordinal stability, and the hyper-rectangular geometry of the conformal prediction sets.

\end{abstract}

\section{A General Introduction to Score-Based and Rank-Based Frameworks and Initial Comparative Analyses}
\label{app1}

The Olympic Games provide an intuitive real-world illustration of the foundational challenges encountered in multivariate entity evaluation. To assess the overall athletic performance of participating nations, one must evaluate achievements across a diverse spectrum of sporting disciplines, each representing a distinct coordinate in a multivariate observation vector. In such multi-attribute settings, deriving a unified global consensus ranking requires reconciling conflicting dimensional outcomes across heterogeneous physical scales.

However, constructing an objective, linear hierarchy directly from multivariate data is inherently constrained by dimensional trade-offs and non-transitivity. It is exceptionally rare for an entity to exhibit absolute dominance across all coordinates; localized superiority in one domain is routinely accompanied by deficits in others. When synthesizing these multidimensional measurements, coordinate-wise strict orderings frequently induce cyclic preference structures that defy standard transitive aggregation. 

To ground the comparative paradigms investigated in this supplementary section, Table~\ref{olympic_games} provides a representative performance matrix comprising four hypothetical nations evaluated across four distinct Olympic disciplines: weightlifting (mass in kilograms), long jump (distance in meters), the 100m dash (completion time in seconds, where lower values are superior), and gymnastics (judge-assigned scores).

\begin{table}[htbp]
\centering
\caption{Performance Matrix of Four Nations Across Representative Olympic Disciplines}
\label{olympic_games}
\begin{tabular}{lcccc}
\toprule
\textbf{Nation} & \textbf{Weightlifting} & \textbf{Long Jump} & \textbf{100m Dash} & \textbf{Gymnastics} \\
& (kg $\uparrow$) & (m $\uparrow$) & (s $\downarrow$) & (pts $\uparrow$) \\
\midrule
Nation A & 300 & 7.9 & 9.9  & 15.5 \\
Nation B & 290 & 8.0 & 10.3 & 16.0 \\
Nation C & 310 & 8.2 & 10.1 & 14.8 \\
Nation D & 340 & 7.5 & 10.5 & 14.9 \\
\bottomrule
\addlinespace
\multicolumn{5}{l}{\footnotesize \textit{Note:} $\uparrow$ indicates higher values are superior; $\downarrow$ indicates lower values are superior.}
\end{tabular}
\end{table}

The dataset in Table~\ref{olympic_games} encapsulates the core dilemmas of multi-attribute sorting: the presence of majority-rule cycles among broadly balanced contenders alongside extreme, single-attribute specialists. These structural disparities demonstrate that a global consensus hierarchy is not an intrinsic property of raw multivariate coordinates, but rather an artifact of the mathematical aggregation rule deployed. 

To systematically evaluate how different methodologies resolve these dimensional tensions, the remainder of this section is organized as follows: Subsection~\ref{app:scoring} catalogs four standard score-based scalarization paradigms; Subsection~\ref{app:ranking} presents two classical rank-based distance-minimization and graph-theoretic formulations; and Subsection~\ref{app:HRA} demonstrates our proposed Hierarchical Rank Aggregation framework, concluding with a comparative analysis of the resulting hierarchies across all candidate methods.

\subsection{Trajectory I: Score-Based Methods}
\label{app:scoring}
The first major trajectory in multivariate evaluation is based on the construction of mathematical functions or statistical models to compute a latent sport strength score for each nation. By mapping the multidimensional vector of results onto a one-dimensional real line, these paradigms effectively reduce complex and conflicting disciplinary outcomes into a single comparable magnitude. This process of scalarization ensures that a total order can always be established since the final ranking is simply determined by the numerical order of the assigned scores.

The foundational logic of these methodologies is rooted in the assumption that diverse performance metrics can be reconciled through a consistent functional mapping. Whether through algebraic aggregation, variance-based projection, or probabilistic estimation, these approaches transform the outcomes of individual sporting events into absolute scores. By assigning specific weights to each project or employing other reductive transformations, they resolve the inherent ambiguity of multi-dimensional comparisons by imposing a fixed evaluative structure on the competitive space. Consequently, the resulting national ranking is not derived directly from raw ordinal relationships between teams, but is instead a reflection of the numerical values synthesized by the chosen model.

One prominent manifestation of this scoring logic is the \textbf{Modulated $L^{\infty}$ Norm}, which evaluates the standing of a nation based on its maximum specialization. This methodology directly addresses the multivariate heterogeneity of Olympic data, where disciplines operate on incompatible scales and directions—ranging from high-scoring ball games to time-sensitive track events (where lower values are superior) and judge-assigned gymnastics points. To reconcile these discrepancies, the paradigm first applies a standardization transformation to map the raw results $\mathbf{Z}_{i} \in \mathbb{R}^{d}$ to a consistent scale $\mathbf{X}_{i} \in \mathbb{R}^{d}$. Formally, each component $X_{i,j}$ is defined as:
$$X_{i,j} = \phi_{j} \cdot \frac{z_{i,j} - \mu_{j}}{\sigma_{j}},$$
where $\mu_{j}$ and $\sigma_{j}$ denote the location and scale parameters (typically empirical mean and standard deviation) of the $j$-th discipline, and $\phi_{j} \in \{1, -1\}$ is a directionality constant assigned to ensure that higher values consistently represent superior performance across all dimensions.

The latent sporting strength, denoted by score $\mathcal{A}(\mathbf{Z}_{i})$, is subsequently defined by the maximum component of the standardized observation vector—a formulation functionally equivalent to the norm $L^{\infty}$ in the context of positive-oriented performance.
$$\mathcal{A}(\mathbf{Z}_{i}) = \max_{1 \le j \le d} \left( \phi_{j} \cdot \frac{z_{i,j} - \mu_{j}}{\sigma_{j}} \right).$$

By focusing on extremal excellence, this approach collapses the competitive field into a singular hierarchy determined by each nation's strongest individual event, effectively resolving cyclic conflicts through a definitive scalar proxy of comprehensive ability.

The practical implications of this logic are illustrated by the performance matrix in Table~\ref{olympic_games}. When applying the modulation of the standard Z-score modulation—calculating deviation from the mean divided by the standard deviation for each discipline (with Dash scores of 100 meters negated to reflect the correct performance polarity)—$L^\infty$ scores reveal a distinct bias toward extremal specialization. Specifically, standardized scores produce a hierarchy in which Nation D's dominance in weightlifting ($z = 1.39$) surpasses the peak of Nation B in gymnastics ($z = 1.25$), Nation A's best effort in the 100m dash ($z = 1.16$), and Nation C's strongest performance in the long jump ($z = 1.02$).

Consequently, despite Nation D's substandard performance in the remaining three dimensions, its outlier status in a single category allows it to climb to the top of the global hierarchy. This outcome underscores the primary critique of $L^\infty$-based scalarization: it tends to reward "black swan" excellence while marginalizing consistent, versatile proficiency demonstrated by nations such as A and B. By reducing multifaceted competitive profiles to their maximum standardized component, this trajectory resolves dimensional ambiguity at the significant cost of ignoring the broader distribution of a nation's athletic capabilities.

Beyond methodologies rooted in cardinal metrics, the scoring trajectory also encompasses approaches that derive scalar values from ordinal rankings. This shift is motivated by the inherent sensitivity of absolute scores to numerical outliers and the arbitrary nature of normalization parameters. By utilizing a nation's relative position within each discipline rather than its raw performance, these methods provide an evaluative framework invariant to scaling or variance of individual dimensions.

A foundational technique in this category is \textbf{Borda Count}, a positional scoring system that translates categorical ranks into additive points. In an evaluation involving $n$ nations, the Borda method assigns $n-r_{i,j}$ points to nation $i$ based on its rank $r_{i,j}$ in the event $j$. Under this regime, a first-place finish ($r_{i,j}=1$) yields $n-1$ points, while the last-place nation receives zero. The total latent strength of a nation, denoted by the Borda score $\mathcal{A}(\mathbf{Z}_{i}; \{\mathbf{Z}_{j}\}_{1 \le j \le n})$, is defined as the sum of positional points in all $d$ disciplines:
$$\mathcal{A}(\mathbf{Z}_{i}; \{\mathbf{Z}_{j}\}_{1 \le j \le n}) = \sum_{j=1}^{d} (n - r_{i,j}),$$
where $r_{i,j}$ explicitly denotes the rank of nation $i$ within set $\{\mathbf{Z}_{j}\}$ for the $j$-th discipline.

Although Borda Count still culminates in a scalar score, its reliance on stable positional increments effectively neutralizes the extremal advantage observed in metrics based on $L^{\infty}$. This effect is clearly demonstrated by applying the Borda rule to the data in Table~\ref{olympic_games}. Although Nation D achieves a dominant weightlifting score, it receives only the fixed maximum of 3 points ($n-1$) for the first-place single. In contrast, Nation D's substandard performance in the remaining disciplines—occupying the lowest rank ($r_{i,j}=4$) in both long jump and 100 m dash, and a third-place finish in gymnastics—results in an aggregate score of $3+0+0+1=4$. In stark contrast, Nation A's versatile performance earns $1+1+3+2=7$ points, reflecting its consistent presence in upper echelons. Borda scores show the hierarchy: Nation A (7) $\sim_{\mathcal{R}}$ Nation C (7) $\succ_{\mathcal{R}}$ Nation B (6) $\succ_{\mathcal{R}}$ Nation D (4). By anchoring scoring mechanisms in ordinal inputs, Borda count ensures that final hierarchies are governed by broad competitiveness rather than numerical volatility.

However, this specific case highlights a characteristic limitation of Borda Count: high frequency of ties. Identical scores for Nation A (7) and Nation C (7) illustrate that discrete positional scoring often fails to distinguish between nations with different but comparable performance profiles. This lack of resolution motivates transitions to probabilistic choice frameworks.

The \textbf{Plackett-Luce Model} is a generalization of the Bradley-Terry model for multiple competitors, offering a principled statistical framework for modeling ranking outcome probabilities. In this paradigm, each nation $i$ is characterized by a latent, non-negative strength parameter $\gamma_{i} > 0$, representing the underlying competitive power.

The core intuition of the Plackett-Luce model is that the probability of a specific ranking sequence is determined by the relative strengths of the remaining competitors in each selection stage. Formally, given $n$ nations with strength parameters $\boldsymbol{\gamma} = \{\gamma_{1}, \dots, \gamma_{n}\}$, the probability that nation $i_{1}$ takes the first place, nation $i_{2}$ takes the second, etc., in event $j$ is defined as the product of successive choice probabilities:
$$P(r_{\cdot, j} = (i_{1}, i_{2}, \dots, i_{n}) \mid \boldsymbol{\gamma}) = \prod_{k=1}^{n-1} \frac{\gamma_{i_{k}}}{\sum_{m=k}^{n} \gamma_{i_{m}}}.$$

In the Olympic context, each discipline is viewed as an independent trial in which nations are selected for positions based on latent strengths. Applying maximum likelihood estimation (MLE) in all $d$ events aggregates ordinal information into optimized strength scores $\mathcal{A}(\mathbf{Z}_{i}; \{\mathbf{Z}_{j}\}_{1 \le j \le n}) = \ln \hat{\gamma}_{i}$.

Unlike additive heuristics, the Plackett-Luce model distinguishes performance quality by interpreting rankings as probabilistic outcomes: defeating high-strength competitors yields stronger statistical signals than surpassing weaker ones. Taking Nation A as the baseline ($\ln \hat{\gamma}_A = 0$) for Table~\ref{olympic_games}, the model yields optimized relative log-strengths: Nation A (0) $> \text{Nation C } (-0.155) > \text{Nation B } (-0.325) > \text{Nation D } (-0.875)$. This framework successfully breaks the Borda tie between Nations A and C, providing a definitive hierarchy that accounts for relative placement and statistical significance.

\subsection{Trajectory II: Rank-Based Paradigms}
\label{app:ranking}
In contrast to scoring methodologies, the second major trajectory approaches multivariate evaluation by bypassing intermediate scalar computations altogether. Although some scoring methods accept ordinal input, they ultimately translate positions into artificial points or latent scores. Rank-based paradigms establish national hierarchies by directly aggregating individual event results via formal combination rules.

These methodologies apply explicit relational rules to manage competitive structures. Instead of reconciling conflicting results through weights or numerical scalarizations, these approaches analyze pairwise dominance or collective displacements within the permutation space.

A classical approach within this paradigm is \textbf{Spearman's Footrule}, which defines optimal consensus rankings by minimizing aggregate absolute deviations between global orders and constituent event ranks. For each nation $i$, the profile is characterized by the rank vector $\mathbf{N}_{i} = (r_{i,1}, \dots, r_{i,d})$. The consensus ranking $\mathcal{R}(\{\mathbf{Z}_{i}\}_{i=1}^{n}) = \delta^{*}$ is the permutation minimizing aggregate rank discrepancies $L^{1}$:
$$\delta^{*} = \arg\min_{\Pi \in \mathcal{P}_{n}} \sum_{j=1}^{d} \sum_{i=1}^{n} \left| \Pi(i) - r_{i,j} \right|,$$
where $\mathcal{P}_{n}$ denotes the set of all $n!$ permutations, and $\Pi(i)$ represents candidate consensus ranks. By focusing on absolute distances, this methodology functions as a robust median in permutation space.

Applying Spearman's Footrule consensus to baseline data in Table~\ref{olympic_games} yields the hierarchy: Nation B $\succ_{\mathcal{R}}$ Nation C $\succ_{\mathcal{R}}$ Nation A $\succ_{\mathcal{R}}$ Nation D. However, a critical phenomenon emerges under data perturbation: changing Nation D's weightlifting performance from top to bottom limits reconfigures global consensus to Nation C $\succ_{\mathcal{R}}$ Nation A $\succ_{\mathcal{R}}$ Nation B $\succ_{\mathcal{R}}$ Nation D. While Nation D remains at the bottom, its localized shift triggers rank reversals among the top three nations.

This instability manifests Arrow's Impossibility Theorem—specifically the violation of Independence of Irrelevant Alternatives (IIA). Sensitivity to single-sample perturbations complicates direct application within conformal prediction, where mathematical stability under sample augmentation is required to maintain explicit prediction set geometries.

Finally, the \textbf{Schulze Method} is an advanced rank aggregation framework that strategically relaxes IIA to satisfy non-dictatorship and Pareto optimality. Leaving the positional centroids, this paradigm evaluates pairwise support $d(i, j)$, defined as the number of disciplines in which nation $i$ strictly outperforms nation $j$.

To resolve non-transitive cycles (e.g., $A \succ B, B \succ C, C \succ A$), the Schulze Method employs a widest-path algorithm. For any path connecting nation $i$ to nation $j$, path strength is defined by its bottleneck—the minimum pairwise support along the chain. Let $P(i, j)$ denote maximal path strength across all directed sequences $\mathcal{L}_{i \to j}$:
$$P(i, j) = \max_{L \in \mathcal{L}_{i \to j}} \left\{ \min_{(u, v) \in L} d(u, v) \right\}.$$

Global consensus is uniquely determined by maximized path strengths: nation $i$ strictly precedes nation $j$ if and only if $P(i, j) > P(j, i)$. Transitivity of this relation guarantees a coherent global hierarchy. Applying this framework to Table~\ref{olympic_games} yields path-strength matrix $P$:

\begin{table}[htbp]
\centering
\caption{Maximal Path-Strength Matrix $P$}
\label{p_matrix}
\begin{tabular}{lcccc}
\toprule
\textbf{Nation} & Nation A & Nation B & Nation C & Nation D \\
\midrule
Nation A & 0 & 0 & 0 & 2 \\
Nation B & 0 & 0 & 0 & 2 \\
Nation C & 0 & 2 & 0 & 2 \\
Nation D & 0 & 0 & 0 & 0 \\
\bottomrule
\end{tabular}
\end{table}

The resulting hierarchy resolves into Nation C $\succ_{\mathcal{R}}$ Nation A $\sim_{\mathcal{R}}$ Nation B $\succ_{\mathcal{R}}$ Nation D. While Spearman's Footrule and Schulze methods capture global topological structure, their violation of IIA and $\mathcal{O}(n^3)$ computational complexity render them intractable for constructing explicit conformal prediction sets, motivating the development of Hierarchical Rank Aggregation.
\subsection{Trajectory III: Hierarchical Rank Aggregation and Comparative Analyses}
\label{app:HRA}

To ground the theoretical properties of our proposed Hierarchical Rank Aggregation framework within the Olympic case study, we apply its sequential lexicographical logic to the performance matrix in Table~\ref{olympic_games}. 

Under the cardinality counting setup $\Phi_{r}(\mathbf{Z}_{i}) = \sum_{j : r_{i,j} = r} 1$—which formalizes the classical medal table hierarchy—the four nations are resolved through a three-stage filtering progression:
\begin{enumerate}
    \item \textbf{Tier 1 Evaluation ($\Phi_1$):} Because each of the four nations finishes first in exactly one discipline, the primary score yields a four-way tie:
    \begin{equation*}
        \Phi_{1}(\mathbf{Z}_{A}) = \Phi_{1}(\mathbf{Z}_{B}) = \Phi_{1}(\mathbf{Z}_{C}) = \Phi_{1}(\mathbf{Z}_{D}) = 1.
    \end{equation*}
    Note that because the coordinate active sets $\{j : r_{i,j} = 1\}$ are singletons, the continuous formulations (HRA-$L^\infty$ and HRA-$L^1$) and discrete cardinality counting operate identically at this tier.
    \item \textbf{Tier 2 Evaluation ($\Phi_2$):} To resolve the initial four-way deadlock, the framework evaluates performance at rank $r=2$. Nation~C secures two runner-up finishes ($\Phi_{2}(\mathbf{Z}_{C}) = 2$), Nation~A and Nation~B obtain one each ($\Phi_{2}(\mathbf{Z}_{A}) = \Phi_{2}(\mathbf{Z}_{B}) = 1$), and Nation~D records zero ($\Phi_{2}(\mathbf{Z}_{D}) = 0$). Consequently, Tier~2 definitively awards the top position to Nation~C, relegates Nation~D to the bottom echelon, and isolates the remaining tie between Nations~A and B.
    \item \textbf{Tier 3 Evaluation ($\Phi_3$):} The tie between Nations~A and B is resolved at the third rank level, where Nation~A attains two third-place finishes ($\Phi_{3}(\mathbf{Z}_{A}) = 2$) compared to one for Nation~B ($\Phi_{3}(\mathbf{Z}_{B}) = 1$). 
\end{enumerate}
This sequential filtering deterministically induces the strict global consensus hierarchy:
\begin{equation}
\text{Nation C} \succ_{\mathcal{R}} \text{Nation A} \succ_{\mathcal{R}} \text{Nation B} \succ_{\mathcal{R}} \text{Nation D}.\nonumber
\end{equation}

Table~\ref{compair} summarizes the consensus rankings produced across all candidate scoring, ranking, and hierarchical paradigms using the baseline performance data from Table~\ref{olympic_games}.

\begin{table}[htbp]
\centering
\caption{Consensus Ranking Outcomes Across Competing Paradigms}
\label{compair}
\begin{tabular}{ll}
\toprule
\textbf{Method} & \textbf{Rank Hierarchy} \\
\midrule
Borda Count & $A \sim_{\mathcal{R}} C \succ_{\mathcal{R}} B \succ_{\mathcal{R}} D$ \\
Modulated $L^\infty$ Norm & $D \succ_{\mathcal{R}} B \succ_{\mathcal{R}} A \succ_{\mathcal{R}} C$ \\ 
Plackett-Luce & $A \succ_{\mathcal{R}} C \succ_{\mathcal{R}} B \succ_{\mathcal{R}} D$ \\
Schulze Method & $C \succ_{\mathcal{R}} A \sim_{\mathcal{R}} B \succ_{\mathcal{R}} D$ \\
Spearman's Footrule & $B \succ_{\mathcal{R}} C \succ_{\mathcal{R}} A \succ_{\mathcal{R}} D$ \\
Spearman's Footrule (with $D$'s score shift) & $C \succ_{\mathcal{R}} A \succ_{\mathcal{R}} B \succ_{\mathcal{R}} D$ \\
Hierarchical Rank Aggregation & $C \succ_{\mathcal{R}} A \succ_{\mathcal{R}} B \succ_{\mathcal{R}} D$ \\
\bottomrule
\end{tabular}
\end{table}

The comparative outcomes in Table~\ref{compair} reveal sharp methodological divergences:
\begin{itemize}
    \item \textbf{Geometric Sensitivity vs. Consensus:} With the exception of the Modulated $L^\infty$ Norm—which prioritizes extreme single-coordinate outliers and ranks the specialist Nation~D first—all frameworks consistently place Nation~D at the bottom of the athletic consensus. 
    \item \textbf{Unresolved Equivalence Classes:} Standard positional scoring (Borda Count) and Condorcet graph methods (Schulze Method) fail to produce a fully strict ordering, resulting in unresolvable ties ($A \sim_{\mathcal{R}} C$ and $A \sim_{\mathcal{R}} B$, respectively).
    \item \textbf{IIA Violations and Volatility:} Under Spearman's Footrule, perturbing the performance of the bottom-ranked Nation~D fundamentally alters the relative ordering among the top three contenders (shifting $B \succ_{\mathcal{R}} C \succ_{\mathcal{R}} A$ to $C \succ_{\mathcal{R}} A \succ_{\mathcal{R}} B$), despite their mutual performances remaining strictly unchanged. 
\end{itemize}

This sensitivity highlights the fundamental social-choice vulnerability formalized by Arrow's Impossibility Theorem: classical consensus rules fail to respect the Independence of Irrelevant Alternatives (IIA). By insulating superior tiers from lower-echelon perturbations, Hierarchical Rank Aggregation eliminates rank-reversal paradoxes and ensures a strict, structurally stable consensus hierarchy.

\section{Proofs of Theoretical Results}
\label{proofs}

\subsection{Proof of Theorem \ref{envelope_fidelity} }
\begin{proof}
We proceed by contradiction. Assume there exists some rank position $i \in \{1, \dots, n-1\}$ such that for all coordinate axes $j \in \{1, \dots, d\}$, the condition fails; that is, $r_{\Pi(i), j} \ge \min_{i+1 \le t \le n} \{ r_{\Pi(t), j} \}$.

Without loss of generality, assume that coordinate $j=1$ achieves the minimum localized rank index for entity $\Pi(i)$ among all dimensions, so $r_{\Pi(i), 1} \le r_{\Pi(i), j}$ for all $j \in \{1, \dots, d\}$. Under our assumption, there must exist some subordinate entity index $t \in \{i+1, \dots, n\}$ such that $r_{\Pi(t), 1} < r_{\Pi(i), 1}$.

Evaluating the generalized rank score functions at level $r = r_{\Pi(t), 1}$, entity $\mathbf{Z}_{\Pi(t)}$ achieves localized coordinate rank $r_{\Pi(t), 1}$, implying $\Phi_{r_{\Pi(t), 1}}(\mathbf{Z}_{\Pi(t)}) > 0$. Meanwhile, because $r_{\Pi(i), 1} > r_{\Pi(t), 1}$, entity $\mathbf{Z}_{\Pi(i)}$ has no coordinate entries with rank $r \le r_{\Pi(t), 1}$, yielding $\Phi_{r}(\mathbf{Z}_{\Pi(i)}) = 0$ for all $r \le r_{\Pi(t), 1}$.

By the lexicographical aggregation rule \eqref{eq:lexicographical_rule}, $\Phi_{r_{\Pi(t), 1}}(\mathbf{Z}_{\Pi(t)}) > \Phi_{r_{\Pi(t), 1}}(\mathbf{Z}_{\Pi(i)})$ with zero discrepancies at all preceding tiers $r < r_{\Pi(t), 1}$. This implies that $\mathbf{Z}_{\Pi(t)} \succ_{\mathcal{R}} \mathbf{Z}_{\Pi(i)}$, which contradicts the premise that $i < t$ in consensus ordering $\Pi$. 

Thus, there must exist at least one coordinate axis $j \in \{1, \dots, d\}$ such that $r_{\Pi(i), j} < \min_{i+1 \le t \le n} \{ r_{\Pi(t), j} \}$, establishing envelope fidelity.
\end{proof}

\subsection{Proof of Proposition \ref{prop:subspace_inheritance}}
\begin{proof}
Let $\mathbf{r}^{(S)}_{\cdot, j}$ denote the rank vector within subspace $j$ that satisfies envelope fidelity over constituent coordinates $k \in \mathcal{S}_j$. When Hierarchical Rank Aggregation consolidates sub-ranks into global consensus $\mathcal{R}$, Theorem~\ref{envelope_fidelity} guarantees that for position $\Pi(i)$, there exists a subspace index $j$ such that entity $\Pi(i)$ strictly dominates all subordinate entities $t > i$ in subspace rank $\mathbf{r}^{(S)}_{\cdot, j}$. Because sub-rank $\mathbf{r}^{(S)}_{\cdot, j}$ itself satisfies envelope fidelity within subspace $j$, dominating the subordinate ensemble in sub-rank $\mathbf{r}^{(S)}_{\cdot, j}$ implies the existence of at least one primitive coordinate $k \in \mathcal{S}_j$ where $r_{\Pi(i), k} < \min_{i+1 \le t \le n} \{ r_{\Pi(t), k} \}$. Unfolding across coordinates completes the proof.
\end{proof}

\subsection{Proof of Theorem \ref{local_stability}}
\begin{proof}
Let $\mathbf{N}'_{i} = (r'_{i,1}, \dots, r'_{i,d})$ denote rank vectors evaluated in the augmented ensemble $\mathcal{Z} \cup \{\mathbf{Z}_{n+1}\}$, with $\Phi'_{r}$ representing the corresponding score functions. Inserting a new observation $\mathbf{Z}_{n+1}$ shifts existing coordinate ranks by at most one position: $r_{\Pi(t), k} \le r'_{\Pi(t), k} \le r_{\Pi(t), k} + 1$ for all $1 \le t \le n$ and $1 \le k \le d$.

Given $\mathbf{Z}_{\Pi(t)} \succ_{\mathcal{R}} \mathbf{Z}_{n+1}$, let $r_1 = \min_{1 \le k \le d} r'_{\Pi(t), k}$ and $r_2 = \min_{1 \le k \le d} r'_{n+1, k}$. Note that $r_2 < r_1$ is impossible: if $r_2 < r_1$, entity $\mathbf{Z}_{n+1}$ achieves a non-zero score $\Phi'_{r_2}(\mathbf{Z}_{n+1}) > 0$ at tier $r_2$ where $\Phi'_{r_2}(\mathbf{Z}_{\Pi(t)}) = 0$, which would yield $\mathbf{Z}_{n+1} \succ_{\mathcal{R}} \mathbf{Z}_{\Pi(t)}$, contradicting the premise. Thus, we must have $r_2 \ge r_1$. We analyze the following three mutually exclusive cases:

\textit{Case 1 ($r_2 > r_1$):} The query sample $\mathbf{Z}_{n+1}$ achieves minimal coordinate ranks strictly inferior to $r_1$. Consequently, for any coordinate axis $k$ and any historical entity $\mathbf{Z}_{\Pi(s)}$ ($s \le t$) satisfying $r_{\Pi(s), k} \le r_1$, inserting $\mathbf{Z}_{n+1}$ cannot shift its rank, establishing $r'_{\Pi(s), k} = r_{\Pi(s), k}$. Thus, coordinate rank sets $\{k : r'_{\Pi(s), k} = r\}$ and score evaluations $\Phi'_{r}(\mathbf{Z}_{\Pi(s)}) = \Phi_{r}(\mathbf{Z}_{\Pi(s)})$ remain invariant for all $r \le r_1$ and $s \le t$. For any superior historical pair $s_1 < s_2 \le t$, their relative precedence was determined at some tier $r_0 \le r_1$ in $\mathcal{Z}$. Because tier scores and coordinate rank sets at or below $r_1$ are unperturbed by $\mathbf{Z}_{n+1}$, the historical sub-hierarchy $\mathbf{Z}_{\Pi(1)} \succ_{\mathcal{R}} \dots \succ_{\mathcal{R}} \mathbf{Z}_{\Pi(t)}$ remains strictly invariant.

\textit{Case 2 ($r_2 = r_1$ with strict score inequality $\Phi'_{r_1}(\mathbf{Z}_{\Pi(t)}) > \Phi'_{r_1}(\mathbf{Z}_{n+1})$):} Both entities share minimal coordinate rank tier $r_1$, and $\mathbf{Z}_{\Pi(t)}$ strictly dominates $\mathbf{Z}_{n+1}$ in score at tier $r_1$, implying:
$$\max_{k \in \mathcal{K}_{\min}(t)} \left| \frac{z_{\Pi(t), k} - \mu_{k}}{\sigma_{k}} \right| > \max_{1 \le k \le d} \left| \frac{z_{n+1, k} - \mu_k}{\sigma_{k}} \right|.$$
For superior historical entities $s \le t$, score evaluations satisfy $\Phi'_{r_1}(\mathbf{Z}_{\Pi(s)}) \ge \Phi'_{r_1}(\mathbf{Z}_{\Pi(t)}) > \Phi'_{r_1}(\mathbf{Z}_{n+1})$. Standardized continuous magnitudes of superior entities strictly exceed those of $\mathbf{Z}_{n+1}$. As coordinate rank sets for $r \le r_1$ among superior entities remain invariant, relative lexicographical orderings among elements $\{\mathbf{Z}_{\Pi(1)}, \dots, \mathbf{Z}_{\Pi(t)}\}$ are algebraically insulated from rank shifts induced by $\mathbf{Z}_{n+1}$, establishing strict sub-hierarchy invariance.

\textit{Case 3 ($r_2 = r_1$ with empirical tie $\Phi'_{r_1}(\mathbf{Z}_{\Pi(t)}) = \Phi'_{r_1}(\mathbf{Z}_{n+1}) > 0$):} Both entities share minimal coordinate rank tier $r_1$ and attain an identical maximum score $M := \Phi'_{r_1}(\mathbf{Z}_{\Pi(t)}) = \Phi'_{r_1}(\mathbf{Z}_{n+1}) > 0$. Under the established deterministic tie-breaking rule, precedence $\mathbf{Z}_{\Pi(t)} \succ_{\mathcal{R}} \mathbf{Z}_{n+1}$ implies that $\mathbf{Z}_{\Pi(t)}$ attains $M$ at a strictly smaller coordinate index than $\mathbf{Z}_{n+1}$, i.e., $j^*_{\Pi(t)} < j^*_{n+1}$, where $j^*_i = \min \arg\max_{k: r'_{i,k} = r_1} |(z_{i,k} - \mu_k)/\sigma_{k}|$. For any superior historical pair $s_1 < s_2 \le t$, their precedence in $\mathcal{Z}$ was established at some tier $r_0 \le r_1$. If $r_0 < r_1$, invariance follows as in Case 1. If $r_0 = r_1$, superior scores satisfy $\Phi'_{r_1}(\mathbf{Z}_{\Pi(s_1)}) \ge \Phi'_{r_1}(\mathbf{Z}_{\Pi(s_2)}) \ge M$. If scores differ or strictly exceed $M$, invariance follows as in Case 2. If $\Phi'_{r_1}(\mathbf{Z}_{\Pi(s_1)}) = \Phi'_{r_1}(\mathbf{Z}_{\Pi(s_2)}) = M$, the tie-breaking coordinate indices satisfy $j^*_{\Pi(s_1)} < j^*_{\Pi(s_2)}$ in $\mathcal{Z}$. Since inserting $\mathbf{Z}_{n+1}$ cannot alter coordinate entries at rank $r_1$ for historical superior entities without contradicting $r_2 = r_1$, the spatial values and coordinate indices achieving $M$ remain unperturbed. Consequently, $j^*_{\Pi(s_1)} < j^*_{\Pi(s_2)}$ holds strictly in $\mathcal{Z} \cup \{\mathbf{Z}_{n+1}\}$, guaranteeing that the historical sub-hierarchy $\mathbf{Z}_{\Pi(1)} \succ_{\mathcal{R}} \dots \succ_{\mathcal{R}} \mathbf{Z}_{\Pi(t)}$ remains strictly invariant.
\end{proof}

\subsection{Proof of Theorem \ref{conformal_set} }
\begin{proof}
By the conformal calibration principle and Theorem~\ref{local_stability}, a candidate query point $\mathbf{z}$ is admitted to the prediction region $\mathcal{C}_{n+1}$ if and only if its position index satisfies $\tau(\mathbf{z}) > t = \lfloor (n+1)\alpha \rfloor$, which is equivalent to the strict precedence condition $\mathbf{Z}_{\Pi(t)} \succ_{\mathcal{R}} \mathbf{z}$ within the augmented ordering $\mathcal{R}(\mathcal{Z} \cup \{\mathbf{z}\})$.

Let $r^*_{\min}(t) = \min_{1 \le k \le d} r_{\Pi(t), k}$ denote the minimal coordinate rank achieved by the reference instance $\mathbf{Z}_{\Pi(t)}$ in $\mathcal{Z}$, with corresponding active index set $\mathcal{K}_{\min}(t) = \arg\min_{1 \le k \le d} r_{\Pi(t), k}$. Under the score specification in \eqref{condition_1}, the first decisive tier in the lexicographical hierarchy is determined at level $r = r^*_{\min}(t)$. For $\mathbf{Z}_{\Pi(t)} \succ_{\mathcal{R}} \mathbf{z}$ to hold, the query vector $\mathbf{z}$ must not strictly dominate $\mathbf{Z}_{\Pi(t)}$ at or before tier $r^*_{\min}(t)$ across any coordinate axis $j \in \{1, \dots, d\}$. Specifically, along each coordinate $j$:

\begin{enumerate}
    \item \textbf{Strict Ordinal Subordination ($r'_{n+1, j} > r^*_{\min}(t)$):} If the candidate's rank along coordinate $j$ is strictly larger than $r^*_{\min}(t)$, $\mathbf{z}$ has no active component at tier $r^*_{\min}(t)$ along this dimension (i.e., $\Phi_{r^*_{\min}(t)}(\mathbf{z})$ receives no contribution from dimension $j$). Consequently, $\mathbf{Z}_{\Pi(t)}$ strictly precedes $\mathbf{z}$ at this level.
    
    \item \textbf{Equal Rank with Continuous Tie-Breaking ($r'_{n+1, j} = r^*_{\min}(t)$):} If the candidate achieves the identical rank level $r^*_{\min}(t)$ along coordinate $j$, the tie is resolved by comparing the localized tier scores under HRA-$L^\infty$. To ensure $\mathbf{Z}_{\Pi(t)} \succ_{\mathcal{R}} \mathbf{z}$, the standardized continuous extremity of $\mathbf{z}$ must be strictly smaller than the maximum extremity achieved by $\mathbf{Z}_{\Pi(t)}$ on $\mathcal{K}_{\min}(t)$:
    \begin{equation*}
        \left| \frac{z_{j} - \mu_{j}}{\sigma_{j}} \right| < \max_{k \in \mathcal{K}_{\min}(t)} \left| \frac{z_{\Pi(t), k} - \mu_{k}}{\sigma_{k}} \right|.
    \end{equation*}
\end{enumerate}

Since the global lexicographical ordering requires these non-dominance criteria to be satisfied simultaneously across all feature dimensions $j \in \{1, \dots, d\}$, the admissible region $\mathcal{C}_{n+1}$ is given by the coordinate-wise intersection:
\begin{equation*}
\mathcal{C}_{n+1} = \bigcap_{j=1}^{d} \left\{ \mathbf{z} \in \mathbb{R}^d \ \middle|\ r'_{n+1, j} > r^*_{\min}(t) \quad \text{or} \quad \left( r'_{n+1, j} = r^*_{\min}(t) \ \ \text{and} \ \ \left| \frac{z_{j} - \mu_{j}}{\sigma_{j}} \right| < \max_{k \in \mathcal{K}_{\min}(t)} \left| \frac{z_{\Pi(t), k} - \mu_{k}}{\sigma_{k}} \right| \right) \right\}.
\end{equation*}
Because the rank condition and the score bounds decouple across individual coordinates $j$, each component in the intersection defines a bounded univariate interval, and $\mathcal{C}_{n+1}$ geometrically forms a closed hyper-rectangle in $\mathbb{R}^d$.
\end{proof}

\end{document}